\documentclass[a4paper,14pt]{article}
\usepackage[english]{babel}
\pdfoutput=1 

\usepackage{jheppub} 

\usepackage{comment}

\DeclareMathAlphabet{\mathpzc}{OT1}{pzc}{m}{it}

\usepackage{bbold}
\usepackage{mathbbol}
\usepackage{bbm}

\usepackage[T1]{fontenc}

\usepackage{mathrsfs}
\usepackage{calligra}

\DeclareMathAlphabet{\mathcall}{U}{dutchcal}{m}{n}
\SetMathAlphabet{\mathcall}{bold}{U}{dutchcal}{b}{n}

\DeclareSymbolFont{lettersA}{U}{txmia}{m}{it}
\DeclareMathSymbol{\callambda}{\mathord}{lettersA}{21}

\newcommand{\ah}{\hat a}

\newcommand{\alh}{\hat\alpha}
\newcommand{\beh}{\hat\beta}

\makeatletter \@addtoreset{equation}{section} \makeatother

\def\slashchar#1{\setbox0=\hbox{$#1$}           
	\dimen0=\wd0                                 
	\setbox1=\hbox{/} \dimen1=\wd1               
	\ifdim\dimen0>\dimen1                        
	\rlap{\hbox to \dimen0{\hfil/\hfil}}      
	#1                                        
	\else                                        
	\rlap{\hbox to \dimen1{\hfil$#1$\hfil}}   
	/                                         
	\fi}

\title{\boldmath Gauge-invariant off-shell actions for massive \(4D,\mathcal N=2\) BPS higher-spin supermultiplets}

\author[]{Nikita~Zaigraev}

\affiliation[]{Bogoliubov Laboratory of Theoretical Physics, JINR,\\
	Joliot-Curie st. 6, 141980 Dubna, Moscow region, Russia}
\affiliation[]{Moscow Institute of Physics and Technology,\\ Institutskiy per. 9, 141700 Dolgoprudny, Moscow region, Russia}

\emailAdd{nikita.zaigraev@phystech.edu}

\abstract{
We construct gauge-invariant off-shell harmonic superspace actions for massive \(4D,\mathcal N=2\) BPS higher-spin supermultiplets of arbitrary integer spin \(s\geq 2\) by Kaluza--Klein reduction of massless \(5D,\mathcal N=1\) theories. The reduction is performed at the level of unconstrained analytic prepotentials, preserving manifest supersymmetry and Grassmann analyticity. The Kaluza--Klein mass enters only through a central-charge deformation of the harmonic derivatives, with no explicit mass terms in the action. The corresponding deformations of the gauge transformations and harmonic zero-curvature equations preserve the off-shell gauge structure and generate St\"uckelberg couplings that assemble the massless spin-\(1,\ldots,s\) sectors into a single massive BPS supermultiplet. For arbitrary spin, we derive the reduced quadratic action in closed form. We also show how, in the massless limit, a gauge-invariant action for an isolated massless \(4D,\mathcal N=2\) spin-\(s\) multiplet can be extracted from the full reduced system. 
At non-zero Kaluza--Klein levels, the five-dimensional reality condition relates modes with opposite momenta and hence opposite central charges. A fixed non-zero mode is described by complex four-dimensional prepotentials, while the pair of opposite modes forms a CPT-invariant massive BPS supermultiplet.
}

\makeatletter
\gdef\@fpheader{}
\makeatother

\begin{document} 
\maketitle
\flushbottom

\section{Introduction}\label{sec: intro}

Massive higher-spin states arise naturally in string theory,
whose spectrum contains an infinite tower of excitations
with unbounded spin \cite{Gross:1988ue,Sagnotti:2011qp}.
Interacting massless higher-spin gauge theories have been
consistently formulated in an AdS background within
the Vasiliev framework \cite{Vasiliev:1999ba,Bekaert:2004qos}.
In their holographic realizations, breaking this higher-spin
symmetry triggers a generalized Higgs mechanism, in which
massless higher-spin gauge fields acquire masses by absorbing
lower-spin Goldstone modes~\cite{Girardello:2002,Bianchi:2003wx,Bianchi:2005,Heslop:2005ff}.
In the supersymmetric setting, gauge-invariant
St\"uckelberg formulations of massive higher-spin
supermultiplets have been constructed for arbitrary
superspin \cite{Zinoviev:2002xn,Zinoviev:2007ig}.
A systematic understanding of the off-shell structure
of massive supersymmetric higher-spin multiplets is
therefore essential for investigating their interactions
and the mechanisms underlying their mass generation.

Over the past decades, massive higher-spin fields and their supersymmetric extensions have been studied using several complementary approaches. The auxiliary-field formulation was introduced by Singh and Hagen \cite{Singh:1974qz,Singh:1974rc}. A major development was the gauge-invariant (St\"uckelberg) approach to massive higher-spin fields, developed extensively by Yu.~M.~Zinoviev for both bosonic and fermionic fields, as well as for their supersymmetric extensions, including massive supermultiplets of arbitrary superspin \cite{Zinovev:1983kh,Klishevich:1997pd,Zinoviev:2001dt,Zinoviev:2002xn,Zinoviev:2007ig,Zinoviev:2007ige}. Complementary light-cone formulations of massive totally symmetric bosonic and fermionic fields in AdS were developed by R.~R.~Metsaev \cite{Metsaev:2003cu}, who also constructed a covariant gauge-invariant formulation for massive totally symmetric fermionic fields in $(A)dS$ \cite{Metsaev:2006zy}. Related developments include frame-like and unfolded formulations \cite{Zinoviev:2008ze,Ponomarev:2010st,Buchbinder:2019dof,Khabarov:2019djm,Zinoviev:2026osh}, BRST--BFV methods \cite{Pashnev:1997rm,Buchbinder:2005ua,Buchbinder:2025bzm}, and Kaluza--Klein dimensional reduction \cite{Aragone:1987dtt,Pashnev:1989gm}. The equivalence of several gauge-invariant formulations
of massive integer-spin fields, including the Pashnev
model, was analyzed in Ref.~\cite{Fegebank:2024yft}. More recently, Yu.~M.~Zinoviev has also investigated gravitational interactions of massive higher-spin fields \cite{Zinoviev:2025jff,Zinoviev:2025tpx,Zinoviev:2025yqa,Zinoviev:2026azg}, including the interaction of a massive spin-$2$ supermultiplet with supergravity \cite{Zinoviev:2026ahi}.

\smallskip

In $4D,\mathcal N=1$ superspace, off-shell superfield Lagrangian descriptions have been constructed for massive vector, gravitino, and graviton (supergravity) multiplets, as well as for arbitrary half-integer superspin multiplets \cite{Buchbinder:2002gh,Gates:2006cq,Buchbinder:2002tt,Buchbinder:2005je,Gates:2013tka,Koutrolikos:2020tel}. Gauge-invariant St\"uckelberg superfield formulations are known for the massive vector and gravitino multiplets \cite{Gates:2005su}. By contrast, the known off-shell formulations of the massive graviton multiplet and of arbitrary higher half-integer superspin multiplets do not retain the gauge invariance of the corresponding massless theories at non-zero mass. These latter constructions employ dynamical and auxiliary superfields to impose the irreducibility conditions on the massive superfields. In particular, Ref.~\cite{Koutrolikos:2020tel} develops a systematic extension of the Singh--Hagen approach to arbitrary half-integer superspin. Thus, a systematic gauge-invariant off-shell superfield formulation of massive $4D,\mathcal N=1$ higher-spin multiplets of arbitrary superspin remains an open problem. Recently, significant progress was achieved in three dimensions \cite{Buchbinder:2026oou}, where gauge-invariant off-shell actions for massive $3D,\mathcal N=2$ higher-spin supermultiplets were constructed via Kaluza--Klein dimensional reduction of massless $4D,\mathcal N=1$ theories \cite{Kuzenko:1993jp,Kuzenko:1993jq}.

\smallskip

These developments naturally suggest extending the Kaluza--Klein strategy to the next higher-dimensional setting, namely the reduction from five to four dimensions. In contrast to the previously studied \(4D,\mathcal N=1\) case, minimal supersymmetry in five dimensions, \(5D,\mathcal N=1\), has eight real supercharges and therefore reduces to \(4D,\mathcal N=2\) supersymmetry.
\smallskip

In four-dimensional $\mathcal N=2$ supersymmetry, the
representation theory of massive particles exhibits a
particularly rich structure due to the presence of a complex
central charge $Z$ in the super-Poincar\'e algebra
\cite{Sohnius:1978fw,Fayet:1978ig, Ferrara:1980ra,Strathdee:1986jr,Andrianopoli:2002rm}.
Unitarity imposes the BPS bound $M\geq |Z|$, which separates
massive $\mathcal N=2$ supermultiplets into two distinct
classes: long (non-BPS) and short (BPS) multiplets. These
representations differ in the structure of their active
Clifford algebras and, consequently, in their spin content
and number of physical degrees of freedom (see
Appendix~\ref{app:bps-reps} for a detailed discussion):

\begin{itemize}
	\item \textbf{Long (non-BPS) multiplets ($M>|Z|$):}
	All eight real supercharges are active in the massive
	representation, generating an unshortened multiplet
	with automorphism group $USp(4)$.
	
	\item \textbf{Short (BPS) multiplets ($M=|Z|$):}
	Half of the supercharges become inactive, reducing the
	active Clifford algebra to that of
	$4D,\mathcal N=1$ supersymmetry, with automorphism group
	$SU(2)_R$. For a fixed non-zero central charge, the
	resulting shortened representation is not CPT-invariant
	by itself, since CPT conjugation reverses the central
	charge, $Z\to-\bar Z$. Therefore, a CPT-invariant
	BPS multiplet necessarily contains both
	charge-conjugate sectors. The same CPT doubling occurs
	for long multiplets with a non-trivial central charge.

	Consequently, off-shell formulations of massive BPS multiplets naturally involve complex analytic superfields, whose complex-conjugate partners describe the CPT-conjugate sectors.
\end{itemize}

The spin content and the corresponding real on-shell
degrees of freedom of the two classes of massive
$\mathcal N=2$ representations are summarized in
Table~\ref{tab:bps-vs-long}. Here, $(j)$ denotes an
irreducible spin-$j$ representation of the massive little
group, while $n(j)$ denotes $n$ copies of this
representation. The long multiplets displayed in the table
have vanishing central charge (in the presence of a central charge, this content must be doubled).

\begin{table}[h]
	\centering
	\footnotesize
	\hspace*{-0.6cm}
	\setlength{\tabcolsep}{4pt}
	\renewcommand{\arraystretch}{1.3}
	\begin{tabular}{c|c|c|c|c}
		\hline
		$s$ & \textbf{BPS multiplet} ($M=|Z|$) & d.o.f.
		& \textbf{Long multiplet} ($M>0, Z=0$) & d.o.f. \\
		\hline
		$\tfrac{1}{2}$
		& $2 \times \big[(\tfrac{1}{2}), 2(0)\big]$
		& $4_B + 4_F$
		& --- & --- \\
		$1$
		& $2 \times \big[(1), 2(\tfrac{1}{2}), (0)\big]$
		& $8_B + 8_F$
		& $\big[(1), 4(\tfrac{1}{2}), 5(0)\big]$
		& $8_B + 8_F$ \\
		$\tfrac{3}{2}$
		& $2 \times \big[(\tfrac{3}{2}), 2(1),
		(\tfrac{1}{2})\big]$
		& $12_B + 12_F$
		& $\big[(\tfrac{3}{2}), 4(1), 6(\tfrac{1}{2}),
		4(0)\big]$
		& $16_B + 16_F$ \\
		$2$
		& $2 \times \big[(2), 2(\tfrac{3}{2}), (1)\big]$
		& $16_B + 16_F$
		& $\big[(2), 4(\tfrac{3}{2}), 6(1),
		4(\tfrac{1}{2}), (0)\big]$
		& $24_B + 24_F$ \\
		\hline
		$s\geq2$
		& $2 \times \big[(s), 2(s-\tfrac{1}{2}),
		(s-1)\big]$
		& $(8s)_B + (8s)_F$
		& $\big[(s), 4(s-\tfrac{1}{2}), 6(s-1),
		4(s-\tfrac{3}{2}), (s-2)\big]$
		& $8(2s-1)_B + 8(2s-1)_F$ \\
		\hline
	\end{tabular}
	\caption{Spin content and real on-shell degrees of
		freedom of massive $4D,\mathcal N=2$ short (BPS)
		and long multiplets of maximal spin $s$. The factor
		of $2$ in the BPS column accounts for the two
		CPT-conjugate sectors with opposite central charges.}
	\label{tab:bps-vs-long}
\end{table}

Notably, the active Clifford algebra of a massive
$4D,\mathcal N=2$ BPS multiplet coincides with that
of a massive $4D,\mathcal N=1$ multiplet with the
corresponding superspin $Y=s-\tfrac12$. Consequently,
the off-shell formulations of $4D,\mathcal N=2$ BPS
supermultiplets provide a natural starting point for
constructing gauge-invariant off-shell formulations of
massive $4D,\mathcal N=1$ higher-spin theories through
an explicit $\mathcal N=2\to\mathcal N=1$ superfield
reduction.

\medskip

The natural geometric framework for off-shell formulations
of supersymmetric theories with eight supercharges is
harmonic superspace (HSS)
\cite{Galperin:1984mln,Galperin:1984av,18}. By supplementing
the standard superspace with $SU(2)/U(1)$ harmonic variables,
HSS allows one to introduce an invariant \emph{analytic
	subspace} parametrized by only half of the Grassmann
coordinates. Grassmann analyticity, which plays the role
of the $4D,\mathcal N=2$ analogue of chirality, provides
a natural framework for describing supersymmetric
multiplets in terms of unconstrained analytic
prepotentials. Such formulations have been established
for $\mathcal N=2$ matter (hypermultiplets), Yang--Mills
theory \cite{Zupnik:1987vm}, and supergravity~\cite{Galperin:1987em,Galperin:1987ek,Zupnik:1998td,
	Ivanov:2022vwc,Ivanov:2024gjo}.
	
	\smallskip

More recently, the harmonic superspace approach has been
successfully extended to massless $4D,\mathcal N=2$
higher-spin gauge theories. Unconstrained off-shell
formulations of integer-spin supermultiplets have been
constructed in Ref.~\cite{Buchbinder:2021ite}, and their
superconformal extensions have subsequently been developed
\cite{Ivanov:2024bsb,Ivanov:2025gvs,Ivanov:2026jdx}.
Higher-spin supercurrents and cubic interactions have also
been studied  in the HSS approach
\cite{Buchbinder:2022kzl,Buchbinder:2022vra,
	Buchbinder:2024pjm,Zaigraev:2024ryg,Zaigraev:2026jvu,
	Zaigraev:2026xzr}.

Despite these developments, the construction of massive 
$4D,\mathcal{N}=2$ higher-spin theories within off-shell 
superfield approaches remains largely unexplored. In harmonic 
superspace, two standard low-spin examples illustrate distinct 
mechanisms for introducing mass:

\begin{itemize}
	\item The massive BPS hypermultiplet, whose mass is introduced 
	through a central-charge deformation of the covariant 
	harmonic derivative \cite{Ohta:1985ba,18},
	\begin{equation}
		S_{q^+}^{(m)} = -\int d\zeta^{(-4)}\,\tilde{q}^+\,
		\mathcal{D}^{++}_m q^+,
		\qquad
		\mathcal{D}^{++}_m = \mathcal{D}^{++}_{4D}
		- i m\left[(\theta^+)^2 + (\bar{\theta}^+)^2\right],
	\end{equation}
	where the mass enters entirely through the central-charge 
	deformation of $\mathcal{D}^{++}$.
	
	\item The long massive vector multiplet, obtained by explicitly 
	breaking the Abelian gauge invariance through an analytic 
	mass term \cite{Galperin:1984av,Maslikov:1991yk,Maslikov:1992rn},
	\begin{equation}
		S_{V^{++}}^{(m)} =
		\frac{1}{2}\int d^4x\,d^8\theta\,du\,
		V^{++} V^{--}
		+ \frac{m^2}{2}\int d\zeta^{(-4)}\,(V^{++})^2.
	\end{equation}
\end{itemize}
These examples illustrate two distinct mechanisms for introducing mass in HSS. A central-charge deformation of the harmonic derivatives leads to massive BPS multiplets while preserving the underlying gauge structure, whereas an explicit analytic mass term gives rise to a long massive multiplet by breaking the original Abelian gauge invariance. This distinction points to Kaluza--Klein reduction as a
natural framework for constructing gauge-invariant massive
higher-spin BPS theories, in which the central-charge
deformation of the harmonic derivatives arises
geometrically from the momentum along the compact dimension,
while the underlying gauge structure is preserved.

\smallskip

More recently, the Kaluza--Klein approach was implemented
in harmonic superspace to construct off-shell massive
$4D,\mathcal N=2$ vector and supergravity BPS multiplets
from five-dimensional theories \cite{Zaigraev:2026ndg}.
This work demonstrated that massive BPS actions can be
obtained directly at the level of unconstrained analytic
prepotentials, while preserving manifest supersymmetry and
gauge invariance. 
However, extending this construction to higher-spin supermultiplets of arbitrary spin, where the Kaluza--Klein reduction involves non-trivial mixing between different four-dimensional spin sectors, has remained an open problem.

\smallskip

Building on this framework, in the present paper we extend
the Kaluza--Klein construction to the entire tower of
massive $4D,\mathcal N=2$ BPS higher-spin supermultiplets
of arbitrary integer spin $s\geq2$. Our starting point
is the off-shell formulation of massless $5D,\mathcal N=1$
higher-spin supermultiplets in harmonic superspace
developed by E.~I.~Buchbinder, S.~M.~Kuzenko, and
I.~B.~Samsonov \cite{Buchbinder:2025yef}. As emphasized in
Ref.~\cite{Buchbinder:2025yef}, one of the main motivations
for constructing these five-dimensional theories was
precisely to obtain gauge-invariant off-shell formulations
of massive four-dimensional higher-spin supermultiplets
via Kaluza--Klein reduction; in the present work, we carry
out this program explicitly.

\smallskip

The construction relies on the close relation between
$6D,\mathcal N=(1,0)$, $5D,\mathcal N=1$, and
$4D,\mathcal N=2$ superspaces, all of which possess
eight real supercharges and admit harmonic superspace
descriptions
\cite{18, Howe:1985ar,Zupnik:1986da,Zupnik:1999iy,
	Kuzenko:2005sz,Kuzenko:2006mv, Buchbinder:2014sna}\footnote{We note that Kaluza--Klein reduction from six dimensions in harmonic superspace was already employed in Ref.~\cite{Zupnik:1986da} to derive the superpropagator of the massive $q^+$ hypermultiplet.
	In the standard superspace formalism dimensional reduction was considered, e.g., in~\cite{Krivoshchekov:1984jga}. 
	}. Upon dimensional
reduction, translations along the extra spacetime
directions become central-charge generators in the
lower-dimensional supersymmetry algebra and enter the
corresponding harmonic derivative algebra. We compactify
the extra spatial coordinate on a circle $S^1$ and
perform the Fourier expansion of the unconstrained
$5D$ analytic prepotentials with respect to this
coordinate, directly in the analytic basis.

\newpage

This Kaluza--Klein reduction in HSS offers several important advantages \cite{Zaigraev:2026ndg}:
\begin{itemize}
	\item First, it preserves manifest off-shell $4D,\mathcal N=2$ supersymmetry and Grassmann analyticity at every step.
	
	\item Second, the $5D$ reality condition automatically pairs the Fourier modes with opposite momenta, $+n$ and $-n$, into complex $4D$ analytic prepotentials carrying opposite central charges $\pm Z_n$, with $|Z_n|=m_n=n/r$. This realizes the CPT doubling of BPS representations directly at the superfield level.
	
	\item Third, at each non-zero Kaluza--Klein level, the mass enters through a central-charge deformation of the harmonic derivatives $\mathcal D^{\pm\pm}_{m_n}$, preserving the manifest off-shell linearized gauge symmetry.
\end{itemize}

The central result of this work is that the St\"uckelberg couplings generated by the reduction combine the four-dimensional spin-$1,\ldots,s$ sectors into a single irreducible massive $4D,\mathcal N=2$ BPS supermultiplet of maximal spin $s$. We construct the corresponding gauge-invariant off-shell quadratic actions for arbitrary integer spin $s\geq2$.

\medskip

The paper is organized as follows. In
Section~\ref{sec: HSS}, we review the hierarchy of
$6D$, $5D$, and $4D$ harmonic superspaces, clarify
the geometric origin of the central charge, and formulate
the general analytic Kaluza--Klein reduction prescription.
Section~\ref{sec: 5D HS} provides an overview of the
off-shell $5D,\mathcal N=1$ massless higher-spin
supermultiplets, including their analytic prepotentials,
gauge transformations, and invariant quadratic actions.
Sections~\ref{sec: spin-2} and \ref{sec: spin-3} illustrate
the reduction for spins $2$ and $3$, respectively,
highlighting the different patterns of mixing between
the resulting four-dimensional spin sectors. In
Section~\ref{sec: gen case}, we extend the construction
to arbitrary integer spin $s\geq2$ and derive the
corresponding massless and massive quadratic actions.
Section~\ref{sec: concl} contains our conclusions and
a discussion of future directions.

Technical details are collected in four appendices.
Appendix~\ref{app: A not} summarizes our spinor and
gamma-matrix conventions; Appendix~\ref{app: gauge var}
contains the gauge-invariance calculations;
Appendix~\ref{app: reduction} develops the tensor
decomposition and contraction formulas underlying the
general reduction; and Appendix~\ref{app:bps-reps}
reviews the massive $4D,\mathcal N=2$ BPS and long
supermultiplet representations.

\section{Harmonic superspace and the origin of central charge}\label{sec: HSS}

In this section, we consider 6D, 5D and 4D superspaces with eight real supercharges and discuss the relations between them. This consideration will clarify the origin of the central charge and our notation, and will also serve as a basis for the subsequent description. Our notation for the gamma matrices and our spinor conventions are collected in Appendix \ref{app: A not}.

Starting from the minimal 6D supersymmetry algebra and sequentially reducing to 5D and 4D, we obtain the following superalgebras (with $P_M = -i\partial_M$):
\begin{align}
	& 6D, \mathcal{N}=(1,0) \qquad\qquad 
	& \{Q^i_{\hat{\alpha}}, Q_{\hat{\beta}j} \} &= 
	2 \delta^i_j \gamma^{M}_{\hat{\alpha}\hat{\beta}} P_{M}, 
	 \\[1.5ex]
	& 5D, \mathcal{N}=1 \qquad\qquad 
	& \{Q^i_{\hat{\alpha}}, Q_{\hat{\beta}j} \} &= 
	2 \delta^i_j \gamma^{\hat{a}}_{\hat{\alpha}\hat{\beta}} P_{\hat{a}} + 
	2 \delta^i_j \varepsilon_{\hat{\alpha}\hat{\beta}} P_5 
	\\[1.5ex]
	& 4D, \mathcal{N}=2 \qquad\qquad 
	& \{Q^i_\alpha, \bar{Q}_{\dot{\alpha} j} \} &= 
	2 \delta^i_j \sigma^a_{\alpha\dot{\alpha}} P_a, \notag \\
	& & 
	\{ Q^i_\alpha, Q_{\beta j} \} &= 
	2 \delta^{i}_{j} \varepsilon_{\alpha\beta} ( P_5 - i P_4 ), \\
	& & 
	\{\bar{Q}_{\dot{\alpha}}^{i}, \bar{Q}_{\dot{\beta}j} \} &= 
	 2 \delta^i_{j} \varepsilon_{\dot{\alpha}\dot{\beta}}  (P_5 + i P_4 ). \notag
\end{align}
We see that the real central charge in 5D is given by $Z_{5D} = P_5$ and the complex 4D central charge is\footnote{In what follows, we will also denote the coordinate 
	$x^4$ as $x^6$ (as well as the corresponding momentum)
	in order to emphasize its relation to the central charge and to establish correspondence with the notation adopted in the literature.} 
$$
Z 
= - (P_5 - iP_4 )
= \partial_4 +  i \partial_5.
$$

\subsection{$6D, \mathcal{N}=(1,0)$ harmonic superspace}

Real $6D, \mathcal{N}=(1,0)$  superspace is parametrized by coordinates 
\begin{equation*}
	\mathbb{R}^{6|8} 
	=
	\left\{ x^M, \theta^{\hat{\alpha}}_i \right\}.
\end{equation*}	
Supersymmetry transformations are realized according to
\begin{equation}
	\delta_\epsilon x^M = - i \epsilon^{\hat{\alpha}i} \gamma^M_{\hat{\alpha}\hat{\beta}} \theta^{\hat{\beta}}_i,
	\qquad
	\delta_\epsilon \theta^{\hat{\alpha} i} = \epsilon^{\hat{\alpha}i}.
\end{equation}

$6D, \mathcal{N}=(1,0)$ harmonic superspace is obtained by the addition of harmonic variables
\begin{equation}
	\mathbb{HR}^{6+2|8} 
	=
	\left\{ x^M, \theta^{\hat{\alpha}}_i, u^\pm_i \right\}
\end{equation}	
and allows one to define a new supersymmetry-invariant superspace. Specifically, introducing the \textit{analytic basis}
\begin{equation}
	x^M_a :=  x^M 
	+
	i \theta^{\hat{\alpha} i} \gamma^M_{\hat{\alpha}\hat{\beta}} \theta^{\hat{\beta} j} u^+_{(i} u^-_{j)},
	\qquad
	\theta^{\hat{\alpha}\pm} : =  \theta^{\hat{\alpha}i} u^\pm_i
\end{equation}	
and using the harmonic relation
$
u^-_i u^+_j = u^+_{(i} u^-_{j)} 
-
\frac{1}{2} \epsilon_{ij}
$
one obtains the following supersymmetry transformation laws for the analytic coordinates
\begin{equation}\label{eq: susy 6D an b}
	\delta_\epsilon x_a^M
	 =
	2  i\epsilon^{\hat{\alpha}-} \gamma^M_{\hat{\alpha}\hat{\beta}} \theta^{\hat{\beta}+},
	\qquad
	\delta_\epsilon \theta^{\hat{\alpha}\pm} = \epsilon^{\hat{\alpha}i} u^\pm_i.
\end{equation}	
Thus we see that the analytic superspace
\begin{equation*}
	\mathbb{HA}^{6+2|4} 
	=
	\left\{ x^M_a, \theta^{\hat{\alpha}+}, u^\pm_i \right\}
\end{equation*}	
is invariant under rigid $6D, \mathcal{N}=(1,0)$ supersymmetry.

\smallskip

A fundamental feature of harmonic superspace is the existence of a special conjugation, the \textit{tilde conjugation} $\widetilde{(\cdot)}$, which preserves the analytic subspace $\mathbb{HA}^{6+2|4}$ \cite{Galperin:1984av, 18}. It is defined as the composition of ordinary complex conjugation and the antipodal map on $S^2 \sim SU(2)/U(1)$, acting on the harmonic variables as
\begin{equation}\label{eq: tilde u}
	\widetilde{u^{\pm i}} = u^\pm_i,
	\qquad
	\widetilde{u^\pm_i} = -u^{\pm i}.
\end{equation}
On harmonics, the tilde conjugation satisfies $\widetilde{\widetilde{u^\pm_i}} = -u^\pm_i$, so it acts as an involution ($\widetilde{\widetilde{(\cdot)}} = +(\cdot)$) on any quantity carrying an even $U(1)$ charge and an even number of $SU(2)$ indices. Combined with the symplectic Majorana reality condition on $\theta^{\hat{\alpha}}_i$ (see Appendix~\ref{app: A not}), it leaves the analytic coordinates $x^M_a$ real,
\begin{equation}
	\widetilde{x^M_a} = x^M_a,
\end{equation}
and maps the set of analytic Grassmann coordinates $\theta^{\hat{\alpha}+}$ into itself, thereby allowing one to impose reality conditions $\widetilde{\Phi}^{(+2n)} = \Phi^{(+2n)}$ on bosonic analytic superfields of even $U(1)$ charge.

\smallskip

In what follows, we will also need a set of covariant harmonic and spinor derivatives, which in the analytic basis take the form
\begin{equation}
	\begin{split}
	&D^{++} = u^{+i} \frac{\partial}{\partial u^{-i}} 
	+
	 i\theta^{+\hat{\alpha}} \gamma_{\hat{\alpha}\hat{\beta}}^M \theta^{+\hat{\beta}} \partial_M 
	+
	 \theta^{+\hat{\alpha}} \frac{\partial}{\partial \theta^{-\hat{\alpha}}} , 
\\
&	D^{--} = u^{-i} \frac{\partial}{\partial u^{+i}} +
i\theta^{-\hat{\alpha}} \gamma_{\hat{\alpha}\hat{\beta}}^M \theta^{-\hat{\beta}} \partial_M 
	 +
	  \theta^{-\hat{\alpha}} \frac{\partial}{\partial \theta^{+\hat{\alpha}}} ,
\\
&	D^0 = u^{+i} \frac{\partial}{\partial u^{+i}} - u^{-i} \frac{\partial}{\partial u^{-i}} + \theta^{+\hat{\alpha}} \frac{\partial}{\partial \theta^{+\hat{\alpha}}} - \theta^{-\hat{\alpha}} \frac{\partial}{\partial \theta^{-\hat{\alpha}}},
\end{split}
\end{equation}
\begin{equation}
	D^+_{\hat{\alpha}} = \frac{\partial}{\partial \theta^{-\hat{\alpha}}}, 
	\qquad 
	D^-_{\hat{\alpha}} = -\frac{\partial}{\partial \theta^{+\hat{\alpha}}} - 2i  \gamma_{\hat{\alpha}\hat{\beta}}^M \theta^{-\hat{\beta}} \partial_M, 
\end{equation}
and satisfy the following non-trivial algebraic relations
\begin{equation}
	\begin{split}
	&[D^{++}, D^{--}] = D^0, 
	\qquad
	[D^0, D^{\pm\pm}] = \pm 2 D^{\pm\pm},
	\\
	&	 \{D^+_{\hat{\alpha}}, D^-_{\hat{\beta}} \} 
	=
	2i \gamma_{\hat{\alpha}\hat{\beta}}^M \partial_M,
	\qquad
	[D^{\pm\pm}, D^\mp_{\hat{\alpha}}]
	=
	D^\pm_{\hat{\alpha}}.
	\end{split}
\end{equation}	
Note that the spinor derivative $	D^+_{\hat{\alpha}} $ is short in the analytic basis, which makes the Grassmann analyticity condition $D^+_{\hat{\alpha}} \Phi = 0$ manifest (equivalent to independence of $\theta^{-\hat{\alpha}}$).

\subsection{Reduction to $5D, \mathcal{N}=1$}

Let us consider the 5+1 splitting of the coordinates of $6D$ harmonic superspace. In this way we obtain 5D harmonic superspace with central charge
\begin{equation*}
	\mathbb{HR}^{5+1+2|8} = \{x^{\hat{m}}, x^5, \theta_{\hat{\alpha}}^{i}, u^\pm_i  \}.
\end{equation*}	
The relations of analytic coordinates to central basis coordinates are given by
\begin{equation}
	\begin{split}
	&x^{\hat{m}}_a =  x^{\hat{m}}
	+
	i \theta^{\hat{\alpha} i} \gamma^{\hat{m}}_{\hat{\alpha}\hat{\beta}} \theta^{\hat{\beta} j} u^+_{(i} u^-_{j)},
	\\
	&	x^5_a 
		=  
		x^5 
	+
	i \theta^{\hat{\alpha} i} \gamma^5_{\hat{\alpha}\hat{\beta}} \theta^{\hat{\beta} j} u^+_{(i} u^-_{j)}
	=
		x^5 
	+
	i \theta^{\hat{\alpha} i} 
	 \theta^{ j}_{\hat{\alpha}} u^+_{(i} u^-_{j)}.
	 \end{split}
\end{equation}	
The action of the supersymmetry transformations \eqref{eq: susy 6D an b}  on these coordinates is given by
\begin{equation}
	\begin{split}
&	\delta_\epsilon x_a^{\hat{m}} = 	  2i\epsilon^{\hat{\alpha}-} \gamma^{\hat{m}}_{\hat{\alpha}\hat{\beta}} \theta^{\hat{\beta}+},
\\
	&	\delta_\epsilon x_a^5
	=
	2i\epsilon^{\hat{\alpha}-} \gamma^5_{\hat{\alpha}\hat{\beta}} \theta^{\hat{\beta}+}
	=
		2i 
		\epsilon^{\hat{\alpha}-}
		 \theta^{+}_{\hat{\alpha}}.
		 \end{split}
\end{equation}	
5D harmonic derivatives $D^{\pm\pm}$ and spinor derivatives acquire central-charge terms
\begin{equation}
	D^{\pm\pm} = u^{\pm i} \frac{\partial}{\partial u^{\mp i}} 
	+
	i\theta^{\pm\hat{\alpha}} \gamma_{\hat{\alpha}\hat{\beta}}^{\hat{m}} \theta^{\pm\hat{\beta}} \partial_{\hat{m}} 
	+
	\theta^{\pm\hat{\alpha}} \frac{\partial}{\partial \theta^{\mp\hat{\alpha}}} 
	+
	i (\theta^{\pm \hat{\alpha}} \theta^{\pm}_{\hat{\alpha}} ) \partial_5, 
\end{equation}	
\begin{equation}
	D^+_{\hat{\alpha}} = \frac{\partial}{\partial \theta^{-\hat{\alpha}}}, 
	\qquad 
	D^-_{\hat{\alpha}} = -\frac{\partial}{\partial \theta^{+\hat{\alpha}}} 
	-
	 2i  \gamma_{\hat{\alpha}\hat{\beta}}^{\hat{m}} \theta^{-\hat{\beta}} \partial_{\hat{m}}
	 - 2i \theta^-_{\hat{\alpha}} \partial_5.
\end{equation}
The corresponding $D$-algebra relation takes the form:
\begin{equation}
		 \{ D^+_{\hat{\alpha}}, 
		 D^-_{\hat{\beta}} \}
	=
	2i  \gamma_{\hat{\alpha}\hat{\beta}}^{\hat{m}} \partial_{\hat{m}}
	+
	2i \varepsilon_{\hat{\alpha}\hat{\beta}} \partial_5
\end{equation}	
and contains, in addition to the 5D vector derivative, a central-charge term.

\subsection{Reduction to $4D, \mathcal{N}=2$}

Then we consider the $4+2$ splitting of the $6D$ coordinates. To match the standard $4D, \mathcal{N}=2$ harmonic superspace conventions \cite{18, Ohta:1985ba}, we relabel the extra spatial coordinate $x^4$ as $x^6$ (and correspondingly $\partial_6 := \partial_4$, $P_6 := P_4$), obtaining the $4D$ harmonic superspace with a complex central charge: 
$$
\mathbb{HR}^{4+2+2|8}  = 	\left\{ x^{\alpha\dot{\alpha}}, x^5, x^6, \theta^i_\alpha, \bar{\theta}_{\dot{\alpha}}^i,  u^\pm_i \right\}.
$$
The relations of the 4D analytic coordinates to the central-basis coordinates are given by
\begin{equation}
	\begin{split}
	&x^{m}_a 
	=
	  x^{m}
	+
	i \theta^{\hat{\alpha} i} \gamma^{m}_{\hat{\alpha}\hat{\beta}} \theta^{\hat{\beta} j} u^+_{(i} u^-_{j)}
	=
	 x^{m}
	-
	2i \theta^{\alpha i} \sigma^{m}_{\alpha\dot{\alpha}} \bar{\theta}^{\dot{\alpha} j} u^+_{(i} u^-_{j)},
\\
&	x^5_a 
	=  
	x^5 
	+
	i \theta^{\hat{\alpha} i} \gamma^5_{\hat{\alpha}\hat{\beta}} \theta^{\hat{\beta} j} u^+_{(i} u^-_{j)}
	=
	x^5 
	+
	i \theta^{\hat{\alpha} i} 
	\theta^{ j}_{\hat{\alpha}} u^+_{(i} u^-_{j)}
	=
	 x^5 + i\big[(\theta^{\alpha i}\theta_\alpha^j) - (\bar{\theta}^i_{\dot{\alpha}}\bar{\theta}^{\dot{\alpha}j})\big] u^+_{(i} u^-_{j)},
\\
&	x^6_a
	:=
	x^{6}
	+
	i \theta^{\hat{\alpha} i} \gamma^{4}_{\hat{\alpha}\hat{\beta}} \theta^{\hat{\beta} j} u^+_{(i} u^-_{j)} 
	=
	x^6
	+ \left[  (\theta^{\alpha i} \theta_\alpha^j)
	+
	(\bar{\theta}^i_{\dot{\alpha}} \bar{\theta}^{\dot{\alpha} j} )
	\right]  u^+_{(i} u^-_{j)}.
	\end{split}
\end{equation}	
The corresponding supersymmetry transformations are given by
\begin{equation}
	\begin{split}
		&\delta_\epsilon x^{m}_a
		=
		-2i \left( \epsilon^{\alpha-} \sigma^m_{\alpha\dot{\alpha}} \bar{\theta}^{\dot{\alpha}+}
		+ \theta^{\alpha+} \sigma^m_{\alpha\dot{\alpha}} \bar{\epsilon}^{\dot{\alpha}-} \right),
		\\
		&\delta_\epsilon x^{5}_a
		=
		2i \left( \epsilon^{\alpha-} \theta^{+}_{\alpha}
		- \bar{\epsilon}^{-}_{\dot{\alpha}} \bar{\theta}^{\dot{\alpha}+} \right),
		\\
		&\delta_\epsilon x^{6}_a
		=
		2 \left( \epsilon^{\alpha-} \theta^{+}_{\alpha}
		+ \bar{\epsilon}^{-}_{\dot{\alpha}} \bar{\theta}^{\dot{\alpha}+} \right),
		\\
		&\delta_\epsilon \theta^{\alpha\pm} = \epsilon^{\alpha\pm},
		\qquad
		\delta_\epsilon \bar{\theta}^{\dot{\alpha}\pm} = \bar{\epsilon}^{\dot{\alpha}\pm}.
	\end{split}
\end{equation}

In $4D$ spinor notations, the tilde conjugation \eqref{eq: tilde u} acts on the Grassmann coordinates and analytic spacetime coordinates as
\begin{equation}\label{eq: tilde 4D}
	\begin{split}
		&\widetilde{\theta^{\alpha\pm}} = \bar{\theta}^{\dot{\alpha}\pm},
		\qquad
		\widetilde{\bar{\theta}^{\dot{\alpha}\pm}} = -\theta^{\alpha\pm},
		\qquad
		\widetilde{\theta^\pm_\alpha} = \bar{\theta}^\pm_{\dot{\alpha}},
		\qquad
		\widetilde{\bar{\theta}^\pm_{\dot{\alpha}}} = -\theta^\pm_\alpha,
		\\
		&\widetilde{x_a^m} = x_a^m,
		\qquad
		\widetilde{x_a^5} = x_a^5,
		\qquad
		\widetilde{x_a^6} = x_a^6,
	\end{split}
\end{equation}
with the standard reversal of order for products of Grassmann-odd quantities, $\widetilde{\psi\chi} = \widetilde{\chi}\widetilde{\psi}$. In particular, this implies $\widetilde{(\theta^\pm)^2} = (\bar{\theta}^\pm)^2$ and $\widetilde{(\bar{\theta}^\pm)^2} = (\theta^\pm)^2$, where $(\theta^\pm)^2 := \theta^{\pm\alpha}\theta^\pm_\alpha$ and $(\bar{\theta}^\pm)^2 := \bar{\theta}^\pm_{\dot{\alpha}}\bar{\theta}^{\pm\dot{\alpha}}$.

\medskip

Using the shorthand notations
\begin{equation}
	\partial^+_\alpha := \frac{\partial}{\partial \theta^{-\alpha}}, \qquad
	\bar{\partial}^+_{\dot{\alpha}} := \frac{\partial}{\partial \bar{\theta}^{-\dot{\alpha}}}, \qquad
	\partial^-_\alpha := \frac{\partial}{\partial \theta^{+\alpha}}, \qquad
	\bar{\partial}^-_{\dot{\alpha}} := \frac{\partial}{\partial \bar{\theta}^{+\dot{\alpha}}},
\end{equation}
together with $\partial^{\pm\pm} := u^{\pm i} \frac{\partial}{\partial u^{\mp i}}$, $\partial^0 := u^{+i} \frac{\partial}{\partial u^{+i}} - u^{-i} \frac{\partial}{\partial u^{-i}}$, and $\partial_{\alpha\dot{\alpha}} = \frac{1}{2}\sigma^a_{\alpha\dot{\alpha}} \partial_a$ (see Appendix~\ref{app: A not}), the four-dimensional covariant spinor derivatives take the form\footnote{Hereafter, we use calligraphic symbols $\mathcal{D}^{\pm\pm}, \mathcal{D}^0, \mathcal{D}^\pm_\alpha, \bar{\mathcal{D}}^\pm_{\dot{\alpha}}$ for the covariant harmonic and spinor derivatives written in $4D$ Weyl spinor notation (including $\mathcal{D}^{\pm\pm}_{5D}$ and its mass-deformed counterparts $\mathcal{D}^{\pm\pm}_{m_n}$), while reserving the upright $D^{\pm\pm}, D^0, D^\pm_{\hat{\alpha}}$ for the covariant $6D$ and $5D$ formulations.}:  
\begin{equation}\label{eq: cov der}
	\begin{split}
		&\mathcal{D}^+_{\alpha} = \partial^+_{\alpha},
		\qquad
		\bar{\mathcal{D}}^+_{\dot{\alpha}} = \bar{\partial}^+_{\dot{\alpha}},
		\\
		&\mathcal{D}^-_\alpha = - \partial^-_\alpha + 4i \bar{\theta}^{-\dot{\alpha}}\partial_{\alpha\dot{\alpha}}
		-
		2i \theta^-_\alpha
		\left( \partial_5 - i \partial_6 \right),
		\\
		&\bar{\mathcal{D}}^-_{\dot{\alpha}} 
		=
		 - \bar{\partial}^-_{\dot{\alpha}} - 4i \theta^{-\alpha}\partial_{\alpha\dot{\alpha}}
		-
		2i \bar{\theta}^-_{\dot{\alpha}} 	
		\left( \partial_5 + i \partial_6 \right)
	\end{split}
\end{equation}
and satisfy the following algebraic relations
\begin{equation}\label{eq: 4D D algebra}
	\begin{split}
\{\mathcal{D}^+_\alpha, \bar{\mathcal{D}}^-_{\dot{\alpha}} \} = -4i \partial_{\alpha\dot{\alpha}},
	\qquad
		&\{\bar{\mathcal{D}}^+_{\dot{\alpha}}, \mathcal{D}^-_{\alpha} \}
	=
	4i \partial_{\alpha\dot{\alpha}},
	\\
	\{\mathcal{D}^+_{\alpha}, \mathcal{D}^-_{\beta} \}
	=
	2i \varepsilon_{\alpha\beta} \left( \partial_5 - i \partial_6 \right),
	\qquad
	&
	\{\bar{\mathcal{D}}^+_{\dot{\alpha}}, \bar{\mathcal{D}}^-_{\dot{\beta}} \}
	=
	2i \varepsilon_{\dot{\alpha}\dot{\beta} }
		\left( \partial_5 + i \partial_6 \right).
	\end{split}
\end{equation}	
Covariant harmonic derivatives in the analytic basis are long and contain central-charge derivatives:
\begin{equation}\label{eq: 6D harmonic der}
	\begin{split}
		&\mathcal{D}^{\pm\pm} = \partial^{\pm\pm} 
		-
		 4i \theta^{\pm\alpha} \bar{\theta}^{\pm\dot{\alpha}}\partial_{\alpha\dot{\alpha}}
		+
		\theta^{\pm\alpha} \partial^\pm_{\alpha}
			+
		\bar{\theta}^{\pm\dot{\alpha}} \bar{\partial}^\pm_{\dot{\alpha}}
		\\
		&\qquad\qquad
		\qquad\qquad
		\qquad\qquad
		+
		i\left[ (\theta^\pm)^2 - (\bar{\theta}^\pm)^2 \right] \partial_5
		+
		\left[ (\theta^\pm)^2 + (\bar{\theta}^\pm)^2 \right] \partial_6
		,
		\\
		& \mathcal{D}^0 = \partial^0
		+
			\theta^{+\alpha} \partial^-_{\alpha}
				+
			\bar{\theta}^{+\dot{\alpha}} \bar{\partial}^-_{\dot{\alpha}}
			-
				\theta^{-\alpha} \partial^+_{\alpha}
					-
				\bar{\theta}^{-\dot{\alpha}} \bar{\partial}^+_{\dot{\alpha}}.
	\end{split}	
\end{equation}
Using \eqref{eq: tilde 4D}, one readily checks that the covariant harmonic derivatives \eqref{eq: 6D harmonic der} are real under tilde conjugation, $\widetilde{\mathcal{D}^{\pm\pm}} = \mathcal{D}^{\pm\pm}$.

Finally, we note the standard relation between the integration measures of the full $4D, \mathcal{N}=2$ harmonic superspace and its analytic subspace:
\begin{equation}\label{eq: 4D measures}
	\int d^4x\, d^8\theta\, du = \int d\zeta^{(-4)}\, (\mathcal{D}^+)^4,
	\qquad
	d\zeta^{(-4)} := d^4x_a\, d^4\theta^+\, du,
\end{equation}
where $(\mathcal{D}^+)^4 := \frac{1}{16} (\mathcal{D}^+)^2 (\bar{\mathcal{D}}^+)^2$, with $(\mathcal{D}^+)^2 := \mathcal{D}^{+\alpha} \mathcal{D}^+_\alpha$ and $(\bar{\mathcal{D}}^+)^2 := \bar{\mathcal{D}}^+_{\dot{\alpha}} \bar{\mathcal{D}}^{+\dot{\alpha}}$.

\subsection{Dimensional reduction and mass generation in harmonic superspace}
\label{eq: DR intro}

To perform dimensional reduction of a five-dimensional theory within the harmonic superspace formalism, the extra spatial coordinate $x^6$ is compactified on a circle of radius $r$ with the identification $x^6 \sim x^6 + 2\pi r$. Denoting the coordinates of the $4D, \mathcal{N}=2$ analytic harmonic superspace by
\begin{equation}
	\zeta_a := \left\{ x_a^{\alpha\dot{\alpha}},\, \theta^{+\alpha},\, \bar{\theta}^{+\dot{\alpha}},\, u^\pm_i \right\},
\end{equation}
an arbitrary $5D$ analytic superfield $\Phi(\zeta_a, x_a^6)$ is expanded in a Fourier series directly along the analytic coordinate $x_a^6$:
\begin{equation}\label{eq: KK exp}
	\Phi(\zeta_a, x_a^6) = \frac{1}{\sqrt{2\pi r}} \sum_{n\in\mathbb{Z}} e^{-i m_n x_a^6} \Phi_n(\zeta_a), \qquad m_n = \frac{n}{r}.
\end{equation}
Because the mode expansion is carried out along the analytic coordinate $x_a^6$, this procedure preserves Grassmann analyticity for each individual mode ($\mathcal{D}^+_{\hat{\alpha}} \Phi_n = 0$) and yields three universal effects:

\begin{enumerate}
	\item \textbf{Complexification of analytic prepotentials and CPT doubling.} The reality condition on the original five-dimensional superfield, $\widetilde{\Phi} = \Phi$ (with $\widetilde{x_a^6} = x_a^6$), imposes the relation $\widetilde{\Phi_n} = \Phi_{-n}$ on the Fourier modes. Consequently, while the zero mode $\Phi_0(\zeta_a)$ remains real ($\widetilde{\Phi_0} = \Phi_0$), each massive mode $\Phi_n(\zeta_a)$ with $n \ge 1$ becomes complex. This pairing of modes with opposite momentum signs ($+n$ and $-n$, corresponding to opposite central charge eigenvalues $+Z_n$ and $-Z_n$, with $Z_n = -i m_n$, so that $|Z_n| = m_n$) naturally combines them into a single CPT-self-conjugate massive BPS multiplet.

	\item \textbf{Elongation of harmonic derivatives by mass terms.} Restricting attention to $5D$ theories without a $5D$ central charge ($\partial_5 = 0$), the action of $\partial_6$ on the $n$-th Fourier mode reduces to the substitution $\partial_6 \to -i m_n$. This induces an elongation of the five-dimensional harmonic derivatives $\mathcal{D}^{\pm\pm}_{5D}$ by terms proportional to the mass $m_n$:
\begin{equation}
	\mathcal{D}^{\pm\pm}_{5D} \longrightarrow \mathcal{D}^{\pm\pm}_{m_n} = \mathcal{D}^{\pm\pm}_{4D} 
	-
	i m_n\left[(\theta^\pm)^2 + (\bar{\theta}^\pm)^2\right], \qquad [\mathcal{D}^{++}_{m_n}, \mathcal{D}^{--}_{m_n}] = \mathcal{D}^0.
\end{equation}
Simultaneously, the negatively charged covariant spinor derivatives \eqref{eq: cov der} deform to
\begin{equation}
	\begin{split}
&	\mathcal{D}^-_{m_n\,\alpha} = -\partial^-_\alpha + 4i \bar{\theta}^{-\dot{\alpha}} \partial_{\alpha\dot{\alpha}} + 2i m_n \theta^-_\alpha,
	\\
&			\bar{\mathcal{D}}^-_{m_n\,\dot{\alpha}} = -\bar{\partial}^-_{\dot{\alpha}} - 4i \theta^{-\alpha} \partial_{\alpha\dot{\alpha}} - 2i m_n \bar{\theta}^-_{\dot{\alpha}},
	\end{split}
\end{equation}
while $\mathcal{D}^+_{\hat{\alpha}} = \partial^+_{\hat{\alpha}}$ remains undeformed, realizing the $4D, \mathcal{N}=2$ supersymmetry algebra with central charge saturated at the BPS bound $|Z_n| = m_n$.
Similarly, on the conjugate mode $\Phi_{-n}$ ($\partial_6 \to +im_n$), the derivatives deform to $\mathcal{D}^{\pm\pm}_{-m_n}$ and $\mathcal{D}^-_{-m_n\,\hat{\alpha}}$.

 A direct consequence of this deformation is that gauge symmetry remains manifest at the massive level: any $5D$ gauge transformation of the form $\delta \Phi^{++} = \mathcal{D}^{++}_{5D} \Lambda$ automatically reduces to a manifest $4D$ massive gauge transformation,
\begin{equation}\label{eq: gauge uni}
	\delta \Phi^{++}_n = \mathcal{D}^{++}_{m_n} \Lambda_n.
\end{equation}

\item \textbf{Universal action decomposition.} Since the analytic shift $x^6 \to x_a^6$ differs from $x^6$ by a nilpotent Grassmann bilinear, the corresponding change of variables has unit Jacobian in the full superspace measure ($d^4x\,dx^6\,d^8\theta\,du = d^4x_a\,dx_a^6\,d^8\theta\,du$). Integrating over the compactified coordinate $x_a^6$ and using the orthogonality of the Fourier harmonics therefore splits any quadratic five-dimensional action into a massless zero-mode sector plus an infinite tower of decoupled massive four-dimensional $\mathcal{N}=2$ BPS actions:
\begin{equation}
	S_{5D}[\Phi] = S_0[\Phi_0] + \sum_{n=1}^{\infty} S_n\left[\Phi_n, \widetilde{\Phi}_n; \mathcal{D}^{\pm\pm}_{m_n}\right].
\end{equation}

\end{enumerate}

The above construction establishes a universal prescription
for Kaluza--Klein reduction in harmonic superspace. Its
essential ingredients---the Fourier expansion in the
analytic basis, the induced central-charge deformation
of the covariant derivatives, the pairing of modes required
by the higher-dimensional reality condition, and the
corresponding decomposition of the quadratic action---are
independent of the spin and tensor structure of the analytic
superfields. The details of the resulting four-dimensional
field content depend on the particular higher-dimensional
multiplet, whereas the Kaluza--Klein mechanism itself remains
the same. In the following sections, we apply this general
prescription to massless $5D,\mathcal N=1$ higher-spin
multiplets.

\section{$5D, \mathcal{N}=1$ massless higher-spin models and reduction strategy}\label{sec: 5D HS}

In this section, we provide a brief overview of the superfield formulation of $5D, \mathcal{N}=1$ massless higher-spin theories in harmonic superspace, first constructed in the work \cite{Buchbinder:2025yef}.
These theories are a natural generalization of the $4D,\mathcal{N}=2$ higher-spin theories elaborated in \cite{Buchbinder:2021ite, Buchbinder:2022kzl, Buchbinder:2022vra}. 
To describe the structure of these $5D$ theories, we follow the logic of the exposition in the review \cite{Buchbinder:2025ceg}.

\subsection{Prepotential structure}

An off-shell $5D, \mathcal{N}=1$ spin-$s$ multiplet is described by  a superdifferential operator of order $s-1$.
In complete analogy with the $4D, \mathcal{N}=2$ higher-spin formulation \cite{Buchbinder:2021ite}, this operator encodes the linearized deformation of the harmonic derivative $D^{++}$ in the analytic basis, with $h^{++}$ denoting unconstrained analytic prepotentials and $G^{++}$ their rigid-supersymmetry-invariant counterparts\footnote{Here and below, $\hat{a}(n) := (\hat{a}_1 \dots \hat{a}_n)$ denotes a totally symmetric set of $n$ five-dimensional vector indices.
}: 
\begin{equation}\label{H}
	\begin{split}
		\hat{\mathcal{H}}_s^{++}
		=&\;
		\left( h^{++\ah(s-1)}\partial_{\ah}
		+
		 h^{++\ah(s-2)\hat{\alpha}+}\partial^-_{\hat{\alpha}}
		 +
		  h^{++\ah(s-2)5}\partial_5
		\right)
		\partial_{\ah_1}\cdots\partial_{\ah_{s-2}}
		\\
		=&\;
				\left( G^{++\ah(s-1)}\partial_{\ah}
		+
		G^{++\ah(s-2)\hat{\alpha}+}D^-_{\hat{\alpha}}
		+
		G^{++\ah(s-2)5}\partial_5
		\right)
		\partial_{\ah_1}\cdots\partial_{\ah_{s-2}}.
	\end{split}
\end{equation}
It is important to emphasise that $\partial_5$
 corresponds to the 5D central charge, while the associated vielbein admits an
  interpretation as a gauge field with respect to translations of this coordinate. All superfields in the operator are independent of 
$x^5$.

 In the operator \eqref{H}, the  superfields $h^{++}$  are analytic, while the $G^{++}$ superfields satisfy the following spinor constraints
\begin{equation}\label{constr}
	\begin{split}
		&	D^+_{\alh}G^{++\ah(s-1)}=2i\,\gamma^{(\ah_1}_{\alh\beh}G^{++\ah_2\dots\ah_{s-1})\beh+},
		\\
		[D^+_{\hat{\alpha}}, \hat{\mathcal{H}}^{++}_s] = 0
	\qquad \Rightarrow \qquad	&	D^+_{\alh}G^{++5\,\ah(s-2)}=2i\,\varepsilon_{\alh\beh}G^{++\ah(s-2)\beh+},
		\\
		&	D^+_{\alh}G^{++\ah(s-2)\beh+}=0 .
	\end{split}
\end{equation}
The relations between the $G^{++}$ superfields and the analytic prepotentials are given by
\begin{equation}\label{Gh}
	\begin{split}
		&G^{++\ah(s-1)}=h^{++\ah(s-1)}
		-
		2i\theta^{-\alh}\gamma^{(\ah_1}_{\alh\beh}h^{++\ah_2\dots\ah_{s-1}) \beh+},
		\\
		&
		G^{++\hat{a}(s-2)\hat{\alpha}+} 
		=
		-
		h^{++\hat{a}(s-2)\hat{\alpha}+} ,
		\\
		&G^{++5\ah(s-2)}=h^{++5\ah(s-2)}-2ih^{++\ah(s-2) \alh+} \theta^-_{\alh}.
	\end{split}
\end{equation}
By construction, the superfields $G^{++}$ are invariant under rigid $5D, \mathcal{N}=1$ supersymmetry ($\delta_\epsilon G^{++} = 0$). Varying the relations \eqref{Gh} with $\delta_\epsilon \theta^{-\hat{\alpha}} = \epsilon^{-\hat{\alpha}} := \epsilon^{\hat{\alpha}i} u^-_i$ therefore yields the rigid supersymmetry transformations of the analytic prepotentials $h^{++}$:
\begin{equation}\label{eq: 5D susy}
	\begin{split}
		&\delta_\epsilon h^{++\hat{a}(s-1)} 
		= 
		2i\,\epsilon^{-\hat{\alpha}} \gamma^{(\hat{a}_1}_{\hat{\alpha}\hat{\beta}} h^{++\hat{a}_2\dots\hat{a}_{s-1})\hat{\beta}+},
		\\
		&\delta_\epsilon h^{++\hat{a}(s-2)\hat{\alpha}+} = 0,
		\\
		&\delta_\epsilon h^{++5\hat{a}(s-2)} 
		= 
		2i\, h^{++\hat{a}(s-2)\hat{\alpha}+} \epsilon^-_{\hat{\alpha}}.
	\end{split}
\end{equation}
Since $\epsilon^{-\hat{\alpha}}$ does not depend on $\theta^-$, these transformations explicitly preserve analyticity.

\medskip

The superfields $G^{++\ah(s-1)}$, $G^{++5\,\ah(s-2)}$, and $h^{++\ah(s-2)\alh+}$ are symmetric and traceless; the fermionic superfield is additionally $\gamma$-traceless, 
\begin{equation}
	(\gamma_{\ah_1})_{\alh\beh}h^{++(\hat{a}_1\ah_2\dots \ah_{s-2})\beh+}=0.
\end{equation}

Moreover, all superfields obey reality conditions under the tilde conjugation \eqref{eq: tilde u}. In particular, the bosonic analytic prepotentials are real,
\begin{equation}
	\widetilde{h^{++\hat{a}(s-1)}} = h^{++\hat{a}(s-1)},
	\qquad
	\widetilde{h^{++5\hat{a}(s-2)}} = h^{++5\hat{a}(s-2)},
\end{equation}
while the fermionic prepotential $h^{++\hat{a}(s-2)\hat{\alpha}+}$ satisfies the $5D$ symplectic Majorana reality condition under tilde conjugation (which in $4D$ spinor notations swaps undotted and dotted spinor indices, cf.~\eqref{eq: tilde 4D}). The same reality conditions hold for the supersymmetry-invariant superfields $G^{++}$ and for the analytic gauge parameters $\lambda$ introduced below.

\subsection{Gauge transformations and invariant action}

The linearized gauge transformations of the $5D, \mathcal{N}=1$ spin-$s$ prepotentials are encoded in the transformation of the superdifferential operator \eqref{H}:
\begin{equation}\label{eq: 5D gauge H}
	\delta_\Lambda \hat{\mathcal{H}}_s^{++} = [D^{++}, \hat{\Lambda}_s],
\end{equation}
where $\hat{\Lambda}_s$ is an analytic ($[D^+_{\hat{\alpha}}, \hat{\Lambda}_s] = 0$) superdifferential operator of order $s-1$:
\begin{equation}\label{eq: Lambda 5D}
	\begin{split}
		\hat{\Lambda}_s 
		&= 
		\left(
		\lambda^{\ah(s-1)} \partial_{\ah}
		+
		\lambda^{\ah(s-2)\alh+} \partial^-_{\alh}
		+
		\lambda^{5\ah(s-2)} \partial_5
		\right)
		\partial_{\ah_1}\cdots\partial_{\ah_{s-2}}
		\\
		&=
		\left(
			\Lambda^{\ah(s-1)} \partial_{\ah}
		+
		\Lambda^{\ah(s-2)\alh+} D^-_{\alh}
		+
		\Lambda^{5\ah(s-2)} \partial_5
		\right)
		\partial_{\ah_1}\cdots\partial_{\ah_{s-2}}.
	\end{split}
\end{equation}
All analytic gauge parameters $\lambda^{\ah(s-1)}$, $\lambda^{5\ah(s-2)}$, and $\lambda^{\ah(s-2)\alh+}$ are $x^5$-independent, symmetric, and traceless, with $\lambda^{\ah(s-2)\alh+}$ additionally satisfying the $\gamma$-tracelessness condition $(\gamma_{\ah})_{\alh\beh} \lambda^{\ah\ah_2\dots\ah_{s-2}\beh+} = 0$. The parameters $\Lambda$ are related to $\lambda$ by the same formulas \eqref{Gh} as $G^{++}$ to $h^{++}$, and therefore satisfy the analyticity constraints \eqref{constr} and are invariant under rigid $5D, \mathcal{N}=1$ supersymmetry.

Evaluating the commutator \eqref{eq: 5D gauge H} in the analytic basis yields the linearized gauge transformations of the unconstrained analytic prepotentials:
\begin{equation}\label{eq: 5D gauge h}
	\begin{split}
		&\delta_\Lambda h^{++\ah(s-1)} 
		= 
		D^{++} \lambda^{\ah(s-1)} 
		- 
		2i\, \theta^{+\alh} \gamma^{(\ah_1}_{\alh\beh} \lambda^{\ah_2\dots\ah_{s-1})\beh+},
		\\
		&\delta_\Lambda h^{++\ah(s-2)\alh+} 
		= 
		D^{++} \lambda^{\ah(s-2)\alh+},
		\\
		&\delta_\Lambda h^{++5\ah(s-2)} 
		= 
		D^{++} \lambda^{5\ah(s-2)} 
		+ 
		2i\, \theta^+_{\alh} \lambda^{\ah(s-2)\alh+}.
	\end{split}
\end{equation}
Note that for $s \ge 3$, the right-hand side of $\delta_\Lambda h^{++\ah(s-1)}$ is automatically traceless due to the $\gamma$-tracelessness of $\lambda^{\ah(s-2)\beh+}$. Equivalently, in terms of the supersymmetry-invariant superfields $G^{++}$, the gauge transformations take the compact form
\begin{equation}\label{eq: 5D gauge G}
	\begin{split}
&	\delta_\Lambda G^{++\ah(s-1)} = D^{++} \Lambda^{\ah(s-1)},
	\\
&	\delta_\Lambda G^{++\ah(s-2)\alh+} = D^{++} \Lambda^{\ah(s-2)\alh+},
	\\
&	\delta_\Lambda G^{++5\ah(s-2)} = D^{++} \Lambda^{5\ah(s-2)}.
	\end{split}
\end{equation}

To construct the invariant action, one introduces the negatively charged counterpart $\hat{\mathcal{H}}_s^{--}$ of the operator \eqref{H}, obtained by replacing the superfields $G^{++}$ with $G^{--}$. It is uniquely determined in terms of $\hat{\mathcal{H}}_s^{++}$ by the harmonic zero-curvature condition
\begin{equation}\label{eq: 5D zero curv}
	[D^{++}, \hat{\mathcal{H}}_s^{--}] = [D^{--}, \hat{\mathcal{H}}_s^{++}].
\end{equation}
In particular, for the bosonic supersymmetry-invariant superfields entering the action, eq.~\eqref{eq: 5D zero curv} reduces to the standard harmonic differential equations
\begin{equation}
	\begin{split}
	&D^{++} G^{--\hat{a}(s-1)} = D^{--} G^{++\hat{a}(s-1)},
	\\
	&D^{++} G^{--5\hat{a}(s-2)} = D^{--} G^{++5\hat{a}(s-2)}.
	\end{split}
\end{equation}

In terms of these superfields, the quadratic gauge-invariant action for a massless $5D, \mathcal{N}=1$ higher-spin supermultiplet of integer spin $s \ge 2$ takes the form \cite{Buchbinder:2025yef}
\begin{equation}\label{S5}
	S_{5D}=
	(-1)^{s+1} \int d^5x\,d^8\theta\,du\,\Big(G^{++\ah(s-1)}G^{--}_{\ah(s-1)}
	+ \frac{2s-1}{s-1}\,G^{++5\,\ah(s-2)}G^{--5}_{\ah(s-2)}\Big). 
\end{equation}
Here, the relative coefficient $\frac{2s-1}{s-1}$ between the leading higher-spin term and the central-charge compensator term $G^{++5\,\hat{a}(s-2)} G^{--5}_{\hat{a}(s-2)}$ is uniquely fixed by invariance under the linearized gauge transformations \eqref{eq: 5D gauge G}.

Passing to the central basis, where $D^{\pm\pm} = \partial^{\pm\pm}$, and solving the harmonic zero-curvature equations in terms of the harmonic Green's function $\frac{1}{(u^+_1 u^+_2)^2}$ of $\partial^{++}$ on $S^2$ \cite{18, Galperin:1985de, Galperin:1985bj}, one can eliminate the negatively charged superfields $G^{--}$ and rewrite the action \eqref{S5} directly in terms of $G^{++}$:
\begin{equation}\label{S5 HD}
	\begin{split}
		S_{5D}=
		(-1)^{s+1} \int d^5x\,d^8\theta\,du_1 du_2  \frac{1}{(u^+_1 u^+_2)^2}\,\Big[
		&G^{++\ah(s-1)} (u_1)G^{++}_{\ah(s-1)}(u_2)
		\\&
		+
		\frac{2s-1}{s-1}\,G^{++5\,\ah(s-2)} (u_1)
		G^{++5}_{\ah(s-2)}(u_2)
		\Big].
	\end{split} 
\end{equation}
Note that in this form the action is local in the central-basis superspace coordinates $(x, \theta)$ but nonlocal in harmonics, with the two superfields evaluated at different points $u_1, u_2$ on $S^2$.

\medskip

After imposing the Wess--Zumino gauge, the prepotentials off shell contain equal numbers of bosonic and fermionic degrees of freedom,
\begin{equation}\label{eq: 5D off shell dof}
	\begin{split}
		N_b = N_f 
		&= \frac{8s (2s^2+1)}{3} ,
	\end{split}
\end{equation}
 which gives $48_B + 48_F$ for linearized $5D$ supergravity ($s=2$) and $152_B + 152_F$ for the spin-$3$ multiplet.

\medskip

On shell, a massless $5D, \mathcal{N}=1$ higher-spin supermultiplet of integer spin $s \ge 2$ propagates $4s_B + 4s_F$ real degrees of freedom (see also Appendix~\ref{app:bps-reps}). Under the massless $5D$ little group $SO(3) \simeq SU(2)$, these states organize into the representation 
$$[(s),\, 2(s-\tfrac{1}{2}),\, (s-1)]$$
 (with $s=2$ corresponding to linearized $5D$ Poincar\'e supergravity). Upon Kaluza--Klein compactification on $S^1$, this $SU(2)$ multiplet structure directly governs the decomposition into $4D, \mathcal{N}=2$ spin sectors and the resulting massive BPS spectrum.

\subsection{Strategy of the $5D \to 4D$ reduction}\label{sec: reduction-strategy}

Having established the general Kaluza--Klein reduction
prescription in Section~\ref{eq: DR intro}, we now apply it
to the massless $5D,\mathcal N=1$ higher-spin multiplets
described above. Although the explicit $4D,\mathcal N=2$
formulas become progressively more cumbersome with
increasing spin, the reduction follows the same four-step
strategy for any integer spin $s\geq2$. The first two
steps determine the irreducible $4D$ prepotentials and
their gauge and supersymmetry transformations, while
the third derives the corresponding $4D$ quadratic
action. The final step implements the universal
Kaluza--Klein prescription of Section~\ref{eq: DR intro}.

\begin{enumerate}
	\item \textbf{Decomposition of the analytic operator $\hat{\mathcal{H}}_s^{++}$}
	
	All unconstrained analytic prepotentials $h^{++}$ and their rigid-supersymmetry-invariant counterparts $G^{++}$ (related by~\eqref{Gh}) sit inside the single order-$(s-1)$ superdifferential operator $\hat{\mathcal{H}}_s^{++}$~\eqref{H}. Splitting the $5D$ vector index as $\hat{a} = (a, 6)$ and solving the $5D$ vector tracelessness and $\gamma$-tracelessness constraints, we decompose $\hat{\mathcal{H}}_s^{++}$ into irreducible representations of the $4D$ Lorentz group. This fixes the independent $4D$ prepotentials, the explicit expressions for $G^{++}$ in terms of $h^{++}$, and the corresponding $4D$ spinor constraints following from~\eqref{constr}.
	
	\item \textbf{Gauge and supersymmetry transformations}
	
	Writing the $5D$ harmonic derivative in $4D$ notation as $\mathcal{D}^{++}$~\eqref{eq: 6D harmonic der}, we extract all linearized gauge transformations from the single commutator
	\begin{equation*}
		\delta_\Lambda \hat{\mathcal{H}}_s^{++} = [\mathcal{D}^{++}, \hat{\Lambda}_s],
	\end{equation*}
	where the analytic gauge-parameter operator $\hat{\Lambda}_s$~\eqref{eq: Lambda 5D} is decomposed into irreducible $4D$ components identically to $\hat{\mathcal{H}}_s^{++}$ (cf.~\eqref{eq: 5D gauge H}--\eqref{eq: 5D gauge G}). 
	Equating the independent $4D$ Lorentz structures
	then yields the gauge transformations of all
	component prepotentials $\delta G^{++} = \mathcal{D}^{++}\Lambda$, while the rigid supersymmetry
	transformations follow from $\delta_\epsilon G^{++}=0$.
	
	\item \textbf{Reduction of the quadratic action}
	
According to the discussion in Section~\ref{eq: DR intro},
all $4D$ quadratic actions arise directly from the single
two-term $5D$ functional~\eqref{S5} (with
$d^5x=d^4x\,dx^6$ and $G^{--}$ fixed by
\eqref{eq: 5D zero curv}). They are obtained by substituting
the irreducible $4D$ decomposition of $G^{++}$ found in
Step~1, determining the corresponding $G^{--}$ from the
zero-curvature equation, and converting $4D$ vector
contractions into $SL(2,\mathbb C)$ spinor notation.

	\item \textbf{Application of the universal Kaluza--Klein
		prescription}
	
	Finally, we apply the general Kaluza--Klein prescription
	of Section~\ref{eq: DR intro} to the irreducible $4D$
	prepotentials and gauge parameters obtained in the
	previous steps. The Fourier expansion is performed along
	the compact analytic coordinate $x_a^6$, with the
	pairing of modes with opposite momenta and the resulting
	central-charge deformations of the harmonic and spinor
	derivatives implemented as described in
	Section~\ref{eq: DR intro}.
	
	For fermionic prepotentials, the tilde conjugation
	additionally interchanges dotted and undotted spinor
	indices (cf.~\eqref{eq: tilde 4D}). The superfields
	$\mathcal{G}^{--}$ and $\widetilde{\mathcal{G}}^{--}$
	entering the resulting massive quadratic action are
	determined by the corresponding deformed zero-curvature
	equations:
	\begin{equation*}
		\mathcal{D}^{++}_{m_n}\mathcal{G}^{--}
		=
		\mathcal{D}^{--}_{m_n}\mathcal{G}^{++},
		\qquad
		\mathcal{D}^{++}_{-m_n}\widetilde{\mathcal{G}}^{--}
		=
		\mathcal{D}^{--}_{-m_n}\widetilde{\mathcal{G}}^{++}.
	\end{equation*}
	
\end{enumerate}

In what follows, we carry out this four-step procedure explicitly in both the massless and massive regimes. We begin with the simplest case $s = 2$ (linearized $5D, \mathcal{N}=1$ Poincar\'e supergravity) in Section~\ref{sec: spin-2}, then work through the spin-$3$ supermultiplet in Section~\ref{sec: spin-3}, and finally extend the reduction to an arbitrary integer spin $s \ge 2$ in Section~\ref{sec: gen case}.

\newpage

\section{Reduction of linearized supergravity}
\label{sec: spin-2}

We begin by applying the four-step strategy of Section~\ref{sec: reduction-strategy} to the simplest case $s=2$, corresponding to linearized $5D, \mathcal{N}=1$ Poincar\'e supergravity. While the quadratic action for the massive $4D, \mathcal{N}=2$ BPS supergravity multiplet was previously proposed in~\cite{Zaigraev:2026ndg}, here we carry out a systematic and self-contained analysis of the reduction within the superdifferential operator framework. In particular, we explicitly work out the structure of the reduced analytic prepotentials $h^{++}$, the supersymmetry-invariant superfields $G^{++}$ (together with their spinor and half-analyticity constraints), the linearized gauge and rigid supersymmetry transformations, and the resulting actions in both the massless ($m=0$) and massive BPS ($m \neq 0$) limits. This detailed $s=2$ treatment also sets up the notation and structural patterns that will be generalized to arbitrary integer spin $s \ge 3$ in Sections~\ref{sec: spin-3} and~\ref{sec: gen case}.

\subsection{Analytic prepotentials, invariant superfields, and symmetries}

\subsection*{Analytic prepotentials and their properties.}

For $s=2$, the $5D$ analytic superdifferential operator~\eqref{H} expressed in terms of unconstrained analytic prepotentials reads
\begin{equation}\label{eq: spin 2 an op}
	\hat{\mathcal{H}}_2^{++} 
	= 
	h^{++\hat{a}}\partial_{\hat{a}} 
	+ 
	h^{++\hat{\alpha}+}\partial^-_{\hat{\alpha}} 
	+ 
	h^{++5}\partial_5.
\end{equation}
Splitting the $5D$ indices as $\hat{a} = (a, 6)$ and $\hat{\alpha} = (\alpha, \dot{\alpha})$, the prepotentials decompose as
\begin{equation}
	h^{++\hat{a}} \to \{h^{++a},\, h^{++6}\},
	\qquad
	h^{++5} \to h^{++5},
	\qquad
	h^{++\hat{\alpha}+} \to \{h^{++\alpha+},\, -\bar{h}^{++\,+}_{\dot{\alpha}}\}.
\end{equation}
Converting the $4D$ vector index to bispinor indices via~\eqref{eq: vect and spinor}, we obtain
\begin{equation}
	\hat{\mathcal{H}}_2^{++} 
	= 
	h^{++\alpha\dot{\alpha}}\partial_{\alpha\dot{\alpha}} 
	+ 
	h^{++\alpha+}\partial^-_\alpha 
	+ 
	\bar{h}^{++\dot{\alpha}+}\bar{\partial}^-_{\dot{\alpha}} 
	+ 
	h^{++5}\partial_5 
	+ 
	h^{++6}\partial_6.
\end{equation}
Thus, the reduced theory is parameterized by five unconstrained $4D$ analytic prepotentials:
\begin{equation}\label{eq: spin2 prepot set}
	\underbrace{\{h^{++\alpha\dot{\alpha}},\, h^{++\alpha+},\, \bar{h}^{++\dot{\alpha}+},\, h^{++5}\}}_{\mathbf{s=2}\;\text{(supergravity)}}
	\;\oplus\;
	\underbrace{\{h^{++6}\}}_{\mathbf{s=1}\;\text{(KK vector)}},
\end{equation}
which retain their $x_a^6$-dependence prior to the Kaluza--Klein expansion.

\smallskip

	The subset
	$\{h^{++\alpha\dot{\alpha}}, h^{++\alpha+}, \bar{h}^{++\dot{\alpha}+}, h^{++5}\}$ forms the analytic prepotential multiplet of linearized $4D, \mathcal{N}=2$ supergravity~\cite{Galperin:1987em, Zupnik:1998td, Ivanov:2024gjo} (with $h^{++5}$ serving as the central-charge conformal compensator), while the additional scalar prepotential $h^{++6}$ corresponds to the Kaluza--Klein Abelian vector multiplet.
	
	\smallskip

 Under tilde conjugation~\eqref{eq: tilde 4D}, the bosonic prepotentials are real and the spinor prepotentials form a conjugate pair (descending from the $5D$ symplectic Majorana condition):
	\begin{equation}\label{eq: spin2 h reality}
		\begin{split}
			&\widetilde{h^{++\alpha\dot{\alpha}}} = h^{++\alpha\dot{\alpha}},
			\qquad
			\widetilde{h^{++5}} = h^{++5},
			\qquad
			\widetilde{h^{++6}} = h^{++6},
			\\
			&\widetilde{h^{++\alpha+}} = \bar{h}^{++\dot{\alpha}+},
			\qquad
			\widetilde{\bar{h}^{++\dot{\alpha}+}} = -h^{++\alpha+}.
		\end{split}
	\end{equation}
	In particular, $\widetilde{\widetilde{(\cdot)}} = +(\cdot)$ on the bosonic prepotentials (even $U(1)$ charge) and $\widetilde{\widetilde{(\cdot)}} = -(\cdot)$ on the fermionic ones (odd $U(1)$ charge).

The linearized gauge transformations of the analytic prepotentials follow directly from $\delta \hat{\mathcal{H}}_2^{++} = [\mathcal{D}^{++}, \hat{\Lambda}_2]$, where the analytic gauge-parameter operator reads
\begin{equation}
	\hat{\Lambda}_2 
	= 
	\lambda^{\alpha\dot{\alpha}} \partial_{\alpha\dot{\alpha}} 
	+ 
	\lambda^{\alpha+} \partial^-_\alpha 
	+ 
	\bar{\lambda}^{\dot{\alpha}+} \bar{\partial}^-_{\dot{\alpha}} 
	+ 
	\lambda^5 \partial_5 
	+ 
	\lambda^6 \partial_6.
\end{equation}
All parameters $\lambda^M$ are analytic and independent of $x^5$ (while retaining their $x_a^6$-dependence), and obey the same reality conditions~\eqref{eq: spin2 h reality} as $h^{++M}$. Using the explicit form of $\mathcal{D}^{++}$ in~\eqref{eq: 6D harmonic der} (and keeping $\theta^\pm, \bar{\theta}^\pm$ on the left throughout), we find
\begin{equation}\label{eq: gauge h spin2}
	\begin{split}
		&\delta h^{++\alpha\dot{\alpha}} 
		= 
		\mathcal{D}^{++} \lambda^{\alpha\dot{\alpha}} 
		+ 
		4i\,\theta^{+\alpha} \bar{\lambda}^{\dot{\alpha}+} 
		- 
		4i\,\bar{\theta}^{+\dot{\alpha}} \lambda^{\alpha+},
		\\
		&\delta h^{++\alpha+} = \mathcal{D}^{++} \lambda^{\alpha+},
		\qquad
		\delta \bar{h}^{++\dot{\alpha}+} = \mathcal{D}^{++} \bar{\lambda}^{\dot{\alpha}+},
		\\
		&\delta h^{++5} 
		= 
		\mathcal{D}^{++} \lambda^5 
		+
		2i\,\theta^+_\alpha \lambda^{\alpha+} 
		+
		2i\,\bar{\theta}^+_{\dot{\alpha}} \bar{\lambda}^{\dot{\alpha}+},
		\\
		&\delta h^{++6} 
		= 
		\mathcal{D}^{++} \lambda^6 
		+ 
		2\,\theta^+_\alpha \lambda^{\alpha+}
		-
		2\,\bar{\theta}^+_{\dot{\alpha}} \bar{\lambda}^{\dot{\alpha}+}.
	\end{split}
\end{equation}

\subsection*{Supersymmetry-invariant superfields $G^{++}$.}

Rewriting the analytic operator $\hat{\mathcal{H}}_2^{++}$  \eqref{eq: spin 2 an op} in terms of the 4D covariant spinor derivatives~\eqref{eq: cov der},
\begin{equation}
	\hat{\mathcal{H}}_2^{++} 
	= 
	G^{++\alpha\dot{\alpha}}\partial_{\alpha\dot{\alpha}} 
	+ 
	G^{++\alpha+}\mathcal{D}^-_\alpha 
	+ 
	\bar{G}^{++\dot{\alpha}+}\bar{\mathcal{D}}^-_{\dot{\alpha}} 
	+ 
	G^{++5}\partial_5 
	+ 
	G^{++6}\partial_6,
\end{equation}
we obtain the explicit relations~\eqref{Gh} between the rigid-supersymmetry-invariant superfields $G^{++}$ and the analytic prepotentials $h^{++}$:
\begin{equation}\label{eq: 4D sugra G vs h}
	\begin{split}
		&G^{++\alpha\dot{\alpha}} = h^{++\alpha\dot{\alpha}} + 4i\,\theta^{-\alpha}\bar{h}^{++\dot{\alpha}+} - 4i\,\bar{\theta}^{-\dot{\alpha}} h^{++\alpha+},
		\\
		&G^{++\alpha+} = -h^{++\alpha+}, 
		\qquad 
		\bar{G}^{++\dot{\alpha}+} = -\bar{h}^{++\dot{\alpha}+},
		\\
		&G^{++5} = h^{++5} + 2i\,\theta^-_\alpha h^{++\alpha+} + 2i\,\bar{\theta}^-_{\dot{\alpha}}\bar{h}^{++\dot{\alpha}+},
		\\
		&G^{++6} = h^{++6} + 2\,\theta^-_\alpha h^{++\alpha+} - 2\,\bar{\theta}^-_{\dot{\alpha}}\bar{h}^{++\dot{\alpha}+}.
	\end{split}
\end{equation}
These superfields obey the same reality conditions~\eqref{eq: spin2 h reality} as $h^{++}$. While the superfields $$\{G^{++\alpha\dot{\alpha}}, G^{++\alpha+}, \bar{G}^{++\dot{\alpha}+}, G^{++5}\}$$
 match linearized $4D, \mathcal{N}=2$ supergravity~\cite{Ivanov:2024gjo}, the Kaluza--Klein prepotential $h^{++6}$ necessarily mixes with the spinor prepotentials through explicit $\theta^-, \bar{\theta}^-$ terms in $G^{++6}$.
 
By construction, the bosonic superfields $G^{++}$ are not analytic; the analyticity condition on the operator $ \hat{\mathcal{H}}_2^{++}$ (equivalently, the reduction of~\eqref{constr}) yields the $4D$ spinor constraints
\begin{equation}\label{eq: 4D s=2 constraints}
	\begin{split}
		\mathcal{D}^+_\alpha G^{++\beta\dot{\beta}} = -4i\,\delta_\alpha^\beta \bar{G}^{++\dot{\beta}+} = 4i\,\delta_\alpha^\beta \bar{h}^{++\dot{\beta}+},
		\qquad
		&\bar{\mathcal{D}}^+_{\dot{\alpha}} G^{++\beta\dot{\beta}} = 4i\,\delta_{\dot{\alpha}}^{\dot{\beta}} G^{++\beta+} = -4i\,\delta_{\dot{\alpha}}^{\dot{\beta}} h^{++\beta+},
		\\
		\mathcal{D}^+_\alpha G^{++5} = 2i\,\varepsilon_{\alpha\beta} G^{++\beta+} = -2i\,h^{++\,+}_\alpha,
		\qquad
		&\bar{\mathcal{D}}^+_{\dot{\alpha}} G^{++5} = 2i\,\varepsilon_{\dot{\alpha}\dot{\beta}} \bar{G}^{++\dot{\beta}+} = -2i\,\bar{h}^{++\,+}_{\dot{\alpha}},
		\\
		\mathcal{D}^+_\alpha G^{++6} = 2\,\varepsilon_{\alpha\beta} G^{++\beta+} = -2\,h^{++\,+}_\alpha,
		\qquad
		&\bar{\mathcal{D}}^+_{\dot{\alpha}} G^{++6} = -2\,\varepsilon_{\dot{\alpha}\dot{\beta}} \bar{G}^{++\dot{\beta}+} = 2\,\bar{h}^{++\,+}_{\dot{\alpha}},
	\end{split}
\end{equation}
along with the analyticity of the spinor superfields, $\mathcal{D}^+_{\hat{\alpha}} G^{++\beta+} = \mathcal{D}^+_{\hat{\alpha}} \bar{G}^{++\dot{\beta}+} = 0$.

Forming the complex combinations associated with the $4D$ central charge $Z = -(P_5 - iP_6) = \partial_6 + i\partial_5$,
\begin{equation}\label{eq: central charge G++}
	\begin{split}
		G^{++Z} &:= G^{++5} + i G^{++6} = (h^{++5} + i h^{++6}) + 4i\,\theta^-_\alpha h^{++\alpha+},
		\\
		G^{++\bar{Z}} &:= G^{++5} - i G^{++6} = (h^{++5} - i h^{++6}) + 4i\,\bar{\theta}^-_{\dot{\alpha}} \bar{h}^{++\dot{\alpha}+} = \widetilde{G^{++Z}},
	\end{split}
\end{equation}
we observe that they satisfy the \emph{half-analyticity conditions}\footnote{Half-analyticity also underlies the formulation of $4D, \mathcal{N}=2$ superconformal multiplets in harmonic superspace~\cite{Ivanov:2024gjo, Ivanov:2024bsb, Ivanov:2025gvs, Ivanov:2026jdx} and allows generalization to curved harmonic superspace~\cite{Galperin:1987em, Ivanov:2025gvs}.}
\begin{equation}\label{eq: half an G++Z}
	\bar{\mathcal{D}}^+_{\dot{\alpha}} G^{++Z} = 0,
	\qquad
	\mathcal{D}^+_\alpha G^{++\bar{Z}} = 0,
\end{equation}
being independent of $\bar{\theta}^-$ and $\theta^-$, respectively.

In terms of $G^{++M}$ ($M = \alpha\dot{\alpha}, \alpha+, \dot{\alpha}+, 5, 6$), the gauge transformations~\eqref{eq: gauge h spin2} take the compact homogeneous form
\begin{equation}\label{eq: G++ transf 4D}
	\delta G^{++M} = \mathcal{D}^{++} \Lambda^M,
\end{equation}
where the redefined parameters $\Lambda^M$ are expressed through $\lambda^M$ by the exact same formulas~\eqref{eq: 4D sugra G vs h} as $G^{++M}$ through $h^{++M}$, and thus obey the same constraints~\eqref{eq: 4D s=2 constraints}. In particular, $\Lambda^Z := \Lambda^5 + i\Lambda^6$ and $\Lambda^{\bar{Z}} := \Lambda^5 - i\Lambda^6$ are half-analytic ($\bar{\mathcal{D}}^+_{\dot{\alpha}}\Lambda^Z = \mathcal{D}^+_\alpha\Lambda^{\bar{Z}} = 0$), and
\begin{equation}\label{eq: GZ gauge}
	\delta G^{++Z} = \mathcal{D}^{++} \Lambda^Z,
	\qquad
	\delta G^{++\bar{Z}} = \mathcal{D}^{++} \Lambda^{\bar{Z}}.
\end{equation}

Finally, varying~\eqref{eq: 4D sugra G vs h} under $\delta_\epsilon G^{++M} = 0$ with $\delta_\epsilon \theta^{-\alpha} = \epsilon^{-\alpha}$ and $\delta_\epsilon \bar{\theta}^{-\dot{\alpha}} = \bar{\epsilon}^{-\dot{\alpha}}$ yields the rigid $4D, \mathcal{N}=2$ supersymmetry transformations of the analytic prepotentials (equivalently, the reduction of~\eqref{eq: 5D susy}):
\begin{equation}\label{eq: susy h spin2}
	\begin{split}
		&\delta_\epsilon h^{++\alpha\dot{\alpha}} 
		= 
		-4i\,\epsilon^{-\alpha} \bar{h}^{++\dot{\alpha}+} 
		+ 
		4i\,\bar{\epsilon}^{-\dot{\alpha}} h^{++\alpha+},
		\\
		&\delta_\epsilon h^{++\alpha+} = 0,
		\qquad
		\delta_\epsilon \bar{h}^{++\dot{\alpha}+} = 0,
		\\
		&\delta_\epsilon h^{++5} 
		= 
		-2i\,\epsilon^-_\alpha h^{++\alpha+}
		- 
		2i\,\bar{\epsilon}^-_{\dot{\alpha}} \bar{h}^{++\dot{\alpha}+},
		\\
		&\delta_\epsilon h^{++6} 
		= 
		-2\,\epsilon^-_\alpha h^{++\alpha+} 
		+ 
		2\,\bar{\epsilon}^-_{\dot{\alpha}} \bar{h}^{++\dot{\alpha}+}.
	\end{split}
\end{equation}
Since $\epsilon^{-\hat{\alpha}}$ is analytic, these laws preserve the analyticity of $h^{++M}$. Unlike a flat-space $4D, \mathcal{N}=2$ Abelian vector multiplet, whose unconstrained analytic prepotential $V^{++}$ is strictly invariant under rigid supersymmetry ($\delta_\epsilon V^{++} = 0$)~\cite{Galperin:1984av, 18}, both $h^{++5}$ and $h^{++6}$ transform inhomogeneously through $h^{++\alpha+}, \bar{h}^{++\dot{\alpha}+}$. Hence no $\epsilon$-invariant analytic superfield can be built out of $h^{++6}$ alone, and rigid supersymmetry invariance is achieved only via the non-analytic completion $G^{++6}$ in~\eqref{eq: 4D sugra G vs h}. Geometrically, this reflects the fact that the Kaluza--Klein vector multiplet emerging from $5D$ is inherently coupled to the linearized $4D, \mathcal{N}=2$ supergravity background (cf.~\cite{Zupnik:1998td, Ivanov:2024gjo}).

\subsection{Action reduction and the massless limit ($m=0$)}\label{eq: 42 massless}

Rewriting the $5D$ spin-$2$ action~\eqref{S5} in $4D$ notation, we obtain\footnote{We recall that $\eta_{66} = -1$ and $G^{++a} G^{--}_a = \frac{1}{2} G^{++\alpha\dot{\alpha}} G^{--}_{\alpha\dot{\alpha}}$.}
\begin{equation}\label{eq: S4D spin2}
	S_{5D} 
	= 
	-\int d^4x\, dx^6\, d^8\theta\, du\, 
	\left( 
	\frac{1}{2} G^{++\alpha\dot{\alpha}} G^{--}_{\alpha\dot{\alpha}} 
	- 
	G^{++6} G^{--6} 
	+ 
	3 G^{++5} G^{--5} 
	\right).
\end{equation}
Splitting the scalar term isolates the canonical linearized $4D, \mathcal{N}=2$ supergravity action~\cite{Zupnik:1998td, Ivanov:2024gjo} and the Kaluza--Klein vector part:
\begin{equation}\label{eq: s=2 vector part}
	S_{5D} = I_{\text{sugra}} + I_1,
\end{equation}
where
\begin{subequations}
	\begin{align}
		I_{\text{sugra}}
		&=
		-\frac{1}{2} \int d^4x\, dx^6\, d^8\theta\, du\, 
		\left( 
		G^{++\alpha\dot{\alpha}} G^{--}_{\alpha\dot{\alpha}} 
		+ 
		4 G^{++5} G^{--5} 
		\right),
		\\
		I_1
		&=
		\int d^4x\, dx^6\, d^8\theta\, du\, 
		\left( 
		G^{++6} G^{--6} 
		-
		G^{++5} G^{--5} 
		\right).
	\end{align}
\end{subequations}
The graviton term $\frac{1}{2} G^{++\alpha\dot{\alpha}} G^{--}_{\alpha\dot{\alpha}}$ enters with the physical minus sign for $s=2$ (matching $(-1)^{s+1}$), while its conformal compensator $G^{++5} G^{--5}$ carries the opposite, ghost-like sign in the canonical ratio $1:4$. Conversely, the Kaluza--Klein vector term $G^{++6} G^{--6}$ carries the physical plus sign for $s=1$, accompanied by $-G^{++5} G^{--5}$ accounting for its coupling to the linearized supergravity background.

Applying the master formula of Appendix~\ref{app: gauge var} together with~\eqref{eq: 4D s=2 constraints}, the gauge variations of the three terms in~\eqref{eq: S4D spin2} evaluate to
\begin{subequations}\label{eq: spin-2 inv}
	\begin{align}
		(\mathcal{D}^+)^4 \left( G^{++\alpha\dot{\alpha}} \mathcal{D}^{--} \Lambda_{\alpha\dot{\alpha}} \right) 
		&= 16i\,\bar{h}^{++\dot{\alpha}+} \partial^\alpha{}_{\dot{\alpha}} \lambda^+_\alpha 
		- 16i\,\bar{h}^{++\dot{\alpha}+} (\partial_5 + i\partial_6) \bar{\lambda}^+_{\dot{\alpha}} + \text{c.c.},
		\\
		(\mathcal{D}^+)^4 \left( G^{++5} \mathcal{D}^{--} \Lambda^5 \right) 
		&= -4i\,\bar{h}^{++\dot{\alpha}+} \partial^\alpha{}_{\dot{\alpha}} \lambda^+_\alpha 
		- 2i\,\bar{h}^{++\dot{\alpha}+} (\partial_5 - i\partial_6) \bar{\lambda}^+_{\dot{\alpha}} + \text{c.c.},
		\\
		(\mathcal{D}^+)^4 \left( G^{++6} \mathcal{D}^{--} \Lambda^6 \right) 
		&= -4i\,\bar{h}^{++\dot{\alpha}+} \partial^\alpha{}_{\dot{\alpha}} \lambda^+_\alpha 
		+ 2i\,\bar{h}^{++\dot{\alpha}+} (\partial_5 - i\partial_6) \bar{\lambda}^+_{\dot{\alpha}} + \text{c.c.}
	\end{align}
\end{subequations}
At $\partial_5 = 0$, all $\partial^\alpha{}_{\dot{\alpha}}$- and $\partial_6$-dependent contributions cancel in the full action~\eqref{eq: S4D spin2}. However, when $\partial_6 \neq 0$, the two functionals $I_{\text{sugra}}$ and $I_1$ are \emph{not} separately gauge-invariant: their $\partial_6$-variations cancel only against each other, reflecting the fact that $5D$ Lorentz transformations mix the $4D$ graviton and Kaluza--Klein vector multiplets into a single indecomposable $5D$ supergravity multiplet.

\subsection*{Massless zero-mode sector ($m=0$).}

Truncating to the zero mode in the Fourier expansion along $x_a^6$, the derivative $\mathcal{D}^{\pm\pm}$ reduces to $\mathcal{D}^{\pm\pm}_{4D}$, and all superfields remain real under tilde conjugation. Denoting the massless analytic prepotentials and covariant superfields by $\mathsf{h}^{++\dots}$ and $\mathsf{G}^{++\dots}$, the content~\eqref{eq: spin2 prepot set} splits as $\mathbf{s=2} \oplus \mathbf{s=1}$. Setting $\partial_5 = \partial_6 = 0$ in~\eqref{eq: spin-2 inv}, all derivative terms vanish inside each functional separately, so the $4D$ action decomposes into two \emph{independently} gauge-invariant parts:
\begin{equation}\label{eq: S4D spin2 massless split}
	S_{4D}^{m=0} = I_{\text{sugra}}^{m=0} + I_1^{m=0},
\end{equation}
obtained from $I_{\text{sugra}}$ and $I_1$ in~\eqref{eq: s=2 vector part} by replacing $G^{\pm\pm} \to \mathsf{G}^{\pm\pm}$ and dropping the $x^6$-integral due to normalization \eqref{eq: KK exp}. In a purely $4D$ massless theory, their relative coefficient is therefore arbitrary; discarding $I_1^{m=0}$ recovers canonical linearized $4D, \mathcal{N}=2$ supergravity.

Rewriting the vector part in terms of the half-analytic complex scalar $\mathsf{G}^{++Z} := \mathsf{G}^{++5} + i\mathsf{G}^{++6}$ (cf.~\eqref{eq: central charge G++}),
\begin{equation}\label{eq: I1 spin2}
	\begin{split}
	I_1^{m=0}
&	= 
	\int d^4x\, d^8\theta\, du\, \left( \mathsf{G}^{++6} \mathsf{G}^{--6} - \mathsf{G}^{++5} \mathsf{G}^{--5} \right)
\\&	= 
	-\frac{1}{2} \int d^4x\, d^8\theta\, du\, \Big[ \mathsf{G}^{++Z} \mathsf{G}^{--Z} + \text{c.c.} \Big],
	\end{split}
\end{equation}
makes its separate gauge invariance manifest: using the half-analyticity conditions~\eqref{eq: half an G++Z} and the vanishing anticommutator $\{\bar{\mathcal{D}}^+_{\dot{\alpha}}, \bar{\mathcal{D}}^-_{\dot{\beta}}\} = 0$ at $\partial_5 = \partial_6 = 0$ (eq.~\eqref{eq: 4D D algebra}), we immediately obtain
\begin{equation}\label{eq: half an inv m=0}
	(\bar{\mathcal{D}}^+)^2 \big( \Lambda^Z \mathcal{D}^{--}_{4D} \mathsf{G}^{++Z} \big)
	=
	\Lambda^Z \big[ (\bar{\mathcal{D}}^+)^2, \mathcal{D}^{--}_{4D} \big] \mathsf{G}^{++Z}
	=
	-\Lambda^Z \, \{\bar{\mathcal{D}}^+_{\dot{\alpha}}, \bar{\mathcal{D}}^{-\dot{\alpha}}\} \mathsf{G}^{++Z} = 0.
\end{equation}

\subsection{Massive spin-$2$ BPS supermultiplet ($m \neq 0$)}\label{eq: massive spin 2 BPS}

We now turn to a fixed non-zero Kaluza--Klein level $n \ge 1$ of mass $m := m_n = n/r > 0$ (with $\partial_5 = 0$), expanding the analytic prepotentials along the analytic compact coordinate $x_a^6$:
\begin{equation}
	h^{++M}(\zeta_a, x_a^6) = \frac{1}{\sqrt{2\pi r}} \sum_{n \in \mathbb{Z}} \mathcall{h}_n^{++M}(\zeta_a)\, e^{-i m_n x_a^6},
\end{equation}
and similarly for the gauge parameters $\lambda^M(\zeta_a, x_a^6)$. The modes $+n$ and $-n$ (denoted by subscripts $(+)$ and $(-)$) satisfy $\partial_6 \mathcall{h}_{(\pm)}^{++M} = \mp i m\,\mathcall{h}_{(\pm)}^{++M}$; on these modes, the covariant derivatives deform to $\mathcal{D}^{\pm\pm}_{\pm m}$ and $\mathcal{D}^-_{\pm m\,\hat{\alpha}}$, realizing the $4D, \mathcal{N}=2$ supersymmetry algebra saturated at the BPS bound $|Z| = m$.

The $5D$ reality conditions~\eqref{eq: spin2 h reality} act on the Fourier modes differently for bosons and fermions:
\begin{itemize}
	\item \emph{Bosonic prepotentials} ($M = \alpha\dot{\alpha}, 5, 6$): tilde conjugation maps $\widetilde{\mathcall{h}_n^{++M}} = \mathcall{h}_{-n}^{++M}$. Denoting $\mathcall{h}^{++M} := \mathcall{h}_{(+)}^{++M}$, the $(-)$ mode is simply its conjugate $\tilde{\mathcall{h}}^{++M} := \widetilde{\mathcall{h}^{++M}} = \mathcall{h}_{(-)}^{++M}$.
	\item \emph{Fermionic prepotentials:} tilde conjugation swaps dotted and undotted spinor indices while simultaneously flipping the sign of the $x^6$-momentum ($+n \leftrightarrow -n$),
	\begin{equation}\label{eq: spin2 ferm tilde modes}
		\widetilde{\mathcall{h}_{(\pm)}^{++\alpha+}} = \bar{\mathcall{h}}_{(\mp)}^{++\dot{\alpha}+},
		\qquad
		\widetilde{\bar{\mathcall{h}}_{(\pm)}^{++\dot{\alpha}+}} = -\mathcall{h}_{(\mp)}^{++\alpha+}.
	\end{equation}
\end{itemize}
Hence $\mathcall{h}_{(+)}^{++\alpha+}$ and $\bar{\mathcall{h}}_{(+)}^{++\dot{\alpha}+}$ are \emph{not} tilde-conjugates of each other, and the independent complex analytic prepotentials ($\mathcal{D}^+_{\hat{\alpha}} \mathcall{h}_{(\pm)}^{++M} = 0$) at mass level $m$ are
\begin{equation}
	\left\{
	\mathcall{h}^{++\alpha\dot{\alpha}},\,
	\mathcall{h}_{(+)}^{++\alpha+},\,
	\bar{\mathcall{h}}_{(+)}^{++\dot{\alpha}+},\,
	\mathcall{h}_{(-)}^{++\alpha+},\,
	\bar{\mathcall{h}}_{(-)}^{++\dot{\alpha}+},\,
	\mathcall{h}^{++5},\,
	\mathcall{h}^{++6}
	\right\},
\end{equation}
comprising twice as many real off-shell components as the massless set~\eqref{eq: spin2 prepot set}.

Because $\mathcal{D}^+_{\hat{\alpha}} = \partial^+_{\hat{\alpha}}$ remains undeformed, the complex supersymmetry-invariant superfields $\mathcal{G}^{++M}$ (for the $+n$ mode) and $\tilde{\mathcal{G}}^{++M} := \widetilde{\mathcal{G}^{++M}}$ (for the $-n$ mode) retain the exact form~\eqref{eq: 4D sugra G vs h} with $h^{++M} \to \mathcall{h}^{++M}$ (resp.\ $\tilde{\mathcall{h}}^{++M}$) and spinor modes labeled by $(+)$ (resp.\ $(-)$); in particular,
\begin{equation}
	\begin{split}
		\mathcal{G}_{(\pm)}^{++\alpha+} = -\mathcall{h}_{(\pm)}^{++\alpha+},
		\qquad
		&\bar{\mathcal{G}}^{++\dot{\alpha}+}_{(\pm)} = -\bar{\mathcall{h}}_{(\pm)}^{++\dot{\alpha}+},
		\\
		\widetilde{\mathcal{G}^{++\alpha+}_{(\pm)} }= \bar{\mathcal{G}}_{(\mp)}^{++\dot{\alpha}+},
		\qquad
		&\widetilde{\bar{\mathcal{G}}_{(\mp)}^{++\dot{\alpha}+}} = -\mathcal{G}^{++\alpha+}_{(\pm)} .
	\end{split}
\end{equation}
Similarly, the massive gauge transformations of the analytic prepotentials follow from $[\mathcal{D}^{++}_m, \hat{\Lambda}_2]$ and take the exact form~\eqref{eq: gauge h spin2} with 
$$
\mathcal{D}^{++} \to \mathcal{D}^{++}_m,
\quad
 h^{++M} \to \mathcall{h}^{++M},
\quad
\lambda^M \to \callambda^M,
$$
 and $(+)$-mode spinor parameters $\callambda_{(+)}^{\alpha+}, \bar{\callambda}_{(+)}^{\dot{\alpha}+}$, while the covariant superfields transform as
\begin{equation}\label{eq: gauge h spin2 massive}
	\delta \mathcal{G}^{++M} = \mathcal{D}^{++}_m \Lambda^M,
	\qquad 
	\delta \tilde{\mathcal{G}}^{++M} = \mathcal{D}^{++}_{-m} \tilde{\Lambda}^M,
\end{equation}
with $\Lambda^M$ and $\tilde{\Lambda}^M := \widetilde{\Lambda^M}$ constructed from $\callambda^M, \callambda_{(\pm)}$ via~\eqref{eq: 4D sugra G vs h}.

\subsection*{Rigid BPS supersymmetry}

Since the rigid supersymmetry parameters $\epsilon^{\pm\alpha}, \bar{\epsilon}^{\pm\dot{\alpha}}$ are independent of $x_a^6$, supersymmetry does not shift the Kaluza--Klein mode number $n$. In the transport form $\delta_\epsilon \mathcal{G}^{++M} = 0$ used in~\eqref{eq: susy h spin2}, the transformations of the massive analytic prepotentials retain the exact same form as~\eqref{eq: susy h spin2} with $h^{++M} \to \mathcall{h}^{++M}$:
\begin{equation}\label{eq: susy transf BPS spin 2}
	\begin{split}
		&\delta_\epsilon \mathcall{h}^{++\alpha\dot{\alpha}}
		= -4i\,\epsilon^{-\alpha}\bar{\mathcall{h}}_{(+)}^{++\dot{\alpha}+}
		+ 4i\,\bar{\epsilon}^{-\dot{\alpha}}\mathcall{h}_{(+)}^{++\alpha+},
		\\
		&\delta_\epsilon \mathcall{h}_{(\pm)}^{++\alpha+} = \delta_\epsilon \bar{\mathcall{h}}_{(\pm)}^{++\dot{\alpha}+} = 0,
		\\
		&\delta_\epsilon \mathcall{h}^{++5}
		= -2i\,\epsilon^-_\alpha \mathcall{h}_{(+)}^{++\alpha+}
		- 2i\,\bar{\epsilon}^-_{\dot{\alpha}}\bar{\mathcall{h}}_{(+)}^{++\dot{\alpha}+},
		\\
		&\delta_\epsilon \mathcall{h}^{++6}
		= -2\,\epsilon^-_\alpha \mathcall{h}_{(+)}^{++\alpha+}
		+ 2\,\bar{\epsilon}^-_{\dot{\alpha}}\bar{\mathcall{h}}_{(+)}^{++\dot{\alpha}+}.
	\end{split}
\end{equation}
More explicitly, writing the active variation of a mode $e^{-im x_a^6}\mathcall{h}_{(+)}^{++M}(\zeta_a)$ gives an additional analytic central-charge phase shift from $-\delta_\epsilon x_a^6\,\partial_6$ (with $\partial_6 = -im$):
\begin{equation}
	\begin{split}
	\delta_\epsilon^{\text{act}} \mathcall{h}_{(+)}^{++M}(\zeta_a)
	=
&	-\big(\delta_\epsilon x_a^k \partial_k + \epsilon^{+\alpha}\partial^-_\alpha + \bar{\epsilon}^{+\dot{\alpha}}\bar{\partial}^-_{\dot{\alpha}}\big)\mathcall{h}_{(+)}^{++M}
\\&	+ 2im\big(\epsilon^{\alpha-}\theta^+_\alpha + \bar{\epsilon}^-_{\dot{\alpha}}\bar{\theta}^{\dot{\alpha}+}\big)\mathcall{h}_{(+)}^{++M}
	+ \delta_\epsilon^{\text{inhom}} \mathcall{h}_{(+)}^{++M},
	\end{split}
\end{equation}
where $\delta_\epsilon^{\text{inhom}}$ denotes the right-hand sides, given in \eqref{eq: susy transf BPS spin 2}.  For the conjugate modes, supersymmetry transformations carry the opposite sign $-2im$. We note that the opposite phases $\pm 2im$ cancel in the action bilinears $\mathcal{G}^{++M}\tilde{\mathcal{G}}^{--}_M$.

\subsection*{BPS supergravity action}

Integrating over $x_a^6$ in~\eqref{eq: S4D spin2} pairs the $+n$ and $-n$ modes into a single real quadratic action in which the mass enters solely through the central-charge deformation of the harmonic derivatives (reproducing the massive BPS supergravity action proposed in~\cite{Zaigraev:2026ndg}):
\begin{equation}\label{eq: S4D spin2 massive}
	\boxed{
		S_{4D}^{(m)} 
		= 
		-\int d^4x\, d^8\theta\, du\, 
		\left( 
		\frac{1}{2} \mathcal{G}^{++\alpha\dot{\alpha}} \tilde{\mathcal{G}}^{--}_{\alpha\dot{\alpha}} 
		- 
		\mathcal{G}^{++6} \tilde{\mathcal{G}}^{--6} 
		+ 
		3 \mathcal{G}^{++5} \tilde{\mathcal{G}}^{--5} 
		+
		\text{c.c.}
		\right),
	}
\end{equation}
where $\mathcal{G}^{--M}$ and $\tilde{\mathcal{G}}^{--M}$ are determined from the deformed harmonic zero-curvature equations
\begin{equation}
	\mathcal{D}^{++}_m \mathcal{G}^{--M} = \mathcal{D}^{--}_m \mathcal{G}^{++M},
	\qquad
	\mathcal{D}^{++}_{-m} \tilde{\mathcal{G}}^{--M} = \mathcal{D}^{--}_{-m} \tilde{\mathcal{G}}^{++M}.
\end{equation}

At $m \neq 0$, the half-analyticity invariance~\eqref{eq: half an inv m=0} is obstructed because the deformed anticommutator $\{\bar{\mathcal{D}}^+_{\dot{\alpha}}, \bar{\mathcal{D}}^-_{m\,\dot{\beta}}\} = 2im\,\varepsilon_{\dot{\alpha}\dot{\beta}}$ no longer vanishes. Splitting~\eqref{eq: S4D spin2 massive} as $S_{4D}^{(m)} = I_{\text{sugra}}^{(m)} + I_1^{(m)}$ in analogy with~\eqref{eq: s=2 vector part} and evaluating the gauge variations via~\eqref{eq: spin-2 inv} \footnote{Using $\delta\int (\mathcal{G}^{++A}\tilde{\mathcal{G}}^{--}_A + \text{c.c.}) = 2\int d\zeta^{(-4)} (\mathcal{D}^+)^4 (\mathcal{G}^{++A}\mathcal{D}^{--}_{-m}\tilde{\Lambda}_A + \tilde{\mathcal{G}}^{++A}\mathcal{D}^{--}_m\Lambda_A)$ and $\partial_6 = \mp i m$ on the $(\pm)$ modes.}, we obtain
\begin{subequations}\label{eq: massive spin2 var}
	\begin{align}
		\delta I_{\text{sugra}}^{(m)}
		&=
		m(-16i + 8i) 
		\int d\zeta^{(-4)}	
		\left(  
		\bar{\mathcall{h}}_{(+)}^{++\dot{\alpha}+} \bar{\callambda}^+_{(-)\dot{\alpha}}
		-
		\bar{\mathcall{h}}_{(-)}^{++\dot{\alpha}+} \bar{\callambda}^+_{(+)\dot{\alpha}}
		\right)
		+ \text{c.c.},
		\\
		\delta I_1^{(m)}
		&=
		2m(2i + 2i) 
		\int d\zeta^{(-4)}	
		\left(  
		\bar{\mathcall{h}}_{(+)}^{++\dot{\alpha}+} \bar{\callambda}^+_{(-)\dot{\alpha}}
		-
		\bar{\mathcall{h}}_{(-)}^{++\dot{\alpha}+} \bar{\callambda}^+_{(+)\dot{\alpha}}
		\right)
		+ \text{c.c.},
	\end{align}
\end{subequations}
where $-16i$ and $+8i$ in $\delta I_{\text{sugra}}^{(m)}$ arise from $\mathcal{G}^{++\alpha\dot{\alpha}}$ and the conformal compensator $\mathcal{G}^{++5}$, respectively, while the two $+2i$ terms in $\delta I_1^{(m)}$ come from $\mathcal{G}^{++6}$ and $\mathcal{G}^{++5}$. In the full action~\eqref{eq: S4D spin2 massive}, these variations cancel identically, rigidly fixing the relative coefficient between the two sectors.

\medskip

We conclude that the complexified supergravity and Kaluza--Klein vector multiplets combine via a supersymmetric St\"uckelberg mechanism into a single CPT-invariant massive $4D, \mathcal{N}=2$ BPS spin-$2$ supermultiplet. Let us summarize its on-shell and off-shell degrees of freedom:

\smallskip

	\noindent \textbf{On-shell degrees of freedom.} 
	
\smallskip	
	
	We do not evaluate the on-shell spectrum from the equations of motion here; instead, we read it off directly from the representation-theoretic analysis in Appendix~\ref{app:bps-reps}. A CPT-invariant massive $4D, \mathcal{N}=2$ BPS spin-$2$ multiplet carries the spin content $2 \times [(2),\, 2(\tfrac{3}{2}),\, (1)]$ with $16_B + 16_F$ real on-shell degrees of freedom, which precisely matches the sum of the complexified massless $\mathbf{s=2}$ and $\mathbf{s=1}$ sectors:
	\begin{equation*}
		\underbrace{2 \times (4_B + 4_F)}_{\mathbf{s=2}\;\text{(complexified)}}
		\;+\;
		\underbrace{2 \times (4_B + 4_F)}_{\mathbf{s=1}\;\text{(complexified)}}
		\;=\;
		(8_B + 8_F) + (8_B + 8_F)
		\;=\;
		16_B + 16_F.
	\end{equation*}
	
	\smallskip
	
	\noindent \textbf{Off-shell degrees of freedom.} 
	
	\smallskip
	
	For a real charge $+2$ analytic superfield with a real charge-$0$ gauge parameter, the harmonic derivative $\partial^{++}$ removes all harmonic components except the lowest-$SU(2)$-spin component of harmonic charge $q = 2 - n_\theta \le 0$ in the prepotential (leaving $9_B + 8_F$ real components per real field component) and leaves a single  residual gauge parameter at $n_\theta = 0$; similarly, a conjugate spinor pair $(h^{++\alpha+}, \bar{h}^{++\dot{\alpha}+})$ of charge $+3$ leaves $16_B + 8_F$ real components (at $n_\theta = 3, 4$) and $16_B + 8_F$ residual parameters in $(\lambda^{\alpha+}, \bar{\lambda}^{\dot{\alpha}+})$ (at $n_\theta = 0, 1$). At $m = 0$, this yields
	\begin{equation*}
		\begin{aligned}
			\mathbf{s=2}\;\text{(real)}: &\quad
			\underbrace{(36_B + 32_F)}_{h^{++\alpha\dot{\alpha}}}
			+ \underbrace{(9_B + 8_F)}_{h^{++5}}
			+ \underbrace{(16_B + 8_F)}_{h^{++\alpha+},\,\bar{h}^{++\dot{\alpha}+}}
			\\
			&\qquad\qquad\qquad\;\;\;- \underbrace{4_B}_{\lambda^{\alpha\dot{\alpha}}}
			- \underbrace{1_B}_{\lambda^5}
			- \underbrace{(16_B + 8_F)}_{\lambda^{\alpha+},\,\bar{\lambda}^{\dot{\alpha}+}}
			= 40_B + 40_F,
			\\[0.5ex]
			\mathbf{s=1}\;\text{(real)}: &\quad
			\underbrace{(9_B + 8_F)}_{h^{++6}}
			- \underbrace{1_B}_{\lambda^6}
			= 8_B + 8_F,
		\end{aligned}
	\end{equation*}
	whose sum $(40_B + 40_F) + (8_B + 8_F) = 48_B + 48_F$ reproduces the $5D, \mathcal{N}=1$ supergravity off-shell count $N_b = N_f = \frac{8s(2s^2+1)}{3}\big|_{s=2} = 48$ recalled in Section~\ref{sec: 5D HS}.
	
	In the massive case ($m \neq 0$), the gauge transformations~\eqref{eq: gauge h spin2}--\eqref{eq: gauge h spin2 massive} preserve the exact same structure: $\mathcal{D}^{++}_m = \mathcal{D}^{++}_{4D} - i m [(\theta^+)^2 + (\bar{\theta}^+)^2]$ still has $\partial^{++}$ as its leading harmonic term, and the mass deformation only produces  St\"uckelberg-like shifts in the higher-$\theta^+$ components without destroying any gauge symmetry. Every bosonic prepotential and gauge parameter complexifies, and the single spinor pair doubles into two pairs labeled by $(\pm)$ via~\eqref{eq: spin2 ferm tilde modes}; thus, the number of independent \emph{complex} gauge parameters remains the same as the number of real ones at $m = 0$ (i.e., twice as many real gauge parameters, matching the doubling of real field components). Consequently, the off-shell count is simply the sum of the complexified $\mathbf{s=2}$ and $\mathbf{s=1}$ multiplets:
	\begin{equation*}
		\begin{aligned}
			\mathbf{s=2}\;\text{(complexified)}: &\quad
			\underbrace{(72_B + 64_F)}_{\mathcall{h}^{++\alpha\dot{\alpha}}}
			+ \underbrace{(18_B + 16_F)}_{\mathcall{h}^{++5}}
			+ \underbrace{(32_B + 16_F)}_{\mathcall{h}_{(\pm)}^{++\alpha+},\,\bar{\mathcall{h}}_{(\pm)}^{++\dot{\alpha}+}}
		\\&\qquad\qquad\qquad\qquad	- \underbrace{8_B}_{\callambda^{\alpha\dot{\alpha}}}
			- \underbrace{2_B}_{\callambda^5}
			- \underbrace{(32_B + 16_F)}_{\callambda_{(\pm)}^{\alpha+},\,\bar{\callambda}_{(\pm)}^{\dot{\alpha}+}}
			= 80_B + 80_F,
			\\[0.5ex]
			\mathbf{s=1}\;\text{(complexified)}: &\quad
			\underbrace{(18_B + 16_F)}_{\mathcall{h}^{++6}}
			- \underbrace{2_B}_{\callambda^6}
			= 16_B + 16_F,
		\end{aligned}
	\end{equation*}
	giving in total
	\begin{equation*}
		(80_B + 80_F) + (16_B + 16_F) = 96_B + 96_F = 2 \times (48_B + 48_F)
	\end{equation*}
	real off-shell degrees of freedom for the massive $4D, \mathcal{N}=2$ BPS spin-$2$ multiplet~\eqref{eq: S4D spin2 massive}.

\section{Reduction in the spin-$3$ case}
\label{sec: spin-3}

We now apply the strategy of Section~\ref{sec: reduction-strategy} to the $5D, \mathcal{N}=1$ massless spin-$3$ supermultiplet. Compared to the spin-$2$ reduction of Section~\ref{sec: spin-2}, two qualitatively new algebraic features appear:
\begin{enumerate}
	\item \emph{$5D$ vector tracelessness} ties the $4D$ trace of the rank-$2$ bosonic prepotential $h^{++(\hat{a}_1\hat{a}_2)}$ to the scalar $\mathbf{s=1}$ prepotential $h^{++66}$;
	\item \emph{$5D$ $\gamma$-tracelessness} of the fermionic prepotential $h^{++\hat{a}\hat{\alpha}+}$ links the $\mathbf{s=3}$ and $\mathbf{s=2}$ spinor prepotentials, inducing a mixing between the two sectors inside the intermediate vector superfields $G^{++5\alpha\dot{\alpha}}$ and $G^{++6\alpha\dot{\alpha}}$.
\end{enumerate}
In what follows, we focus on these new structures and their consequences, referring to Section~\ref{sec: spin-2} for the steps that carry over verbatim from spin~$2$.

\subsection{Analytic prepotentials, invariant superfields, and symmetries}\label{sec: 51}

\subsection*{Analytic prepotentials and the two trace constraints}

For $s=3$, the $5D$ analytic superdifferential operator~\eqref{H} reads
\begin{equation}\label{eq: H3 5D op}
	\hat{\mathcal{H}}_3^{++}
	=
	\left(
	h^{++(\hat{a}_1\hat{a}_2)}\partial_{\hat{a}_1}
	+ h^{++\hat{a}_2\hat{\alpha}+}\partial^-_{\hat{\alpha}}
	+ h^{++5\hat{a}_2}\partial_5
	\right)\partial_{\hat{a}_2}.
\end{equation}
Splitting $\hat{a} = (a, 6)$  separates the bosonic prepotentials into $$\{h^{++(a_1a_2)},\, h^{++6a},\, h^{++66}\}
\quad
 \text{and} \quad \{h^{++5a},\, h^{++56}\},$$ and the fermionic one into $$\{h^{++a\alpha+},\, \bar{h}^{++a\dot{\alpha}+},\, h^{++6\alpha+},\, \bar{h}^{++6\dot{\alpha}+}\}.$$
  The two $5D$ algebraic constraints act as follows:

\begin{itemize}
	\item \textbf{$5D$ vector tracelessness.} The condition $\eta_{\hat{a}_1\hat{a}_2} h^{++(\hat{a}_1\hat{a}_2)} = 0$ equates the $4D$ trace to the scalar component, $\eta_{a_1a_2} h^{++(a_1a_2)} = h^{++66}$. Separating the symmetric trace-free $4D$ part $h^{++\langle a_1a_2\rangle}$\footnote{Angle brackets denote traceless symmetric part, i.e. $\eta_{a_1a_2} h^{++\langle a_1a_2\rangle} = 0$.} gives
	\begin{equation}\label{eq: spin3 vec trace}
		\begin{split}
		h^{++(a_1a_2)} = &h^{++\langle a_1a_2\rangle} + \frac{1}{4}\eta^{a_1a_2} h^{++66}
	\\	& \Longleftrightarrow \quad
		h^{++\alpha_1\dot{\alpha}_1\alpha_2\dot{\alpha}_2}
		=
		h^{++(\alpha_1\alpha_2)(\dot{\alpha}_1\dot{\alpha}_2)}
		+ \frac{1}{2}\varepsilon^{\alpha_1\alpha_2}\varepsilon^{\dot{\alpha}_1\dot{\alpha}_2} h^{++66}.
		\end{split}
	\end{equation}
	
	\item \textbf{$5D$ $\gamma$-tracelessness.} Using the explicit $5D$ gamma matrices of Appendix~\ref{app: A not}, the condition $(\gamma_{\hat{a}})_{\hat{\alpha}}{}^{\hat{\beta}} h^{++\hat{a}+}_{\hat{\beta}} = (\gamma_a)_{\hat{\alpha}}{}^{\hat{\beta}} h^{++a+}_{\hat{\beta}} - (\gamma^4)_{\hat{\alpha}}{}^{\hat{\beta}} h^{++6+}_{\hat{\beta}} = 0$ reduces to
	\begin{equation}\label{eq: sigma traceless}
		(\sigma_a)_{\alpha\dot{\beta}} \bar{h}^{++a\dot{\beta}+} = i\,h^{++6+}_\alpha,
		\qquad
		(\sigma_a)_{\beta\dot{\alpha}} h^{++a\beta+} = i\,\bar{h}^{++6+}_{\dot{\alpha}}.
	\end{equation}
Converting $a$ to bispinor indices via~\eqref{eq: vect and spinor} and applying~\eqref{eq: sigma vector} yields $\varepsilon_{\alpha\beta}\varepsilon_{\dot{\alpha}\dot{\beta}} h^{++\alpha\dot{\alpha}\beta+} = i\,\bar{h}^{++6+}_{\dot{\beta}}$ (and its conjugate), which uniquely fixes the antisymmetric parts of the vector-spinors in terms of the $\mathbf{s=2}$ spinors:
	\begin{equation}\label{eq: spin3 gamma trace}
		\begin{split}
			h^{++\alpha\dot{\alpha}\beta+}
			&= h^{++(\alpha\beta)\dot{\alpha}+}
			+ \frac{i}{2}\varepsilon^{\alpha\beta} \bar{h}^{++6\dot{\alpha}+},
			\\
			\bar{h}^{++\alpha\dot{\alpha}\dot{\beta}+}
			&= \bar{h}^{++\alpha(\dot{\alpha}\dot{\beta})+}
			+ \frac{i}{2}\varepsilon^{\dot{\alpha}\dot{\beta}} h^{++6\alpha+}.
		\end{split}
	\end{equation}
\end{itemize}

The resulting unconstrained, Grassmann-analytic, $x^5$-independent $4D$ analytic prepotentials organize into the off-shell content of $4D, \mathcal{N}=2$ multiplets of spins $\mathbf{3} \oplus \mathbf{2} \oplus \mathbf{1}$:
\begin{equation}\label{eq: spin3 prepot set}
	\begin{split}
		&\underbrace{\{h^{++(\alpha_1\alpha_2)(\dot{\alpha}_1\dot{\alpha}_2)},\, h^{++5\alpha\dot{\alpha}},\, h^{++(\alpha\beta)\dot{\alpha}+},\, \bar{h}^{++\alpha(\dot{\alpha}\dot{\beta})+}\}}_{\mathbf{s=3}}
		\\
		&\qquad\qquad\qquad \oplus\;
		\underbrace{\{h^{++6\alpha\dot{\alpha}},\, h^{++56},\, h^{++6\alpha+},\, \bar{h}^{++6\dot{\alpha}+}\}}_{\mathbf{s=2}}
		\;\oplus\;
		\underbrace{\{h^{++66}\}}_{\mathbf{s=1}}.
	\end{split}
\end{equation}
As in~\eqref{eq: spin2 h reality}, all bosonic prepotentials carry harmonic $U(1)$ charge $+2$ and are real under tilde conjugation~\eqref{eq: tilde 4D}, while the Grassmann-odd spinors carry charge $+3$ and form two conjugate pairs:
\begin{equation}\label{eq: spin3 h reality}
	\widetilde{h^{++(\alpha\beta)\dot{\alpha}+}} = \bar{h}^{++\alpha(\dot{\alpha}\dot{\beta})+},
	\qquad
	\widetilde{h^{++6\alpha+}} = \bar{h}^{++6\dot{\alpha}+}.
\end{equation}

Substituting~\eqref{eq: spin3 vec trace} and~\eqref{eq: spin3 gamma trace} into~\eqref{eq: H3 5D op} expresses $\hat{\mathcal{H}}_3^{++}$ in terms of the irreducible $4D$ prepotentials:
\begin{equation}\label{eq: H3 4D spinor}
	\begin{split}
		\hat{\mathcal{H}}_3^{++}
		&=
		h^{++(\alpha_1\alpha_2)(\dot{\alpha}_1\dot{\alpha}_2)} \partial_{\alpha_1\dot{\alpha}_1}\partial_{\alpha_2\dot{\alpha}_2}
		+ \frac{1}{2} h^{++66} \partial_{\alpha\dot{\alpha}}\partial^{\alpha\dot{\alpha}}
		+ 2 h^{++6\alpha\dot{\alpha}} \partial_{\alpha\dot{\alpha}}\partial_6
		+ h^{++66} \partial_6^2
		\\
		&\quad
		+ \left( h^{++(\alpha\beta)\dot{\alpha}+}\partial^-_\beta + \frac{i}{2}\bar{h}^{++6\dot{\alpha}+}\partial^{-\alpha} \right)\partial_{\alpha\dot{\alpha}}
		+ \left( \bar{h}^{++\alpha(\dot{\alpha}\dot{\beta})+}\bar{\partial}^-_{\dot{\beta}} + \frac{i}{2}h^{++6\alpha+}\bar{\partial}^{-\dot{\alpha}} \right)\partial_{\alpha\dot{\alpha}}
		\\
		&\quad
		+ \left( h^{++6\alpha+}\partial^-_\alpha + \bar{h}^{++6\dot{\alpha}+}\bar{\partial}^-_{\dot{\alpha}} \right)\partial_6
		+ h^{++5\alpha\dot{\alpha}}\partial_{\alpha\dot{\alpha}}\partial_5
		+ h^{++56}\partial_5\partial_6.
	\end{split}
\end{equation}
Notice how both new constraints leave a direct imprint in~\eqref{eq: H3 4D spinor}: $h^{++66}$ multiplies both $\frac{1}{2}\partial_{\alpha\dot{\alpha}}\partial^{\alpha\dot{\alpha}}$ and $\partial_6^2$, while $h^{++6\alpha+}, \bar{h}^{++6\dot{\alpha}+}$ appear both with $\partial_6$ and inside the $\varepsilon$-trace terms multiplying $\partial_{\alpha\dot{\alpha}}$.

\medskip

The analytic gauge-parameter operator $\hat{\Lambda}_3$ decomposes identically to~\eqref{eq: H3 4D spinor}, with all $\lambda^M$ analytic, $x^5$-independent, obeying the same reality conditions, and having $U(1)$ charges shifted by $-2$. Evaluating $\delta\hat{\mathcal{H}}_3^{++} = [\mathcal{D}^{++}, \hat{\Lambda}_3]$ via~\eqref{eq: 6D harmonic der} (keeping $\theta^+, \bar{\theta}^+$ on the left) gives the gauge transformation laws:
\begin{equation}\label{eq: gauge h spin3}
	\boxed{
	\begin{split}
		\delta &h^{++(\alpha_1\alpha_2)(\dot{\alpha}_1\dot{\alpha}_2)}
		= \mathcal{D}^{++}\lambda^{(\alpha_1\alpha_2)(\dot{\alpha}_1\dot{\alpha}_2)}
		+ 4i\,\theta^{+(\alpha_1}\bar{\lambda}^{\alpha_2)(\dot{\alpha}_1\dot{\alpha}_2)+}
		- 4i\,\bar{\theta}^{+(\dot{\alpha}_1}\lambda^{(\alpha_1\alpha_2)\dot{\alpha}_2)+},
		\\
		&\delta h^{++(\alpha\beta)\dot{\alpha}+}
		= \mathcal{D}^{++}\lambda^{(\alpha\beta)\dot{\alpha}+},
		\qquad
		\delta \bar{h}^{++\alpha(\dot{\alpha}\dot{\beta})+}
		= \mathcal{D}^{++}\bar{\lambda}^{\alpha(\dot{\alpha}\dot{\beta})+},
		\\
		&\delta h^{++5\alpha\dot{\alpha}}
		= \mathcal{D}^{++}\lambda^{5\alpha\dot{\alpha}}
		+ 2i\,\theta^+_\beta\lambda^{(\alpha\beta)\dot{\alpha}+}
		+ 2i\,\bar{\theta}^+_{\dot{\beta}}\bar{\lambda}^{\alpha(\dot{\alpha}\dot{\beta})+}
		- \theta^{+\alpha}\bar{\lambda}^{6\dot{\alpha}+}
		- \bar{\theta}^{+\dot{\alpha}}\lambda^{6\alpha+},
		\\
		&\delta h^{++6\alpha\dot{\alpha}}
		= \mathcal{D}^{++}\lambda^{6\alpha\dot{\alpha}}
		+ \theta^+_\beta\lambda^{(\alpha\beta)\dot{\alpha}+}
		- \bar{\theta}^+_{\dot{\beta}}\bar{\lambda}^{\alpha(\dot{\alpha}\dot{\beta})+}
		+ \frac{5i}{2}\,\theta^{+\alpha}\bar{\lambda}^{6\dot{\alpha}+}
		- \frac{5i}{2}\,\bar{\theta}^{+\dot{\alpha}}\lambda^{6\alpha+},
	\end{split}
}
\end{equation}
while the lower-spin prepotentials $$\{h^{++56},\, h^{++66},\, h^{++6\alpha+},\, \bar{h}^{++6\dot{\alpha}+}\}$$ transform verbatim as $$\{h^{++5},\, h^{++6},\, h^{++\alpha+},\, \bar{h}^{++\dot{\alpha}+}\}$$ in~\eqref{eq: gauge h spin2} (with parameters $\lambda^{56}, \lambda^{66}, \lambda^{6\alpha+}, \bar{\lambda}^{6\dot{\alpha}+}$).

\subsection*{Supersymmetry-invariant superfields $G^{++}$}

The supersymmetry-invariant representation of $\hat{\mathcal{H}}_3^{++}$ is obtained directly from~\eqref{eq: H3 4D spinor} by replacing $(h^{++}, \partial^-) \to (G^{++}, \mathcal{D}^-)$. Using~\eqref{eq: cov der}, the relations~\eqref{Gh} for the spin-$3$ and mixed vector superfields read (with $\theta^-, \bar{\theta}^-$ on the left)
\begin{equation}\label{eq: 4D s=3 Gh}
	\begin{split}
		&G^{++(\alpha_1\alpha_2)(\dot{\alpha}_1\dot{\alpha}_2)}
		= h^{++(\alpha_1\alpha_2)(\dot{\alpha}_1\dot{\alpha}_2)}
		+ 4i\,\theta^{-(\alpha_1}\bar{h}^{++\alpha_2)(\dot{\alpha}_1\dot{\alpha}_2)+}
		- 4i\,\bar{\theta}^{-(\dot{\alpha}_1} h^{++(\alpha_1\alpha_2)\dot{\alpha}_2)+},
		\\
		&G^{++(\alpha\beta)\dot{\alpha}+}
		= -h^{++(\alpha\beta)\dot{\alpha}+},
		\qquad
		\bar{G}^{++\alpha(\dot{\alpha}\dot{\beta})+}
		= -\bar{h}^{++\alpha(\dot{\alpha}\dot{\beta})+},
		\\
		&G^{++5\alpha\dot{\alpha}}
		= h^{++5\alpha\dot{\alpha}}
		+ 2i\,\theta^-_\beta h^{++(\alpha\beta)\dot{\alpha}+}
		+ 2i\,\bar{\theta}^-_{\dot{\beta}}\bar{h}^{++\alpha(\dot{\alpha}\dot{\beta})+}
		- \theta^{-\alpha}\bar{h}^{++6\dot{\alpha}+}
		- \bar{\theta}^{-\dot{\alpha}} h^{++6\alpha+},
		\\
		&G^{++6\alpha\dot{\alpha}}
		= h^{++6\alpha\dot{\alpha}}
		+ \theta^-_\beta h^{++(\alpha\beta)\dot{\alpha}+}
		- \bar{\theta}^-_{\dot{\beta}}\bar{h}^{++\alpha(\dot{\alpha}\dot{\beta})+}
		+ \frac{5i}{2}\,\theta^{-\alpha}\bar{h}^{++6\dot{\alpha}+}
		- \frac{5i}{2}\,\bar{\theta}^{-\dot{\alpha}} h^{++6\alpha+},
	\end{split}
\end{equation}
while $G^{++6\alpha+} = -h^{++6\alpha+}$, $\bar{G}^{++6\dot{\alpha}+} = -\bar{h}^{++6\dot{\alpha}+}$, and the scalar superfields $G^{++56}, G^{++66}$ repeat the spin-$2$ formulas for $G^{++5}, G^{++6}$ in~\eqref{eq: 4D sugra G vs h} verbatim under 
$$(h^{++5}, h^{++6}, h^{++\alpha+}) \to (h^{++56}, h^{++66}, h^{++6\alpha+}).$$ 
 Here the coefficient $\frac{5i}{2}$ in $G^{++6\alpha\dot{\alpha}}$ arises because the $\theta^{-\alpha}\bar{h}^{++6\dot{\alpha}+}\partial_{\alpha\dot{\alpha}}\partial_6$ term in~\eqref{eq: H3 4D spinor} receives two contributions: $-4i$ from $\bar{G}^{++6\dot{\alpha}+}\bar{\mathcal{D}}^-_{\dot{\alpha}}\partial_6$ and $-i$ from the $\gamma$-trace piece $\frac{i}{2}\bar{G}^{++6\dot{\alpha}+}\mathcal{D}^{-\alpha}\partial_{\alpha\dot{\alpha}}$, which add up to $-5i$ and divide by~$2$ from $2G^{++6\alpha\dot{\alpha}}\partial_{\alpha\dot{\alpha}}\partial_6$.
 
 \medskip

The resulting hierarchical structure is transparent:
\begin{itemize}
	\item $G^{++(\alpha_1\alpha_2)(\dot{\alpha}_1\dot{\alpha}_2)}$ depends exclusively on the $\mathbf{s=3}$ prepotentials;
	\item the intermediate vectors $G^{++5\alpha\dot{\alpha}}$ and $G^{++6\alpha\dot{\alpha}}$ mix the $\mathbf{s=3}$ and $\mathbf{s=2}$ spinor prepotentials (via spinor superfields~\eqref{eq: spin3 gamma trace});
	\item the scalars $G^{++56}$ and $G^{++66}$ depend solely on the $\mathbf{s=2}$ spinors $h^{++6\alpha+}, \bar{h}^{++6\dot{\alpha}+}$, so just as in~\eqref{eq: central charge G++}--\eqref{eq: half an G++Z} their complex combinations
	\begin{equation}\label{eq: W3 half analytic}
		W^{++}_{(3)} := G^{++56} + i G^{++66} = (h^{++56} + i h^{++66}) + 4i\,\theta^-_\alpha h^{++6\alpha+},
		\qquad
		\bar{W}^{++}_{(3)} := \widetilde{W^{++}_{(3)}}
	\end{equation}
	satisfy the half-analyticity conditions $\bar{\mathcal{D}}^+_{\dot{\alpha}} W^{++}_{(3)} = 0$ and $\mathcal{D}^+_\alpha \bar{W}^{++}_{(3)} = 0$.
\end{itemize}
The complete set of $4D$ spinor constraints following from $[\mathcal{D}^+_{\hat{\alpha}}, \hat{\mathcal{H}}_3^{++}] = 0$ (or directly by differentiating~\eqref{eq: 4D s=3 Gh}) is collected in~\eqref{eq: 4D s=3 constraints} of Appendix~\ref{app: gauge var s3}, alongside the analyticity of all spinor prepotentials.

In terms of $G^{++M}$ (with $M$ labeling all irreducible $4D$ bosonic and fermionic components), the gauge transformations~\eqref{eq: gauge h spin3} take the homogeneous form
\begin{equation}\label{eq: G++ transf 4D s=3}
	\delta G^{++M} = \mathcal{D}^{++}\Lambda^M,
\end{equation}
where $\Lambda^M$ are expressed through $\lambda^M$ by the same relations~\eqref{eq: 4D s=3 Gh} (and~\eqref{eq: 4D sugra G vs h} for the scalar sector); in particular, $\Lambda_W := \Lambda^{56} + i\Lambda^{66}$ is half-analytic and $\delta W^{++}_{(3)} = \mathcal{D}^{++}\Lambda_W$. Likewise, rigid $4D, \mathcal{N}=2$ supersymmetry transformations of analytic prepotentials  simply follow from $\delta_\epsilon G^{++M} = 0$ (replacing $\theta^- \to -\epsilon^-$ and $\bar{\theta}^- \to -\bar{\epsilon}^-$ in the spinor terms of~\eqref{eq: 4D s=3 Gh}, as in~\eqref{eq: susy h spin2}): all spinor prepotentials are invariant, whereas both the $\mathbf{s=2}$ and $\mathbf{s=1}$ bosonic prepotentials transform inhomogeneously through higher-spin spinor prepotentials and therefore do not form isolated flat-space multiplets.

\subsection{Action splitting and the massless limit ($m=0$)}

Substituting the $4+1$ splitting and~\eqref{eq: spin3 vec trace} into the $5D$ spin-$3$ action~\eqref{S5} (with $\eta_{66} = -1$) gives, in $4D$ vector notation,
\begin{equation}
	\begin{split}
	S_{5D}
	=
	\int d^4x\, dx^6\, d^8\theta\, du\,
	\Big(
	&G^{++\langle a_1a_2\rangle} G^{--}_{\langle a_1a_2\rangle}
	- 2 G^{++6a} G^{--6}_a
	+ \frac{5}{4} G^{++66} G^{--66}
\\&	
\qquad\qquad \qquad \qquad + \frac{5}{2} G^{++5a} G^{--5}_a
	- \frac{5}{2} G^{++56} G^{--56}
	\Big),
	\end{split}
\end{equation}
where the coefficient $\frac{5}{4} = 1 + \frac{1}{4}$ of $G^{++66} G^{--66}$ combines the direct $66$-component with the $4D$ trace contribution from~\eqref{eq: spin3 vec trace}. Passing to $SL(2,\mathbb{C})$ spinor notation\footnote{Using $S^{a_1a_2}T_{a_1a_2} = \frac{1}{4}S^{\alpha_1\alpha_2\dot{\alpha}_1\dot{\alpha}_2}T_{\alpha_1\alpha_2\dot{\alpha}_1\dot{\alpha}_2}$ and $S^a T_a = \frac{1}{2}S^{\alpha\dot{\alpha}}T_{\alpha\dot{\alpha}}$.} and grouping the terms by $4D$ multiplet sectors yields
\begin{equation}\label{eq: S4D spin3 spinor}
	\begin{split}
		S_{5D}
		=
		\int d^4x\, dx^6\, d^8\theta\, du\,
		\Bigg[
		&\underbrace{
			\frac{1}{4} G^{++(\alpha_1\alpha_2)(\dot{\alpha}_1\dot{\alpha}_2)} G^{--}_{(\alpha_1\alpha_2)(\dot{\alpha}_1\dot{\alpha}_2)}
			+ \frac{5}{4} G^{++5\alpha\dot{\alpha}} G^{--5}_{\alpha\dot{\alpha}}
		}_{\mathbf{s=3}\;\text{sector}}
		\\
		&\underbrace{
			- G^{++6\alpha\dot{\alpha}} G^{--6}_{\alpha\dot{\alpha}}
			- \frac{5}{2} G^{++56} G^{--56}
		}_{\mathbf{s=2}\;\text{sector}}
		\;+\;
		\underbrace{
			\frac{5}{4} G^{++66} G^{--66}
		}_{\mathbf{s=1}\;\text{sector}}
		\Bigg].
	\end{split}
\end{equation}
The leading kinetic terms carry alternating physical signs ($+\frac{1}{4}, -1, +\frac{5}{4}$), matching $(-1)^{s+1}$~\cite{Buchbinder:2021ite}, while the compensator terms ($+\frac{5}{4} G^{++5\alpha\dot{\alpha}} G^{--5}_{\alpha\dot{\alpha}}$ and $-\frac{5}{2} G^{++56} G^{--56}$) carry the opposite, ghost-like signs. Just as in Section~\ref{sec: spin-2}, we isolate the canonical $\mathbf{s=1}$ combination:
\begin{equation}\label{eq: S5D spin3 split}
	S_{5D} = I_{3\oplus 2} + \frac{5}{4} I_1,
\end{equation}
with
\begin{subequations}
	\begin{equation}\label{eq: I32 spin3}
		\begin{split}
		I_{3\oplus 2}
		&=
		\int d^4x\, dx^6\, d^8\theta\, du\,
		\Bigg(
		\frac{1}{4} G^{++(\alpha_1\alpha_2)(\dot{\alpha}_1\dot{\alpha}_2)} G^{--}_{(\alpha_1\alpha_2)(\dot{\alpha}_1\dot{\alpha}_2)}
		+ \frac{5}{4} G^{++5\alpha\dot{\alpha}} G^{--5}_{\alpha\dot{\alpha}}
	\\
		&\qquad\qquad\qquad\qquad\qquad\qquad\qquad\qquad\quad
		- G^{++6\alpha\dot{\alpha}} G^{--6}_{\alpha\dot{\alpha}}
		- \frac{5}{4} G^{++56} G^{--56}
		\Bigg),
		\end{split}
		\end{equation}
\begin{equation}\label{eq: I1 spin3}
		I_1
		=
		\int d^4x\, dx^6\, d^8\theta\, du\,
		\left(
		G^{++66} G^{--66} - G^{++56} G^{--56}
		\right).
	\end{equation}
\end{subequations}
Note the sharp contrast with the spin-$2$ case: after stripping off the $\mathbf{s=1}$ piece $\frac{5}{4} I_1$, the remaining $\mathbf{s=2}$ terms in $I_{3\oplus 2}$ appear in the ratio $-1 : -\frac{5}{4}$ rather than the canonical $1:4$ ratio of pure $4D, \mathcal{N}=2$ supergravity in Section~\ref{sec: spin-2}. Using the explicit variations in Appendix~\ref{app: gauge var s3} at $\partial_5 = 0$, all $\partial_{\alpha\dot{\alpha}}$-dependent terms cancel within $I_{3\oplus 2}$ and $I_1$ separately, whereas the $\partial_6$-dependent central-charge terms survive in each piece and cancel only in the total action~\eqref{eq: S5D spin3 split}.

\paragraph{Massless zero-mode sector ($m=0$).}
Truncating to the zero mode ($\partial_5 = \partial_6 = 0$, $\mathcal{D}^{\pm\pm} \to \mathcal{D}^{\pm\pm}_{4D}$, dropping $\int dx^6$ due to~\eqref{eq: KK exp}) and denoting the real massless superfields by $\mathsf{h}^{++\dots}$ and $\mathsf{G}^{++\dots}$, the action splits into two independently gauge-invariant functionals,
\begin{equation}\label{eq: S4D spin3 massless split}
	S_{4D}^{m=0} = I_{3\oplus 2}^{m=0} + \frac{5}{4} I_1^{m=0},
\end{equation}
obtained from~\eqref{eq: I32 spin3}--\eqref{eq: I1 spin3} by replacing $G^{\pm\pm} \to \mathsf{G}^{\pm\pm}$. We note that the following four features distinguish the massless $s=3$ reduction:
\begin{enumerate}
	\item \emph{Off-shell decoupling of $\mathbf{s=1}$.} 
	
	Because $I_1^{m=0} = -\frac{1}{2}\int d^4x\,d^8\theta\,du\,[\mathsf{W}^{++}_{(3)}\mathsf{W}^{--}_{(3)} + \text{c.c.}]$ depends on the half-analytic scalar~\eqref{eq: W3 half analytic}, its separate gauge invariance follows verbatim from~\eqref{eq: I1 spin2}--\eqref{eq: half an inv m=0}.
	
	\item \emph{Non-separability of $\mathbf{s=3}$ and $\mathbf{s=2}$.}
	
	 Unlike $I_1^{m=0}$, the functional $I_{3\oplus 2}^{m=0}$ cannot be decomposed into separately gauge-invariant $\mathbf{s=3}$ and $\mathbf{s=2}$ quadratic superfield actions without truncating the spinor prepotentials. As shown in Appendix~\ref{app: gauge var s3}, invariance of a general five-parameter quadratic ansatz (with coefficients $c_1, \dots, c_5$) imposes the three conditions~\eqref{eq: app s3 c-conds-d}, whose solution space is strictly two-dimensional: $c_2 = -\frac{5}{4}c_3$, $c_1 = -c_3$, and $c_4 + c_5 = \frac{5}{4}c_3$. Because the real vectors $\mathsf{G}^{++5\alpha\dot{\alpha}}$ and $\mathsf{G}^{++6\alpha\dot{\alpha}}$ couple to both spinor sectors in~\eqref{eq: 4D s=3 Gh} with different relative phases ($2i$ vs.\ $-1$ and $1$ vs.\ $\frac{5i}{2}$), no real field redefinition separates them, locking $c_1 : c_2 : c_3 = 1 : \frac{5}{4} : -1$.
	
	\item \emph{Truncation to the pure massless spin-$3$ multiplet.}
	
	 A minimal massless $4D, \mathcal{N}=2$ spin-$3$ theory can nevertheless be extracted off shell by setting the lower-spin prepotentials and their gauge parameters to zero\footnote{This is possible because their gauge transformation laws and supersymmetry transformations do not contain any other parameters/superfields.}
	\begin{equation}
		\mathsf{h}^{++6\alpha+} = \bar{\mathsf{h}}^{++6\dot{\alpha}+} = 0,
		\qquad
		\mathsf{h}^{++56} = \mathsf{h}^{++66} = 0
	\end{equation}
	(with $\mathsf{h}^{++6\alpha\dot{\alpha}}$ kept). Then $I_1^{m=0} = 0$, the remaining gauge and supersymmetry laws follow directly from~\eqref{eq: gauge h spin3} and~\eqref{eq: 4D s=3 Gh} with the $\mathbf{s=2}$ spinors dropped, and the complex combination
	\begin{equation}
		\mathcal{W}^{++\alpha\dot{\alpha}}
		:= \mathsf{G}^{++5\alpha\dot{\alpha}} + 2i\,\mathsf{G}^{++6\alpha\dot{\alpha}}
		= (\mathsf{h}^{++5\alpha\dot{\alpha}} + 2i\,\mathsf{h}^{++6\alpha\dot{\alpha}})
		+ 4i\,\theta^-_\beta \mathsf{h}^{++(\alpha\beta)\dot{\alpha}+}
	\end{equation}
	is half-analytic ($\bar{\mathcal{D}}^+_{\dot{\beta}}\mathcal{W}^{++\alpha\dot{\alpha}} = 0$) and transforms homogeneously as $\delta\mathcal{W}^{++\alpha\dot{\alpha}} = \mathcal{D}^{++}_{4D}\Lambda_{\mathcal{W}}^{\alpha\dot{\alpha}}$. By the same half-analyticity argument as~\eqref{eq: half an inv m=0}, the functional
	\begin{equation}
		I_{\mathcal{W}}^{m=0}
		:= \frac{1}{8}\int d^4x\,d^8\theta\,du\,\Big[\mathcal{W}^{++\alpha\dot{\alpha}}\mathcal{W}^{--}_{\alpha\dot{\alpha}} + \text{c.c.}\Big]
		= \frac{1}{4}\int d^4x\,d^8\theta\,du\,\left(\mathsf{G}^{++5\alpha\dot{\alpha}}\mathsf{G}^{--5}_{\alpha\dot{\alpha}} - 4\,\mathsf{G}^{++6\alpha\dot{\alpha}}\mathsf{G}^{--6}_{\alpha\dot{\alpha}}\right)
	\end{equation}
	is separately gauge-invariant. Subtracting it from $I_{3\oplus 2}^{m=0}$ cancels the $\mathsf{G}^{++6\alpha\dot{\alpha}}\mathsf{G}^{--6}_{\alpha\dot{\alpha}}$ term identically and recovers the canonical off-shell action of the massless $4D, \mathcal{N}=2$ spin-$3$ supermultiplet~\cite{Buchbinder:2021ite},
	\begin{equation}
		S_{4D}^{\text{spin-3},\,m=0}
		=
		\int d^4x\,d^8\theta\,du\,
		\left(
		\frac{1}{4}\mathsf{G}^{++(\alpha_1\alpha_2)(\dot{\alpha}_1\dot{\alpha}_2)}\mathsf{G}^{--}_{(\alpha_1\alpha_2)(\dot{\alpha}_1\dot{\alpha}_2)}
		+ \mathsf{G}^{++5\alpha\dot{\alpha}}\mathsf{G}^{--5}_{\alpha\dot{\alpha}}
		\right),
	\end{equation}
	depending exclusively on the massless spin-3 prepotentials $$\{\mathsf{h}^{++(\alpha_1\alpha_2)(\dot{\alpha}_1\dot{\alpha}_2)},\, \mathsf{h}^{++5\alpha\dot{\alpha}},\, \mathsf{h}^{++(\alpha\beta)\dot{\alpha}+},\, \bar{\mathsf{h}}^{++\alpha(\dot{\alpha}\dot{\beta})+}\}.$$
	
		\item \emph{Truncation to the pure massless spin-$2$ (supergravity) multiplet.} 
		
		An isolated massless $4D, \mathcal{N}=2$ supergravity action can similarly be extracted by truncating the $\mathbf{s=3}$ sector,
	\begin{equation}
		\mathsf{h}^{++(\alpha_1\alpha_2)(\dot{\alpha}_1\dot{\alpha}_2)} = 0,
		\qquad
		\mathsf{h}^{++(\alpha\beta)\dot{\alpha}+} = \bar{\mathsf{h}}^{++\alpha(\dot{\alpha}\dot{\beta})+} = 0
	\end{equation}
	(together with the corresponding gauge parameters $\lambda^{(\alpha_1\alpha_2)(\dot{\alpha}_1\dot{\alpha}_2)} = \lambda^{(\alpha\beta)\dot{\alpha}+} = \bar{\lambda}^{\alpha(\dot{\alpha}\dot{\beta})+} = 0$), which is consistent with both~\eqref{eq: gauge h spin3} and~\eqref{eq: 4D s=3 Gh}, while temporarily retaining the auxiliary bosonic prepotentials $\mathsf{h}^{++5\alpha\dot{\alpha}}$ and $\mathsf{h}^{++66}$ (since $\mathsf{h}^{++6\alpha+}, \bar{\mathsf{h}}^{++6\dot{\alpha}+}$ enter their gauge and supersymmetry transformations). After dropping the decoupled $\mathbf{s=1}$ functional $\frac{5}{4}I_1^{m=0}$, the remaining truncated superfields $\mathsf{G}^{++5\alpha\dot{\alpha}}$ and $\mathsf{G}^{++6\alpha\dot{\alpha}}$ in~\eqref{eq: 4D s=3 Gh} form a half-analytic complex combination,
	\begin{equation}
		\begin{split}
		\mathcal{V}^{++\alpha\dot{\alpha}}
		:= \mathsf{G}^{++5\alpha\dot{\alpha}} + \frac{2i}{5}\,\mathsf{G}^{++6\alpha\dot{\alpha}}
	= \left(\mathsf{h}^{++5\alpha\dot{\alpha}} + \frac{2i}{5}\,\mathsf{h}^{++6\alpha\dot{\alpha}}\right)
		- 2\,\theta^{-\alpha}\bar{\mathsf{h}}^{++6\dot{\alpha}+}.
		\end{split}
	\end{equation}
By the same half-analyticity argument as in~\eqref{eq: half an inv m=0}, the functional
	\begin{equation}
		\begin{split}
		I_{\mathcal{V}}^{m=0}
		:=& \frac{1}{2}\int d^4x\,d^8\theta\,du\,\Big[\mathcal{V}^{++\alpha\dot{\alpha}}\mathcal{V}^{--}_{\alpha\dot{\alpha}} + \text{c.c.}\Big]
		\\=& \int d^4x\,d^8\theta\,du\,\left(\mathsf{G}^{++5\alpha\dot{\alpha}}\mathsf{G}^{--5}_{\alpha\dot{\alpha}} - \frac{4}{25}\,\mathsf{G}^{++6\alpha\dot{\alpha}}\mathsf{G}^{--6}_{\alpha\dot{\alpha}}\right)
		\end{split}
	\end{equation}
	is separately gauge-invariant (and manifestly supersymmetric). Subtracting $\frac{5}{4}I_{\mathcal{V}}^{m=0}$ from the truncated functional $I_{3\oplus 2}^{m=0}$ in~\eqref{eq: I32 spin3} cancels $\mathsf{G}^{++5\alpha\dot{\alpha}}\mathsf{G}^{--5}_{\alpha\dot{\alpha}}$ identically (so both $\mathsf{h}^{++5\alpha\dot{\alpha}}$ and $\mathsf{h}^{++66}$ drop out of the action) and leaves
	\begin{equation}
		S_{4D}^{\text{spin-2},\,m=0}
		= -\frac{4}{5}\int d^4x\,d^8\theta\,du\,
		\left(
		\mathsf{G}^{++6\alpha\dot{\alpha}}\mathsf{G}^{--6}_{\alpha\dot{\alpha}}
		+ \frac{25}{16}\,\mathsf{G}^{++56}\mathsf{G}^{--56}
		\right).
	\end{equation}
	Rescaling $\tilde{\mathsf{G}}^{++\alpha\dot{\alpha}} := \frac{8}{5}\,\mathsf{G}^{++6\alpha\dot{\alpha}}\big|_{\text{trunc}}$ (i.e.\ $\tilde{\mathsf{h}}^{++\alpha\dot{\alpha}} := \frac{8}{5}\,\mathsf{h}^{++6\alpha\dot{\alpha}}$ and $\tilde{\lambda}^{\alpha\dot{\alpha}} := \frac{8}{5}\,\lambda^{6\alpha\dot{\alpha}}$) matches the linearized $4D, \mathcal{N}=2$ supergravity relations~\eqref{eq: 4D sugra G vs h}, gauge laws~\eqref{eq: gauge h spin2}, and supersymmetry laws~\eqref{eq: susy h spin2} verbatim, rewriting the action in the canonical $1:4$ form of Section~\ref{sec: spin-2}:
	\begin{equation}
		S_{4D}^{\text{spin-2},\,m=0}
		= -\frac{5}{16}\int d^4x\,d^8\theta\,du\,
		\left(
		\tilde{\mathsf{G}}^{++\alpha\dot{\alpha}}\tilde{\mathsf{G}}^{--}_{\alpha\dot{\alpha}}
		+ 4\,\mathsf{G}^{++56}\mathsf{G}^{--56}
		\right).
	\end{equation}

\end{enumerate}

The examples considered show how massless four-dimensional actions can be extracted from the superspace dimensional reduction of higher-spin theory with extended supersymmetry. The features presented in these examples carry over directly to the case of arbitrary spin as well.

\subsection{Massive spin-$3$ BPS supermultiplet ($m \neq 0$)}

At a fixed non-zero Kaluza--Klein level $n \ge 1$ ($m := m_n = n/r > 0$, $\partial_5 = 0$), the Fourier expansion~\eqref{eq: KK exp} operates exactly as in Section~\ref{eq: massive spin 2 BPS}:

\smallskip

$\bullet$  the five bosonic prepotentials ($M = (\alpha_1\alpha_2)(\dot{\alpha}_1\dot{\alpha}_2),\, 5\alpha\dot{\alpha},\, 6\alpha\dot{\alpha},\, 56,\, 66$) complexify with $\tilde{\mathcall{h}}^{++M} := \widetilde{\mathcall{h}^{++M}} = \mathcall{h}_{(-)}^{++M}$ (writing $\mathcall{h}^{++M} := \mathcall{h}_{(+)}^{++M}$), 

$\bullet$  the reality conditions~\eqref{eq: spin3 h reality} pair opposite $x^6$-momenta with opposite spinor chiralities for both spinor sets:
\begin{equation}
	\widetilde{\mathcall{h}_{(\pm)}^{++(\alpha\beta)\dot{\alpha}+}} = \bar{\mathcall{h}}_{(\mp)}^{++\alpha(\dot{\alpha}\dot{\beta})+},
	\qquad
	\widetilde{\mathcall{h}_{(\pm)}^{++6\alpha+}} = \bar{\mathcall{h}}_{(\mp)}^{++6\dot{\alpha}+}.
\end{equation}

\medskip

 Thus, the independent complex analytic prepotentials at mass level $m$ are
 \begin{equation}
 	\begin{split}
 		\Big\{
 		&\mathcall{h}^{++(\alpha_1\alpha_2)(\dot{\alpha}_1\dot{\alpha}_2)},\,
 		\mathcall{h}^{++5\alpha\dot{\alpha}},\,
 		\mathcall{h}_{(+)}^{++(\alpha\beta)\dot{\alpha}+},\,
 		\bar{\mathcall{h}}_{(+)}^{++\alpha(\dot{\alpha}\dot{\beta})+},\,
 		\mathcall{h}_{(-)}^{++(\alpha\beta)\dot{\alpha}+},\,
 		\bar{\mathcall{h}}_{(-)}^{++\alpha(\dot{\alpha}\dot{\beta})+},
 		\\
 		&\mathcall{h}^{++6\alpha\dot{\alpha}},\,
 		\mathcall{h}^{++56},\,
 		\mathcall{h}_{(+)}^{++6\alpha+},\,
 		\bar{\mathcall{h}}_{(+)}^{++6\dot{\alpha}+},\,
 		\mathcall{h}_{(-)}^{++6\alpha+},\,
 		\bar{\mathcall{h}}_{(-)}^{++6\dot{\alpha}+},\,
 		\mathcall{h}^{++66}
 		\Big\},
 	\end{split}
 \end{equation}
 comprising twice as many real off-shell components as the massless set~\eqref{eq: spin3 prepot set}.

Because $\mathcal{D}^+_{\hat{\alpha}} = \partial^+_{\hat{\alpha}}$ is undeformed, the complex supersymmetry-invariant superfields $\mathcal{G}^{++M}$ and $\tilde{\mathcal{G}}^{++M} := \widetilde{\mathcal{G}^{++M}}$, their gauge transformations (cf.~\eqref{eq: gauge h spin2 massive}), and the rigid BPS supersymmetry transformations (including the $\pm 2im(\epsilon^{\alpha-}\theta^+_\alpha + \bar{\epsilon}^-_{\dot{\alpha}}\bar{\theta}^{\dot{\alpha}+})$ active central-charge phase shifts) retain the exact form of Section~\ref{sec: 51} upon substituting $h^{++} \to \mathcall{h}^{++}$ (resp.\ $\tilde{\mathcall{h}}^{++}$), labeling the spinor modes by $(+)$ (resp.\ $(-)$), and replacing $\mathcal{D}^{\pm\pm} \to \mathcal{D}^{\pm\pm}_{\pm m}$ and $\mathcal{D}^-_{\hat{\alpha}} \to \mathcal{D}^-_{\pm m\,\hat{\alpha}}$.

Integrating over $x_a^6$ in~\eqref{eq: S4D spin3 spinor} yields the massive BPS spin-$3$ action:
\begin{equation}\label{eq: S4D spin3 massive}
	\boxed{
		\begin{split}
			S_{4D}^{(m)}
			=
			\int d^4x\, d^8\theta\, du\,
			\Bigg(
			&\frac{1}{4}\mathcal{G}^{++(\alpha_1\alpha_2)(\dot{\alpha}_1\dot{\alpha}_2)}\tilde{\mathcal{G}}^{--}_{(\alpha_1\alpha_2)(\dot{\alpha}_1\dot{\alpha}_2)}
			+ \frac{5}{4}\mathcal{G}^{++5\alpha\dot{\alpha}}\tilde{\mathcal{G}}^{--5}_{\alpha\dot{\alpha}}
			\\
			&- \mathcal{G}^{++6\alpha\dot{\alpha}}\tilde{\mathcal{G}}^{--6}_{\alpha\dot{\alpha}}
			- \frac{5}{2}\mathcal{G}^{++56}\tilde{\mathcal{G}}^{--56}
			+ \frac{5}{4}\mathcal{G}^{++66}\tilde{\mathcal{G}}^{--66}
			+ \text{c.c.}
			\Bigg),
		\end{split}
	}
\end{equation}
where $\mathcal{G}^{--M}$ and $\tilde{\mathcal{G}}^{--M}$ obey $\mathcal{D}^{++}_m\mathcal{G}^{--M} = \mathcal{D}^{--}_m\mathcal{G}^{++M}$ and $\mathcal{D}^{++}_{-m}\tilde{\mathcal{G}}^{--M} = \mathcal{D}^{--}_{-m}\tilde{\mathcal{G}}^{++M}$. As demonstrated explicitly in Appendix~\ref{app: gauge var s3}, the $\partial_6$-dependent central-charge variations~\eqref{eq: app s3 c-var-d6}--\eqref{eq: app s3 c-conds-d6} uniquely fix all five relative coefficients in~\eqref{eq: S4D spin3 massive} up to an overall factor:
\begin{itemize}
	\item the $\mathbf{3}\text{--}\mathbf{3}$ conditions alone lock $c_1 : c_2 : c_3 = 1 : \frac{5}{4} : -1$, so even the spin-$3$ sector cannot be made massive without $\mathcal{G}^{++6\alpha\dot{\alpha}}$;
	\item splitting $S_{4D}^{(m)} = I_{3\oplus 2}^{(m)} + \frac{5}{4} I_1^{(m)}$ leaves non-vanishing variations proportional to $-10im$ and $+8im$ that cancel only in the total combination $-10im + \frac{5}{4}(8im) = 0$.
\end{itemize}
Thus, at $m \neq 0$, the complexified $\mathbf{s=3}$, $\mathbf{s=2}$, and $\mathbf{s=1}$ sectors fuse via a supersymmetric St\"uckelberg mechanism into a single CPT-invariant massive $4D, \mathcal{N}=2$ BPS spin-$3$ supermultiplet.

\smallskip
\noindent\textbf{On-shell and off-shell degrees of freedom.}
\smallskip

Reading the on-shell spectrum directly from Appendix~\ref{app:bps-reps}, a CPT-invariant massive $4D, \mathcal{N}=2$ BPS spin-$3$ multiplet has the spin content $2 \times [(3),\, 2(\tfrac{5}{2}),\, (2)]$ with $24_B + 24_F$ real degrees of freedom, matching the sum of the three complexified massless sectors: 
$$3 \times [2 \times (4_B + 4_F)] = 24_B + 24_F.$$

For the off-shell count in the Wess--Zumino gauge, applying the exact same rule as in Section~\ref{eq: massive spin 2 BPS}  yields at $m=0$:
\begin{equation*}
	\mathbf{s=3}:\; (9 + 4)(8_B + 8_F) = 104_B + 104_F,
	\qquad
	\mathbf{s=2}:\; 40_B + 40_F,
	\qquad
	\mathbf{s=1}:\; 8_B + 8_F,
\end{equation*}
summing to $152_B + 152_F$ (matching  Section~\ref{sec: 5D HS}). At $m \neq 0$, the triangular mass deformation preserves the number of independent complex gauge parameters, simply doubling every real sector to give 
$$2 \times (152_B + 152_F) = 304_B + 304_F$$
real off-shell degrees of freedom.

\section{Reduction in the general spin-$s$ case}\label{sec: gen case}

We now extend the four-step strategy of Section~\ref{sec: reduction-strategy} to an arbitrary integer spin $s \ge 2$, using the generating-polynomial formulas of Appendix~\ref{app: reduction}. This section presents the main result of our paper, namely the off-shell harmonic superspace actions for the massive $4D, \mathcal{N}=2$ BPS supermultiplets of arbitrary integer spin $s \ge 2$.

\subsection{Prepotential decomposition, analytic operator, and symmetries}

To keep the arbitrary-spin decomposition transparent, we begin by briefly recalling the generating-polynomial description of symmetric traceless $5D$ tensors developed in Appendix~\ref{app: reduction}. Introducing an auxiliary $5D$ vector $\xi_{\hat{a}} = (\xi_a, \zeta)$, any totally symmetric rank-$r$ tensor $T^{\hat{a}_1\dots\hat{a}_r}$ is encoded in a homogeneous polynomial 
$$
T^{(r)}(\xi, \zeta) := T^{\hat{a}_1\dots\hat{a}_r}\xi_{\hat{a}_1}\cdots\xi_{\hat{a}_r},
$$
 while the $5D$ tracelessness condition takes the differential form $$(\Box_\xi - \partial_\zeta^2)T^{(r)}(\xi, \zeta) = 0.$$ Expanding each $4D$ coefficient in powers of $\xi^2$ and solving this constraint relates all $4D$ traces to components with additional indices along the sixth direction, allowing us to express $T^{(r)}(\xi, \zeta)$ solely in terms of irreducible $4D$-traceless tensors. This polynomial bookkeeping applies directly to both the bosonic and fermionic prepotentials in~\eqref{H} and, upon replacing $(\xi_a, \zeta) \to (\partial_a, \partial_6)$, translates immediately into the $4D$ decomposition of the operator $\hat{\mathcal{H}}_s^{++}$.

\subsection*{Bosonic prepotentials from $5D$ vector tracelessness.}

For a rank-$r$ symmetric traceless $5D$ tensor $T^{\hat{a}_1\dots\hat{a}_r}$, the generating-polynomial expansion~\eqref{eq: app T exp} of Appendix~\ref{app: reduction} reads
\begin{equation*}
	T^{(r)}(\xi, \zeta)
	=
	\sum_{q=0}^{r} \binom{r}{q}
	\sum_{p=0}^{\lfloor (r-q)/2 \rfloor}
	\frac{1}{4^p}\,\frac{r-q-2p+1}{r-q-p+1}\binom{r-q}{p}
	\,\zeta^q (\xi^2)^p \check{T}_{(q,2p)}(\xi).
\end{equation*}
The $5D$ tracelessness condition~\eqref{eq: traceless 5D} enforces the recursion~\eqref{eq: app T red}, $\check{T}_{(q,2p)} = \check{T}_{(q+2,2p-2)}$, which recursively identifies every $4D$ trace ($p \ge 1$) with a pure $4D$-traceless component having $q + 2p$ indices equal to $6$:
\begin{equation}\label{eq: gen trace id}
	\check{T}_{(q,2p)} = \check{T}_{(q+2p,0)}.
\end{equation}
All independent components of $T^{\hat{a}_1\dots\hat{a}_r}$ are therefore exhausted by the $r+1$ symmetric $4D$-traceless tensors $\{\check{T}_{(q,0)}^{a(r-q)}\}_{q=0}^{r}$, where $q$ counts the number of indices equal to $6$ and $r-q$ is the $4D$ tensor rank. In terms of these independent tensors, the generating polynomial reorganizes into the compact sum~\eqref{eq: app T indep},
\begin{equation*}
	T^{(r)}(\xi, \zeta) = \sum_{q=0}^{r} P_q^r(\zeta, \xi^2)\,\check{T}_{(q,0)}(\xi),
\end{equation*}
with the homogeneous degree-$q$ polynomials $P_q^r(\zeta, \xi^2)$ given explicitly in~\eqref{eq: app Pqr}.

\smallskip

Applying this decomposition to $h^{++\hat{a}(s-1)}$ ($r = s-1$) and $h^{++5\hat{a}(s-2)}$ ($r = s-2$), and introducing the $4D$ spin label $k := s - q$, we obtain the independent bosonic $4D$ analytic prepotentials:
\begin{equation}\label{eq: gen bos decomp}
	\begin{split}
		h^{++\hat{a}(s-1)}
		&\;\to\;
		\big\{h^{++a(k-1)\,6(s-k)}\big\}_{k=1}^{s}
		\;\;\;\longleftrightarrow\;
		\big\{h^{++\alpha(k-1)\dot{\alpha}(k-1)\,6(s-k)}\big\}_{k=1}^{s},
		\\
		h^{++5\hat{a}(s-2)}
		&\;\to\;
		\big\{h^{++5\,a(k-2)\,6(s-k)}\big\}_{k=2}^{s}
		\;\longleftrightarrow\;
		\big\{h^{++5\,\alpha(k-2)\dot{\alpha}(k-2)\,6(s-k)}\big\}_{k=2}^{s},
	\end{split}
\end{equation}
where $h^{++a(r-q)\,6(q)} := \check{h}_{(q,0)}^{++a(r-q)}$ (and analogously for the $5$-compensator components), and each $4D$ vector index is converted to bispinor indices via~\eqref{eq: vect and spinor}. The supersymmetry-invariant superfields $G^{++\hat{a}(s-1)}$ and $G^{++5\hat{a}(s-2)}$ decompose identically into $G^{++\alpha(k-1)\dot{\alpha}(k-1)\,6(s-k)}$ and $G^{++5\,\alpha(k-2)\dot{\alpha}(k-2)\,6(s-k)}$.

\subsection*{Fermionic prepotentials from $5D$ $\gamma$-tracelessness.}

First, $5D$ vector tracelessness~\eqref{eq: app T exp}--\eqref{eq: app T red} applied to the rank-$(s-2)$ fermionic prepotential $h^{++\hat{a}(s-2)\hat{\alpha}+}$ reduces it to the independent $4D$-traceless tensor-spinors (setting $n := s - 2 - q$, so $n = 0, \dots, s-2$ and $q = s - 2 - n$):
\begin{equation*}
	\big\{\check{h}^{++\alpha(n)\dot{\alpha}(n)\,6(q)\,\beta+},\; \bar{\check{h}}^{++\alpha(n)\dot{\alpha}(n)\,6(q)\,\dot{\beta}+}\big\}_{n=0}^{s-2}.
\end{equation*}
Here and below, $\check{h}$ denotes the $4D$-traceless projections before spinor decomposition, whereas $h^{++\dots}$ without a check denotes the irreducible totally symmetric $4D$ prepotentials. For $n = 0$, no $\varepsilon$-trace exists, so $\check{h}^{++6(s-2)\beta+} = h^{++6(s-2)\beta+}$ (and similarly for the conjugate). For each $n \ge 1$, the tensor product $(\frac{n}{2}, \frac{n}{2}) \otimes (\frac{1}{2}, 0)$ (and its conjugate) splits into a totally symmetric spinor and an $\varepsilon$-trace part:
\begin{equation}\label{eq: gen ferm split}
	\begin{split}
		\check{h}^{++\alpha(n)\dot{\alpha}(n)\,6(q)\,\beta+}
		&= h^{++(\alpha(n)\beta)\dot{\alpha}(n)\,6(q)+}
		+ \varepsilon^{(\alpha_1|\beta}\psi^{++|\alpha_2\dots\alpha_n)\dot{\alpha}(n)\,6(q)+},
		\\
		\bar{\check{h}}^{++\alpha(n)\dot{\alpha}(n)\,6(q)\,\dot{\beta}+}
		&= \bar{h}^{++\alpha(n)(\dot{\alpha}(n)\dot{\beta})\,6(q)+}
		+ \varepsilon^{(\dot{\alpha}_1|\dot{\beta}}\bar{\psi}^{++\alpha(n)|\dot{\alpha}_2\dots\dot{\alpha}_n)\,6(q)+}.
	\end{split}
\end{equation}

Next, impose the $5D$ $\gamma$-tracelessness condition on the original prepotential,
\begin{equation*}
	(\gamma_a)_{\hat{\alpha}}{}^{\hat{\beta}} h^{++a\,b(n-1)\,6(q)+}_{\hat{\beta}}
	- (\gamma^4)_{\hat{\alpha}}{}^{\hat{\beta}} h^{++b(n-1)\,6(q+1)+}_{\hat{\beta}} = 0,
\end{equation*}
and project the free indices $b(n-1)$ onto their $4D$-traceless part. Converting $b(n-1)$ to bispinor indices via~\eqref{eq: vect and spinor}--\eqref{eq: sigma vector} expresses the resulting relation in terms of the irreducible components of~\eqref{eq: gen ferm split} for every $n = 1, \dots, s-2$:
\begin{equation}\label{eq: gen gamma eq}
	\begin{split}
		&\frac{n+1}{n}\,\bar{\psi}^{++}{}_{\alpha}{}^{\gamma(n-1)\dot{\gamma}(n-1)\,6(q)+}
		+ \frac{n-1}{n}\,\delta_\alpha^{(\gamma_1}\bar{h}^{++\gamma_2\dots\gamma_{n-1})\dot{\gamma}(n-1)\,6(q+2)+}
		\\
		&\qquad = i\,h^{++(\gamma(n-1)}{}_{\alpha)}{}^{\dot{\gamma}(n-1)\,6(q+1)+}
		- i\,\delta_\alpha^{(\gamma_1}\psi^{++\gamma_2\dots\gamma_{n-1})\dot{\gamma}(n-1)\,6(q+1)+},
	\end{split}
\end{equation}
together with its tilde conjugate. 
Starting from $n = 1$ (where $\psi = 0$ at $n-1 = 0$, reproducing~\eqref{eq: spin3 gamma trace}), the trace terms proportional to $\frac{n-1}{n}\,\delta_\alpha^{(\gamma_1}\bar{h}$ cancel identically between the two sides by induction on $n$, leaving the exact algebraic solution for all $n = 1, \dots, s-2$ (with $q = s - 2 - n$):
\begin{equation}\label{eq: gen gamma trace}
	\begin{split}
		\psi^{++\alpha(n-1)\dot{\alpha}(n)\,6(q)+}
		&= \frac{i n}{n+1}\,\bar{h}^{++\alpha(n-1)\dot{\alpha}(n)\,6(q+1)+},
		\\
		\bar{\psi}^{++\alpha(n)\dot{\alpha}(n-1)\,6(q)+}
		&= \frac{i n}{n+1}\,h^{++\alpha(n)\dot{\alpha}(n-1)\,6(q+1)+}.
	\end{split}
\end{equation}
Thus every $\varepsilon$-trace component is eliminated in terms of the totally symmetric spinor prepotential of the adjacent lower rank $n-1$.

\subsection*{Analytic superdifferential operator $\hat{\mathcal{H}}_s^{++}$.}

Setting $\xi_a \to \partial_a$ and $\zeta \to \partial_6$ (so that $\xi^2 \to \Box_4 = \eta^{ab}\partial_a\partial_b = 2\partial^{\alpha\dot{\alpha}}\partial_{\alpha\dot{\alpha}}$) in~\eqref{eq: app T indep} and substituting~\eqref{eq: gen bos decomp}, \eqref{eq: gen ferm split}, and~\eqref{eq: gen gamma trace} into~\eqref{H} gives the complete irreducible $4D$ representation of the analytic superdifferential operator $\hat{\mathcal{H}}_s^{++}$:
\begin{equation}\label{eq: Hs 4D spinor}
	\begin{split}
		\hat{\mathcal{H}}_s^{++}
		&= \sum_{k=1}^{s}
		h^{++\alpha(k-1)\dot{\alpha}(k-1)\,6(s-k)}\,
		P_{s-k}^{s-1}(\partial_6, \Box_4)\,
		\partial_{\alpha_1\dot{\alpha}_1}\cdots\partial_{\alpha_{k-1}\dot{\alpha}_{k-1}}
		\\
		&\quad + \sum_{k=2}^{s}
		h^{++5\,\alpha(k-2)\dot{\alpha}(k-2)\,6(s-k)}\,
		P_{s-k}^{s-2}(\partial_6, \Box_4)\,
		\partial_{\alpha_1\dot{\alpha}_1}\cdots\partial_{\alpha_{k-2}\dot{\alpha}_{k-2}}\,\partial_5
		\\
		&\quad + \sum_{k=2}^{s}
		h^{++\alpha(k-1)\dot{\alpha}(k-2)\,6(s-k)+}
		\Big[
		P_{s-k}^{s-2}(\partial_6, \Box_4)\,\partial^-_{\alpha_{k-1}}
		\\
		&\qquad\qquad\qquad
		+ \frac{i(k-1)}{k}\,P_{s-k-1}^{s-2}(\partial_6, \Box_4)\,\bar{\partial}^{-\dot{\alpha}_{k-1}}\partial_{\alpha_{k-1}\dot{\alpha}_{k-1}}
		\Big]
		\partial_{\alpha_1\dot{\alpha}_1}\cdots\partial_{\alpha_{k-2}\dot{\alpha}_{k-2}}
		\\
		&\quad + \sum_{k=2}^{s}
		\bar{h}^{++\alpha(k-2)\dot{\alpha}(k-1)\,6(s-k)+}
		\Big[
		P_{s-k}^{s-2}(\partial_6, \Box_4)\,\bar{\partial}^-_{\dot{\alpha}_{k-1}}
		\\
		&\qquad\qquad\qquad
		+ \frac{i(k-1)}{k}\,P_{s-k-1}^{s-2}(\partial_6, \Box_4)\,\partial^{-\alpha_{k-1}}\partial_{\alpha_{k-1}\dot{\alpha}_{k-1}}
		\Big]
		\partial_{\alpha_1\dot{\alpha}_1}\cdots\partial_{\alpha_{k-2}\dot{\alpha}_{k-2}},
	\end{split}
\end{equation}
where we adopt the conventions $P_{-1}^{s-2} := 0$ and that empty products of derivatives (occurring at $k=1$ in the first sum and at $k=2$ in the remaining sums) equal~$1$. In the fermionic $\varepsilon$-trace pieces, we shifted the summation label to $k := n + 1$ so that each spin-$k$ spinor prepotential is collected in one place. For $s = 2$ (using $P_0^0 = P_0^1 = 1$, $P_1^1 = \partial_6$) and $s = 3$ (using $P_1^2 = 2\partial_6$, $P_2^2 = \partial_6^2 + \frac{1}{4}\Box_4$), eq.~\eqref{eq: Hs 4D spinor} reproduces the operators of Section~\ref{sec: spin-2} and eq.~\eqref{eq: H3 4D spinor} verbatim. 

Replacing $$(h^{++}, \partial^-, \bar{\partial}^-) \to (G^{++}, \mathcal{D}^-, \bar{\mathcal{D}}^-)$$ in~\eqref{eq: Hs 4D spinor} immediately gives its rigid-supersymmetry-invariant form, encoding all relations~\eqref{Gh} and constraints~\eqref{constr} in $4D$ notation, while all residual $p \ge 1$ vector-trace components are automatically encoded in the $\Box_4$-terms inside $P_q^r(\partial_6, \Box_4)$.

\subsection*{Resulting $4D$ multiplet content and hierarchy of couplings}

Combining~\eqref{eq: gen bos decomp} and the independent
spinor prepotentials left by~\eqref{eq: gen ferm split}
and~\eqref{eq: gen gamma trace}, the unconstrained,
Grassmann-analytic, $x^5$-independent $4D$ prepotentials
can be organized into sets corresponding to the standard
off-shell prepotential content of massless
$4D,\mathcal{N}=2$ multiplets of spins $k=1,\dots,s$
\cite{Buchbinder:2021ite}:
\begin{equation}\label{eq: gen prepot content}
	\boxed{
	\bigoplus_{k=2}^{s}
	\underbrace{
		\left\{
		\begin{array}{ll}
			h^{++\alpha(k-1)\dot{\alpha}(k-1)\,6(s-k)}, &
			h^{++5\,\alpha(k-2)\dot{\alpha}(k-2)\,6(s-k)}, \\[0.6ex]
			h^{++\alpha(k-1)\dot{\alpha}(k-2)\,6(s-k)+}, &
			\bar{h}^{++\alpha(k-2)\dot{\alpha}(k-1)\,6(s-k)+}
		\end{array}
		\right\}
	}_{\mathbf{s=k}}
	\;\oplus\;
	\underbrace{
		\big\{h^{++6(s-1)}\big\}
	}_{\mathbf{s=1}}.
}
\end{equation}
 This identifies the
four-dimensional multiplet content of the reduction,
without implying that the corresponding sectors define
independent gauge-invariant actions.

Comparing the $h^{++}$- and $G^{++}$-representations of~\eqref{eq: Hs 4D spinor} makes the nearest-neighbor staircase of couplings completely transparent:
\begin{itemize}
	\item The top-rank superfield $G^{++\alpha(s-1)\dot{\alpha}(s-1)}$ depends exclusively on the $\mathbf{s}$ prepotentials.
	\item For each $r_0 = 1, \dots, s-2$ (setting $k := r_0 + 2 \in \{3, \dots, s\}$), the pair of superfields sharing the same $4D$ Lorentz indices, $G^{++5\,\alpha(r_0)\dot{\alpha}(r_0)\,6(s-2-r_0)}$ and $G^{++\alpha(r_0)\dot{\alpha}(r_0)\,6(s-1-r_0)}$, mixes the adjacent spinor prepotentials of spins $k$ and $k-1$ (as in eq. \eqref{eq: 4D s=3 Gh} in the spin-3 case). 
	
	\item At the bottom ($r_0 = 0$), the two scalars $G^{++5\,6(s-2)}$ and $G^{++6(s-1)}$ depend exclusively on the $\mathbf{s=2}$ spinors $h^{++6(s-2)\alpha+}, \bar{h}^{++6(s-2)\dot{\alpha}+}$, so the complex combination
	\begin{equation}\label{eq: gen W}
		W^{++}_{(s)} := G^{++5\,6(s-2)} + i\,G^{++6(s-1)}
		= \big(h^{++5\,6(s-2)} + i\,h^{++6(s-1)}\big) + 4i\,\theta^-_\alpha h^{++6(s-2)\alpha+}
	\end{equation}
	satisfies the half-analyticity constraint $\bar{\mathcal{D}}^+_{\dot{\alpha}} W^{++}_{(s)} = 0$ for every $s \ge 2$.
\end{itemize}

The symmetries inherit the exact operator structure of Sections~\ref{sec: spin-2}--\ref{sec: spin-3}: the analytic gauge-parameter operator $\hat{\Lambda}_s$~\eqref{eq: Lambda 5D} has the identical expansion~\eqref{eq: Hs 4D spinor} (with $h^{++} \to \lambda$, $G^{++} \to \Lambda$, and $U(1)$ charges shifted by $-2$). Consequently, $$\delta_\Lambda \hat{\mathcal{H}}_s^{++} = [\mathcal{D}^{++}, \hat{\Lambda}_s]$$ gives $\mathcal{D}^{++}$-shifts plus $\theta^+$-dependent nearest-neighbor mixings on $h^{++}$ (read off directly from~\eqref{eq: Hs 4D spinor}) and homogeneous laws $$\delta_\Lambda G^{++M} = \mathcal{D}^{++}\Lambda^M$$ on all covariant superfields. Rigid $4D, \mathcal{N}=2$ supersymmetry transformations follow immediately from $\delta_\epsilon G^{++M} = 0$ (cf.~\eqref{eq: 5D susy}): all spinor prepotentials are invariant, whereas the lower-spin bosonic prepotentials ($k \le s-1$) transform inhomogeneously through adjacent spinor prepotentials and thus do not form isolated flat-space multiplets.

\subsection{Action reduction and the massless limit ($m=0$)}

Applying the general tensor-contraction identity~\eqref{eq: app contraction} of Appendix~\ref{app: reduction} to both terms of the $5D$ spin-$s$ action~\eqref{S5} (with $ s-1$ and $s-2$ indices, relabeling $q = s - k$, where $k$ corresponds to the spin of superfields) yields, in $4D$ vector notation:
\begin{equation}\label{eq: S4D general vector}
	\begin{split}
		S_{5D}
		=
		\int d^4x\, dx^6\, d^8\theta\, du\,
		\Bigg[
		\sum_{k=2}^{s} (-1)^{k+1}
		\Big(
		&C_{s-k}^{s-1}\,G^{++a(k-1)\,6(s-k)}G^{--\,6(s-k)}_{a(k-1)}
		\\
		&+ \frac{2s-1}{s-1}\,C_{s-k}^{s-2}\,G^{++5\,a(k-2)\,6(s-k)}G^{--5\,6(s-k)}_{a(k-2)}
		\Big)
		\\
		&+ C_{s-1}^{s-1}\,G^{++6(s-1)}G^{--6(s-1)}
		\Bigg],
	\end{split}
\end{equation}
where the numerical coefficients $C_q^r$ are given in closed form by~\eqref{eq: app Cqr}\footnote{For example, $C_0^1 = C_1^1 = 1$, $C_0^2 = 1$, $C_1^2 = 2$, $C_2^2 = \frac{5}{4}$, reproducing Sections~\ref{sec: spin-2} and~\ref{sec: spin-3}.}. Converting each rank-$n$ $4D$-traceless contraction via eq. \eqref{eq: tensors contr to spin}, the powers of $2$ from~\eqref{eq: app Cqr} combine into a single $k$-independent prefactor $2^{1-s}$:
\begin{equation*}
	\frac{C_{s-k}^{s-1}}{2^{k-1}}
	= \frac{1}{2^{s-1}}\,\frac{k}{s}\binom{2s}{s-k},
	\qquad
	\frac{2s-1}{s-1}\,\frac{C_{s-k}^{s-2}}{2^{k-2}}
	= \frac{1}{2^{s-1}}\,\frac{2(2s-1)(k-1)}{(s-1)^2}\binom{2s-2}{s-k}.
\end{equation*}
The action in $SL(2,\mathbb{C})$ spinor notation takes the following form:
\begin{equation}\label{eq: S4D general spinor}
	\begin{split}
		S_{5D}
		= &\frac{1}{2^{s-1}}
		\int  d^4x\, dx^6\, d^8\theta\, du\,
		\Bigg[
		\sum_{k=1}^{s} (-1)^{k+1}\,\frac{k}{s}\binom{2s}{s-k}\,
		G^{++\alpha(k-1)\dot{\alpha}(k-1)\,6(s-k)}G^{--\,6(s-k)}_{\alpha(k-1)\dot{\alpha}(k-1)}
		\\
		&+ \frac{2(2s-1)}{(s-1)^2}\sum_{k=2}^{s} (-1)^{k+1}\,(k-1)\binom{2s-2}{s-k}\,
		G^{++5\,\alpha(k-2)\dot{\alpha}(k-2)\,6(s-k)}G^{--5\,6(s-k)}_{\alpha(k-2)\dot{\alpha}(k-2)}
		\Bigg].
	\end{split}
\end{equation}
The factor $(-1)^{k+1}$ automatically assigns the physical sign to every $4D$ spin-$k$ kinetic term~\cite{Buchbinder:2021ite}, while the compensators (with index 5) enter with the opposite, ghost-like sign.

\subsection*{Massless zero-mode sector ($m=0$) and extraction of pure spin-$s$ action}

Truncating to the zero mode\footnote{I.e. $\partial_5 = \partial_6 = 0$, $\mathcal{D}^{\pm\pm} \to \mathcal{D}^{\pm\pm}_{4D}$, dropping $\int dx^6$ via~\eqref{eq: KK exp}; we denote the real massless superfields by $\mathsf{h}^{++}, \mathsf{G}^{++}$.}, the half-analyticity of~\eqref{eq: gen W} ensures that the $\mathbf{s=1}$ functional
\begin{equation*}
	\begin{split}
	I_1^{(s),\,m=0}
&	= \int d^4x\,d^8\theta\,du\,\Big(\mathsf{G}^{++6(s-1)}\mathsf{G}^{--6(s-1)} - \mathsf{G}^{++5\,6(s-2)}\mathsf{G}^{--5\,6(s-2)}\Big)
\\&	= -\frac{1}{2}\int d^4x\,d^8\theta\,du\,\Big[\mathsf{W}^{++}_{(s)}\mathsf{W}^{--}_{(s)} + \text{c.c.}\Big]
	\end{split}
\end{equation*}
is separately gauge-invariant (by the exact argument of~\eqref{eq: half an inv m=0}), so
\begin{equation*}
	S_{4D}^{m=0} = I_{s\oplus\dots\oplus 2}^{m=0} + C_{s-1}^{s-1}\,I_1^{(s),\,m=0}.
\end{equation*}
Meanwhile, inside $I_{s\oplus\dots\oplus 2}^{m=0}$, the remaining sectors $k = 2, \dots, s$ are locked by the nearest-neighbor $\gamma$-trace couplings.

\medskip

To extract the canonical massless $4D, \mathcal{N}=2$ spin-$s$ action from $S_{4D}^{m=0}$, one applies the exact generalization of the $s=3$ truncation from Section~\ref{sec: spin-3}:

\smallskip

\noindent \textbf{1.} Set to zero all lower-spin spinor prepotentials ($k = 2, \dots, s-1$), all lower-spin $5$-compensators ($k = 2, \dots, s-1$), and all bosonic prepotentials with $q \ge 2$ ($k = 1, \dots, s-2$), along with their gauge parameters, keeping temporarily only the single rank-$(s-2)$ auxiliary vector-tensor $\mathsf{h}^{++6\,a(s-2)}$.

\smallskip

\noindent\textbf{2.} Then all terms with $k \le s-2$ and $\mathsf{G}^{++5\,6\,a(s-3)}$ vanish, while in~\eqref{Gh} only the $\gamma^4$-term survives in $\mathsf{G}^{++6\,a(s-2)}$ with weight $\frac{1}{s-1}$ (from symmetrizing over $s-1$ indices). Thus the complex combination
\begin{equation*}
	\mathcal{W}_{(s)}^{++a(s-2)} := \mathsf{G}^{++5\,a(s-2)} + i(s-1)\,\mathsf{G}^{++6\,a(s-2)}
	= \big(\mathsf{h}^{++5\,a(s-2)} + i(s-1)\,\mathsf{h}^{++6\,a(s-2)}\big) + 4i\,\theta^-_\beta\mathsf{h}^{++a(s-2)\beta+}
\end{equation*}
is half-analytic ($\bar{\mathcal{D}}^+_{\dot{\beta}}\mathcal{W}_{(s)}^{++a(s-2)} = 0$) and transforms homogeneously under $\mathcal{D}^{++}_{4D}$.

\smallskip

\noindent \textbf{3.} Consequently,
\begin{equation}
	\begin{split}
		I_{\mathcal{W}}^{m=0}
		&:= -\frac{1}{2}\int d^4x\,d^8\theta\,du\,\Big[\mathcal{W}_{(s)}^{++a(s-2)}\mathcal{W}_{(s)\,a(s-2)}^{--} + \text{c.c.}\Big]
		\\
		&= \int d^4x\,d^8\theta\,du\,\Big[(s-1)^2\,\mathsf{G}^{++6\,a(s-2)}\mathsf{G}^{--6}_{a(s-2)} - \mathsf{G}^{++5\,a(s-2)}\mathsf{G}^{--5}_{a(s-2)}\Big]
	\end{split}
\end{equation}
is separately gauge-invariant. Adding $\frac{(-1)^{s+1}}{s-1}I_{\mathcal{W}}^{m=0}$ to the truncated action~\eqref{eq: S4D general vector} cancels the~$\mathsf{G}^{++6\,a(s-2)}\mathsf{G}^{--6}_{a(s-2)}$ term, yielding the canonical massless gauge-invariant $4D, \mathcal{N}=2$ spin-$s$ action~\cite{Buchbinder:2021ite}:
\begin{equation}\label{eq: pure massless spin s}
	\begin{split}
		S_{4D}^{\text{spin-}s,\,m=0}
		&= (-1)^{s+1}\int d^4x\,d^8\theta\,du\,
		\Big(
		\mathsf{G}^{++a(s-1)}\mathsf{G}^{--}_{a(s-1)}
		+ 2\,\mathsf{G}^{++5\,a(s-2)}\mathsf{G}^{--5}_{a(s-2)}
		\Big)
		\\
		&= (-1)^{s+1}\,\frac{1}{2^{s-1}}\int d^4x\,d^8\theta\,du\,
		\Big(
		\mathsf{G}^{++\alpha(s-1)\dot{\alpha}(s-1)}\mathsf{G}^{--}_{\alpha(s-1)\dot{\alpha}(s-1)}
	\\&\qquad\qquad\qquad\qquad	\qquad\qquad	\qquad\qquad		+ 4\,\mathsf{G}^{++5\,\alpha(s-2)\dot{\alpha}(s-2)}\mathsf{G}^{--5}_{\alpha(s-2)\dot{\alpha}(s-2)}
		\Big),
	\end{split}
\end{equation}
which depends solely on the $4D, \mathcal{N}=2$ spin-$s$ prepotentials.
In a similar way, one can single out the massless sector of arbitrary integer spin lower than $s$.

\medskip

It is important that the extraction of the pure spin-$s$
action involves more than a simple truncation of the
lower-spin prepotentials. The additional half-analytic
functional $I_{\mathcal W}^{m=0}$ provides an independent
gauge-invariant contribution that allows one to eliminate
the residual auxiliary prepotential
$\mathsf{G}^{++6\,a(s-2)}$ from the truncated action.
This yields the canonical massless spin-$s$ formulation.

\subsection{Massive spin-$s$ BPS supermultiplet ($m \neq 0$)}

At a fixed non-zero Kaluza--Klein level $n \ge 1$ ($m := m_n = n/r > 0$, $\partial_5 = 0$), the Fourier expansion~\eqref{eq: KK exp} complexifies all bosonic prepotentials in~\eqref{eq: gen prepot content}  $$\tilde{\mathcall{h}}^{++M} := \widetilde{\mathcall{h}^{++M}} = \mathcall{h}_{(-)}^{++M} 
\quad \text{for} \quad \mathcall{h}^{++M} := \mathcall{h}_{(+)}^{++M}$$ and pairs opposite $x^6$-momenta with opposite spinor chiralities for all $s-1$ spinor sets ($k = 2, \dots, s$):
\begin{equation*}
	\begin{split}
		&\widetilde{\mathcall{h}_{(\pm)}^{++\alpha(k-1)\dot{\alpha}(k-2)\,6(s-k)+}}
		= \bar{\mathcall{h}}_{(\mp)}^{++\alpha(k-2)\dot{\alpha}(k-1)\,6(s-k)+},
		\\
		&\widetilde{\bar{\mathcall{h}}_{(\pm)}^{++\alpha(k-2)\dot{\alpha}(k-1)\,6(s-k)+}}
		= -\mathcall{h}_{(\mp)}^{++\alpha(k-1)\dot{\alpha}(k-2)\,6(s-k)+}.
	\end{split}
\end{equation*}
Because $\mathcal{D}^+_{\hat{\alpha}}$ is undeformed, the relations between $\mathcal{G}^{++}$ and $\mathcall{h}^{++}$ (encoded in~\eqref{eq: Hs 4D spinor}), the linearized gauge transformations, and the rigid BPS supersymmetry transformations keep the exact same form upon substituting $\mathcal{D}^{\pm\pm} \to \mathcal{D}^{\pm\pm}_{\pm m}$ and $\mathcal{D}^-_{\hat{\alpha}} \to \mathcal{D}^-_{\pm m\,\hat{\alpha}}$ (along with $\partial_6 \to \mp i m$ on the $(\pm)$ modes).

\smallskip

Integrating over $x_a^6$ in~\eqref{eq: S4D general spinor} yields the closed-form quadratic action for the massive $4D, \mathcal{N}=2$ BPS spin-$s$ supermultiplet:
\begin{equation}\label{eq: S4D general massive}
	\boxed{
		\begin{split}
			S_{4D}^{(m)}
			= \frac{1}{2^{s-1}}
			&\int d^4x\, d^8\theta\, du\,
			\Bigg[
			\sum_{k=1}^{s} (-1)^{k+1}\,\frac{k}{s}\binom{2s}{s-k}\,
			\mathcal{G}^{++\alpha(k-1)\dot{\alpha}(k-1)\,6(s-k)}\tilde{\mathcal{G}}^{--\,6(s-k)}_{\alpha(k-1)\dot{\alpha}(k-1)}
			\\
			&+ \frac{2(2s-1)}{(s-1)^2}\sum_{k=2}^{s} (-1)^{k+1}\,(k-1)\binom{2s-2}{s-k}\,
			\mathcal{G}^{++5\,\alpha(k-2)\dot{\alpha}(k-2)\,6(s-k)}\tilde{\mathcal{G}}^{--5\,6(s-k)}_{\alpha(k-2)\dot{\alpha}(k-2)}
			+ \text{c.c.}
			\Bigg],
		\end{split}
	}
\end{equation}
where $\mathcal{G}^{--}$ and $\tilde{\mathcal{G}}^{--}$ satisfy the deformed zero-curvature equations
 $$\mathcal{D}^{++}_m\mathcal{G}^{--} = \mathcal{D}^{--}_m\mathcal{G}^{++} 
 \quad
 \text{and}
 \quad \mathcal{D}^{++}_{-m}\tilde{\mathcal{G}}^{--} = \mathcal{D}^{--}_{-m}\tilde{\mathcal{G}}^{++}.
 $$ 
 
 Because the analytic shift $x^6 \to x_a^6$ has unit Jacobian in the full superspace measure and the Fourier modes with different $|n|$ are orthogonal, the gauge invariance of the full massive action~\eqref{eq: S4D general massive} follows directly from the gauge invariance of the five-dimensional action~\eqref{S5} under~\eqref{eq: 5D gauge G}. At the same time, as in the spin-$2$ and spin-$3$ cases discussed in Sections~\ref{sec: spin-2}--\ref{sec: spin-3} and Appendix~\ref{app: gauge var s3}, all complexified spin sectors
 \[
 \mathbf{s}\oplus\mathbf{s-1}\oplus\dots
 \oplus\mathbf{2}\oplus\mathbf{1}
 \]
 remain coupled in the massive theory. In particular, eq.~\eqref{eq: app general s vars} shows that at non-zero KK levels the central-charge variation of the isolated top spin-$s$ sector does not vanish for any integer $s \ge 2$ and can be cancelled only against the variations of the lower-spin terms. The nearest-neighbor structure identified above is thus preserved by the central-charge deformation of the harmonic derivatives. Consequently, the individual spin-$k$ sectors do not admit separate gauge-invariant actions at non-zero KK levels. The entire tower must therefore be retained to preserve gauge invariance. This provides a supersymmetric St\"uckelberg mechanism for massive $4D,\mathcal{N}=2$ BPS higher-spin supermultiplets.

 \medskip

From the representation-theoretic analysis of Appendix~\ref{app:bps-reps}, its on-shell spectrum is 
$$
2 \times [(s),\, 2(s-\tfrac{1}{2}),\, (s-1)],
\qquad
(8s)_B + (8s)_F \;\;\;  \text{real degrees of freedom}
$$ 
which matches the count $s \times [2 \times (4_B + 4_F)]$. 
Here, the overall factor of two accounts for the pair of charge-conjugate short representations associated with the opposite non-zero KK momenta, as required by
the five-dimensional reality condition.

Off shell, in the Wess--Zumino-type gauge, each spin-$k$ sector contributes 
$$8(k^2 + (k-1)^2)_B
+
8(k^2 + (k-1)^2)_F
$$ 
summing to 
$$
\frac{8s(2s^2+1)}{3}\Big|_B
+
\frac{8s(2s^2+1)}{3}\Big|_F
$$ 
 and matching eq. \eqref{eq: 5D off shell dof}.
 Since the mass deformation preserves the number of independent complex gauge parameters, the massive multiplet~\eqref{eq: S4D general massive} carries 
\begin{equation}
2\times \frac{8s(2s^2+1)}{3}\Big|_B
+
2\times \frac{8s(2s^2+1)}{3}\Big|_F
\end{equation}
 off-shell degrees of freedom.

\section{Conclusion}\label{sec: concl}

In this paper, we have extended the Kaluza--Klein
reduction procedure in harmonic superspace to massless
$5D,\mathcal N=1$ higher-spin theories \cite{Buchbinder:2025yef} and, for the first time, constructed
gauge-invariant off-shell harmonic superspace actions
for massive $4D,\mathcal N=2$ BPS higher-spin
supermultiplets of arbitrary integer spin $s\geq2$. All independent $4D$
analytic prepotentials, together with the hierarchy
of St\"uckelberg couplings between different spin
sectors, emerge directly from the decomposition of
the $5D$ analytic superdifferential operator
$\hat{\mathcal{H}}_s^{++}$, which is most transparently
organized using the generating-polynomial formalism
of Appendix~\ref{app: reduction}. The resulting
St\"uckelberg couplings assemble the massless four-dimensional
spin-$1,\ldots,s$ sectors into a single irreducible
massive $4D,\mathcal N=2$ BPS supermultiplet of
maximal spin $s$.

A central feature of our construction is the simplicity
of the resulting quadratic actions. It rests on three
basic ingredients:
\begin{enumerate}
	\item decomposing the $5D$ analytic prepotentials
	into irreducible $4D$ components;
	
	\item pairing the Fourier modes with opposite
	momenta, as required by the $5D$ reality condition,
	into complex $4D$ analytic prepotentials carrying
	opposite central charges, thereby implementing
	CPT doubling;
	
	\item identifying the KK momentum with the
	central charge, which induces the corresponding
	deformation of the harmonic derivatives
	$\mathcal{D}^{\pm\pm}_{m_n}$.
\end{enumerate}

Thus, the mass dependence is encoded entirely in
the deformed harmonic derivatives, and
no explicit mass terms need to be added to the
reduced actions. This universal prescription preserves
off-shell gauge invariance and Grassmann analyticity
for arbitrary integer spin $s\geq2$. Furthermore,
the harmonic superspace formulation allows us to work
directly with unconstrained analytic prepotentials
and their associated zero-curvature equations,
without introducing the oscillator formalism employed,
for instance, in Ref.~\cite{Buchbinder:2026oou}.

\medskip

Several open directions naturally follow from this work:
\begin{itemize}
	
	\item \textbf{Reduction to $3D$ and extended
		supersymmetry}
		
	An interesting extension would be to apply the
	Kaluza--Klein reduction to the massless
	$4D,\mathcal N=2$ higher-spin theories of
	Ref.~\cite{Buchbinder:2021ite} and investigate
	the resulting $3D,\mathcal N=4$ multiplets.
	This would yield both massless multiplets from
	the zero modes and massive multiplets from the
	non-zero KK levels. The harmonic superspace
	formulation may provide a more direct route to
	this construction than the oscillator-based
	approach used for massive $3D,\mathcal N=2$
	supermultiplets in Ref.~\cite{Buchbinder:2026oou}. 
	We are currently working in this direction
	and plan to present our results in the near future.
	
	\item \textbf{Long massive multiplets}
	
	Extending the harmonic superspace approach to
	generic long (non-BPS) massive
	$4D,\mathcal N=2$ higher-spin supermultiplets
	remains an important open problem. The
	Kaluza--Klein reduction considered here produces
	only BPS multiplets, since the momentum along
	the compact dimension becomes a central charge
	and the resulting mass saturates the BPS bound.
	Consequently, the construction of long massive
	multiplets requires new off-shell techniques.
	A potentially useful starting point is the recent
	study of the harmonic superspace realization of
	$\mathcal N=2$ super-Casimir operators and the
	decomposition of analytic superfields into
	irreducible superisospin components
	\cite{Eremeev:2026yqj}. Further development
	of this framework may help identify the
	superfield constraints needed to describe
	irreducible long massive multiplets.
	
	\item \textbf{Reduction to $4D,\mathcal N=1$
		superfields}
		
	Another important direction is the decomposition
	of the resulting $\mathcal N=2$ harmonic
	superfield formulation into $\mathcal N=1$
	superfields. Since the active Clifford algebra
	of a massive $4D,\mathcal N=2$ BPS multiplet
	coincides with that of a massive
	$\mathcal N=1$ multiplet of superspin
	$Y=s-\tfrac12$, this decomposition may provide
	a route to manifestly gauge-invariant off-shell
	formulations of massive $4D,\mathcal N=1$
	higher-spin supermultiplets.
	We are also working on this reduction and plan to
	present the corresponding results in a forthcoming
	publication.
	
\end{itemize}

\acknowledgments

The author is grateful to E.~A.~Ivanov for fruitful
discussions on harmonic superspace and higher-spin
theories, as well as for his support.
This work was partially supported by the Foundation
for the Advancement of Theoretical Physics and
Mathematics ``BASIS'' (grant No.~25-1-1-10-4).

\appendix

\section{Notations and conventions}\label{app: A not}

We follow the conventions of~\cite{18} unless stated otherwise, using the mostly-minus metric signature:
\begin{equation}
	\eta_{MN} = \mathrm{diag}(+,-,-,-,-,-),
	\qquad
	\eta_{\hat{a}\hat{b}} = \mathrm{diag}(+,-,-,-,-),
	\qquad
	\eta_{ab} = \mathrm{diag}(+,-,-,-).
\end{equation}
In the $4D$ reduction (Sections~\ref{sec: HSS}--\ref{sec: gen case} and Appendices~\ref{app: gauge var}--\ref{app: reduction}), the extra spatial coordinate $x^4$ is relabeled as $x^6$ (so $\partial_6 := \partial_4$, $\eta_{66} = \eta_{44} = -1$, and $\gamma_6 = -\gamma^6 = -\gamma^4$) to match the standard $4D, \mathcal{N}=2$ central-charge notation and distinguish it from the $5D$ central-charge coordinate $x^5$.

\subsection*{Indices, invariant tensors, and harmonics}

Spacetime, spinor, and $SU(2)_R$ indices are organized as follows:
\begin{equation}
	\begin{aligned}
		M &= (\hat{a}, 5), && \quad \text{$6D$ vector indices}, \\
		\hat{a} &= (a, 4) \equiv (a, 6), && \quad \text{$5D$ vector indices}, \\
		a &= 0,1,2,3, && \quad \text{$4D$ vector indices}, \\
		\hat{\alpha} &= 1,\ldots,4, && \quad \text{$4$-component spinor indices}, \\
		\hat{\alpha} &= (\alpha, \dot{\alpha}), && \quad \text{$4D$ Weyl decomposition}, \\
		\alpha &= 1,2, && \quad \text{undotted Weyl spinor indices}, \\
		\dot{\alpha} &= \dot{1},\dot{2}, && \quad \text{dotted Weyl spinor indices}, \\
		i, j &= 1,2, && \quad \text{$SU(2)_R$ indices}.
	\end{aligned}
\end{equation}
We use the shorthand $\hat{a}(n) := (\hat{a}_1\dots\hat{a}_n)$ (and analogously $a(n)$, $\alpha(n)$, $\dot{\alpha}(n)$) for totally symmetric sets of $n$ indices, with symmetrization normalized with weight one, $T_{(a_1\dots a_n)} = \frac{1}{n!}\sum_\pi T_{a_{\pi(1)}\dots a_{\pi(n)}}$. Angle brackets $T^{\langle a_1\dots a_n\rangle}$ denote the symmetric $4D$-traceless part ($\eta_{a_1a_2}T^{\langle a_1a_2\dots a_n\rangle} = 0$).

The antisymmetric spinor metrics $\varepsilon_{\alpha\beta}$, $\varepsilon_{\dot{\alpha}\dot{\beta}}$ and the $SU(2)_R$ invariant tensor $\epsilon_{ij}$ are normalized as
\begin{equation}
	\varepsilon_{12} = \varepsilon_{\dot{1}\dot{2}} = -\varepsilon^{12} = -\varepsilon^{\dot{1}\dot{2}} = 1,
	\qquad
	\epsilon_{12} = -\epsilon^{12} = 1,
\end{equation}
and satisfy
\begin{equation}
	\varepsilon_{\alpha\beta}\varepsilon^{\beta\gamma} = \delta_\alpha^\gamma,
	\qquad
	\varepsilon_{\dot{\alpha}\dot{\beta}}\varepsilon^{\dot{\beta}\dot{\gamma}} = \delta_{\dot{\alpha}}^{\dot{\gamma}},
	\qquad
	\epsilon_{ij}\epsilon^{jk} = \delta_i{}^k.
\end{equation}
Spinor and $SU(2)_R$ indices are raised and lowered in the following way:
\begin{equation}
	\begin{aligned}
		\psi^\alpha &= \varepsilon^{\alpha\beta}\psi_\beta, &
		\psi_\alpha &= \varepsilon_{\alpha\beta}\psi^\beta, &
		\bar{\chi}^{\dot{\alpha}} &= \varepsilon^{\dot{\alpha}\dot{\beta}}\bar{\chi}_{\dot{\beta}}, &
		\bar{\chi}_{\dot{\alpha}} &= \varepsilon_{\dot{\alpha}\dot{\beta}}\bar{\chi}^{\dot{\beta}}, 
		\quad
		v^i = \epsilon^{ij}v_j, &
		v_i = \epsilon_{ij}v^j.
	\end{aligned}
\end{equation}
For bilinear contractions of spinor coordinates and derivatives we write $\psi^2 := \psi^\alpha\psi_\alpha$ and $\bar{\psi}^2 := \bar{\psi}_{\dot{\alpha}}\bar{\psi}^{\dot{\alpha}}$. The $SU(2)/U(1)$ harmonics $u^\pm_i$ satisfy the completeness and reality relations
\begin{equation}
	u^{+i}u^-_i = 1,
	\qquad
	u^-_i u^+_j = u^+_{(i}u^-_{j)} - \frac{1}{2}\epsilon_{ij},
	\qquad
	\widetilde{u^{\pm i}} = u^\pm_i,
	\qquad
	\widetilde{u^\pm_i} = -u^{\pm i}.
\end{equation}

\subsection*{Gamma matrices in $4D$, $5D$, and $6D$}

\paragraph{$4D$ gamma and $\sigma$-matrices.}
We define the Pauli matrices and their duals as
\begin{equation}
	\sigma^a_{\alpha\dot{\alpha}} = (\mathbb{1}, \vec{\sigma}),
	\qquad
	(\tilde{\sigma}^a)^{\dot{\alpha}\alpha}
	:= \varepsilon^{\dot{\alpha}\dot{\beta}}\varepsilon^{\alpha\beta}\sigma^a_{\beta\dot{\beta}}
	= (\mathbb{1}, -\vec{\sigma}),
\end{equation}
where $\tilde{\sigma}^a$ is also commonly denoted $\bar{\sigma}^a$. Introducing the $4\times 4$ antisymmetric $\mathfrak{usp}(2,2)$ symplectic metrics
\begin{equation}
	\varepsilon_{\hat{\alpha}\hat{\beta}} =
	\begin{pmatrix}
		\varepsilon_{\alpha\beta} & 0 \\
		0 & -\varepsilon^{\dot{\alpha}\dot{\beta}}
	\end{pmatrix},
	\qquad
	\varepsilon^{\hat{\alpha}\hat{\beta}} =
	\begin{pmatrix}
		\varepsilon^{\alpha\beta} & 0 \\
		0 & -\varepsilon_{\dot{\alpha}\dot{\beta}}
	\end{pmatrix},
	\qquad
	\varepsilon_{\hat{\alpha}\hat{\rho}}\varepsilon^{\hat{\rho}\hat{\beta}} = \delta_{\hat{\alpha}}^{\hat{\beta}},
\end{equation}
the $4D$ gamma matrices in the Weyl basis read
\begin{equation}
	(\gamma^a)_{\hat{\alpha}}{}^{\hat{\beta}} =
	\begin{pmatrix}
		0 & \sigma^a_{\alpha\dot{\beta}} \\
		(\tilde{\sigma}^a)^{\dot{\alpha}\beta} & 0
	\end{pmatrix},
	\qquad
	\gamma^a_{\hat{\alpha}\hat{\beta}}
	:= \varepsilon_{\hat{\beta}\hat{\rho}}(\gamma^a)_{\hat{\alpha}}{}^{\hat{\rho}}
	=
	\begin{pmatrix}
		0 & -\varepsilon^{\dot{\beta}\dot{\rho}}\sigma^a_{\alpha\dot{\rho}} \\
		\varepsilon^{\dot{\alpha}\dot{\rho}}\sigma^a_{\beta\dot{\rho}} & 0
	\end{pmatrix},
\end{equation}
so that $\gamma^a_{\hat{\alpha}\hat{\beta}} = -\gamma^a_{\hat{\beta}\hat{\alpha}}$.

\paragraph{$5D$ gamma matrices.}
The fifth gamma matrix is defined as $\gamma^4 := \gamma^0\gamma^1\gamma^2\gamma^3$ (with $\gamma_4 = -\gamma^4$), which in the Weyl basis takes the explicit forms
\begin{equation}
	(\gamma^4)_{\hat{\alpha}}{}^{\hat{\beta}} =
	i\begin{pmatrix}
		\delta_\alpha^\beta & 0 \\
		0 & -\delta^{\dot{\alpha}}_{\dot{\beta}}
	\end{pmatrix},
	\qquad
	\gamma^4_{\hat{\alpha}\hat{\beta}}
	:= \varepsilon_{\hat{\beta}\hat{\rho}}(\gamma^4)_{\hat{\alpha}}{}^{\hat{\rho}}
	= -i\begin{pmatrix}
		\varepsilon_{\alpha\beta} & 0 \\
		0 & \varepsilon^{\dot{\alpha}\dot{\beta}}
	\end{pmatrix}.
\end{equation}
Together, $\gamma^{\hat{a}} = \{\gamma^a, \gamma^4\}$ satisfy the $5D$ Clifford algebra $\{\gamma^{\hat{a}}, \gamma^{\hat{b}}\} = 2\eta^{\hat{a}\hat{b}}\mathbb{1}_4$ and are both antisymmetric and $\varepsilon$-traceless:
\begin{equation}
	\gamma^{\hat{a}}_{\hat{\alpha}\hat{\beta}} = -\gamma^{\hat{a}}_{\hat{\beta}\hat{\alpha}},
	\qquad
	\varepsilon^{\hat{\alpha}\hat{\beta}}\gamma^{\hat{a}}_{\hat{\alpha}\hat{\beta}}
	= -(\gamma^{\hat{a}})_{\hat{\alpha}}{}^{\hat{\alpha}} = 0.
\end{equation}

\paragraph{$6D$ gamma matrices.}
The $6D$ chiral (generalized Pauli) matrices are assembled as
\begin{equation}
	\gamma^M_{\hat{\alpha}\hat{\beta}} = \big\{\gamma^{\hat{a}}_{\hat{\alpha}\hat{\beta}},\, \varepsilon_{\hat{\alpha}\hat{\beta}}\big\},
	\qquad
	(\tilde{\gamma}^M)^{\hat{\alpha}\hat{\beta}}
	:= \frac{1}{2}\varepsilon^{\hat{\alpha}\hat{\beta}\hat{\gamma}\hat{\delta}}\gamma^M_{\hat{\gamma}\hat{\delta}},
\end{equation}
with $\varepsilon^{12\dot{1}\dot{2}} = +1$. Explicitly, all $\gamma^M$ and $\tilde{\gamma}^M$ are antisymmetric, with
\begin{equation}
	(\tilde{\gamma}^a)^{\hat{\alpha}\hat{\beta}} =
	\begin{pmatrix}
		0 & -\varepsilon^{\alpha\rho}\sigma^a_{\rho\dot{\beta}} \\
		\varepsilon^{\beta\rho}\sigma^a_{\rho\dot{\alpha}} & 0
	\end{pmatrix},
	\qquad
	(\tilde{\gamma}^4)^{\hat{\alpha}\hat{\beta}} =
	-i\begin{pmatrix}
		\varepsilon^{\alpha\beta} & 0 \\
		0 & \varepsilon_{\dot{\alpha}\dot{\beta}}
	\end{pmatrix},
	\qquad
	(\tilde{\gamma}^5)^{\hat{\alpha}\hat{\beta}} = -\varepsilon^{\hat{\alpha}\hat{\beta}}.
\end{equation}
They obey the generalized Pauli algebra
\begin{equation}
	(\gamma^M)_{\hat{\alpha}\hat{\gamma}}(\tilde{\gamma}^N)^{\hat{\gamma}\hat{\beta}}
	+ (\gamma^N)_{\hat{\alpha}\hat{\gamma}}(\tilde{\gamma}^M)^{\hat{\gamma}\hat{\beta}}
	= 2\eta^{MN}\delta_{\hat{\alpha}}{}^{\hat{\beta}},
\end{equation}
so that the $8\times 8$ $6D$ Dirac matrices $\Gamma^M$ satisfy the Clifford algebra $\{\Gamma^M, \Gamma^N\} = 2\eta^{MN}\mathbb{1}_8$:
\begin{equation}
	\Gamma^M =
	\begin{pmatrix}
		0 & (\gamma^M)_{\hat{\alpha}\hat{\beta}} \\
		(\tilde{\gamma}^M)^{\hat{\alpha}\hat{\beta}} & 0
	\end{pmatrix}.
\end{equation}

\subsection*{Spinors and symplectic Majorana reality condition}

A four-component spinor of $\mathfrak{so}(1,4) \simeq \mathfrak{usp}(2,2)$ decomposes into a pair of $\mathfrak{sl}(2,\mathbb{C})$ Weyl spinors as
\begin{equation}
	\Psi_{\hat{\alpha}} =
	\begin{pmatrix}
		\psi_\alpha \\
		\bar{\chi}^{\dot{\alpha}}
	\end{pmatrix},
	\qquad
	\Psi^{\hat{\alpha}} := \varepsilon^{\hat{\alpha}\hat{\beta}}\Psi_{\hat{\beta}} =
	\begin{pmatrix}
		\psi^\alpha \\
		-\bar{\chi}_{\dot{\alpha}}
	\end{pmatrix},
\end{equation}
so that the $\mathfrak{usp}(2,2)$-invariant contraction reads $\Psi^{\hat{\alpha}}\Phi_{\hat{\alpha}} = \psi^\alpha\phi_\alpha - \bar{\chi}_{\dot{\alpha}}\bar{\eta}^{\dot{\alpha}}$ for $\Phi_{\hat{\alpha}} = (\phi_\alpha, \bar{\eta}^{\dot{\alpha}})^T$.

A minimal chiral spinor of $\mathfrak{so}(1,5) \simeq \mathfrak{su}^*(4)$ is an $SU(2)_R$ doublet $\Psi^i_{\hat{\alpha}} = (\psi^i_\alpha, \bar{\chi}^{\dot{\alpha}i})^T$ subject to the symplectic Majorana reality condition
\begin{equation}
	\overline{(\Psi^i_{\hat{\alpha}})} = \epsilon_{ij}\,(C\Psi^j)_{\hat{\alpha}},
	\qquad
	C =
	\begin{pmatrix}
		0 & \varepsilon_{\dot{\alpha}\dot{\beta}} \\
		-\varepsilon^{\alpha\beta} & 0
	\end{pmatrix},
\end{equation}
or in Weyl components:
\begin{equation}
	\overline{(\psi^i_\alpha)} = \epsilon_{ij}\,\varepsilon_{\dot{\alpha}\dot{\beta}}\,\bar{\chi}^{\dot{\beta}j} = \bar{\chi}_{\dot{\alpha}i},
	\qquad
	\overline{(\bar{\chi}^{\dot{\alpha}i})} = -\epsilon_{ij}\,\varepsilon^{\alpha\beta}\,\psi^j_\beta = -\psi^\alpha_i.
\end{equation}
Setting $\chi = \psi$ recovers the standard $4D$ conjugation $\bar{\psi}_{\dot{\alpha}i} = \overline{(\psi^i_\alpha)}$, and combining it with $\widetilde{u^\pm_i} = -u^{\pm i}$ reproduces the tilde-conjugation rules~\eqref{eq: tilde 4D} for $\theta^{\hat{\alpha}\pm} = \theta^{\hat{\alpha}i}u^\pm_i$ (as well as for the fermionic prepotentials $h^{++\hat{\alpha}+}$).

\subsection*{Vector--spinor dictionary and $\sigma$-matrix identities}

To pass between $4D$ vector and $SL(2,\mathbb{C})$ bispinor indices, we adopt the conventions
\begin{equation}\label{eq: vect and spinor}
	V^a = \frac{1}{2}V^{\alpha\dot{\alpha}}\sigma^a_{\alpha\dot{\alpha}},
	\qquad
	V^{\alpha\dot{\alpha}} = (\tilde{\sigma}_a)^{\dot{\alpha}\alpha} V^a,
	\qquad
	V_{\alpha\dot{\alpha}} = \sigma^a_{\alpha\dot{\alpha}} V_a,
	\qquad
	\partial_{\alpha\dot{\alpha}} = \frac{1}{2}\sigma^a_{\alpha\dot{\alpha}}\partial_a,
\end{equation}
with inverse derivative $\partial_a = (\tilde{\sigma}_a)^{\dot{\alpha}\alpha}\partial_{\alpha\dot{\alpha}}$. Consequently,
\begin{equation}
	V^a\partial_a = V^{\alpha\dot{\alpha}}\partial_{\alpha\dot{\alpha}},
	\qquad
	\Box_4 := \partial^a\partial_a = 2\,\partial^{\alpha\dot{\alpha}}\partial_{\alpha\dot{\alpha}},
\end{equation}
and for any two symmetric $4D$-traceless tensors of rank $n$,
\begin{equation}\label{eq: tensors contr to spin}
	S^{a(n)}T_{a(n)} = \frac{1}{2^n}\,S^{\alpha(n)\dot{\alpha}(n)}T_{\alpha(n)\dot{\alpha}(n)}
	\qquad
	\Big(\text{in particular, } S^a T_a = \frac{1}{2}\,S^{\alpha\dot{\alpha}}T_{\alpha\dot{\alpha}}\Big).
\end{equation}

The $\sigma$-matrices obey the multiplication rules
\begin{equation}\label{eq: def sigma}
	\begin{aligned}
		\sigma^a_{\alpha\dot{\alpha}}(\tilde{\sigma}^b)^{\dot{\alpha}\beta}
		&= \eta^{ab}\delta_\alpha^\beta - i(\sigma^{ab})_\alpha{}^\beta, &
		(\sigma^{ab})_\alpha{}^\beta
		&:= \frac{i}{2}\big(\sigma^a\tilde{\sigma}^b - \sigma^b\tilde{\sigma}^a\big)_\alpha{}^\beta, \\
		(\tilde{\sigma}^a)^{\dot{\alpha}\alpha}\sigma^b_{\alpha\dot{\beta}}
		&= \eta^{ab}\delta^{\dot{\alpha}}_{\dot{\beta}} - i(\tilde{\sigma}^{ab})^{\dot{\alpha}}{}_{\dot{\beta}}, &
		(\tilde{\sigma}^{ab})^{\dot{\alpha}}{}_{\dot{\beta}}
		&:= \frac{i}{2}\big(\tilde{\sigma}^a\sigma^b - \tilde{\sigma}^b\sigma^a\big)^{\dot{\alpha}}{}_{\dot{\beta}},
	\end{aligned}
\end{equation}
whose symmetric parts read $\sigma^{(a}_{\alpha\dot{\alpha}}(\tilde{\sigma}^{b)})^{\dot{\alpha}\beta} = \eta^{ab}\delta_\alpha^\beta$ and $(\tilde{\sigma}^{(a})^{\dot{\alpha}\alpha}\sigma^{b)}_{\alpha\dot{\beta}} = \eta^{ab}\delta^{\dot{\alpha}}_{\dot{\beta}}$ (implying $\mathrm{tr}(\sigma^a\tilde{\sigma}^b) = 2\eta^{ab}$), as well as the completeness relations
\begin{equation}\label{eq: sigma vector}
	\begin{aligned}
		\sigma^a_{\alpha\dot{\alpha}}(\tilde{\sigma}_a)^{\dot{\beta}\beta} &= 2\delta_\alpha^\beta\delta_{\dot{\alpha}}^{\dot{\beta}}, &
		\sigma^a_{\alpha\dot{\alpha}}\sigma_{a\,\beta\dot{\beta}} &= 2\varepsilon_{\alpha\beta}\varepsilon_{\dot{\alpha}\dot{\beta}}, \\
		(\tilde{\sigma}^a)^{\dot{\alpha}\alpha}(\tilde{\sigma}_a)^{\dot{\beta}\beta} &= 2\varepsilon^{\alpha\beta}\varepsilon^{\dot{\alpha}\dot{\beta}}, &
		(\sigma^a)^\alpha{}_{\dot{\alpha}}(\sigma_a)^\beta{}_{\dot{\beta}} &= -2\varepsilon^{\alpha\beta}\varepsilon_{\dot{\alpha}\dot{\beta}}.
	\end{aligned}
\end{equation}

\section{Gauge variations}\label{app: gauge var}

Let us consider the gauge variation of a typical bilinear term arising in the actions of this paper. Using $\delta_\lambda G^{++A} = \mathcal{D}^{++} \Lambda^A$ and the harmonic zero-curvature relation $[\mathcal{D}^{++}, \mathcal{D}^{--}] = \mathcal{D}^0$, we rewrite the variation as
\begin{equation}
	\begin{split}
	\delta_\lambda \int d^4x\, d^8\theta\, du\; G^{++A} G^{--}_A
	&=
	2 \int d^4x\, d^8\theta\, du\; G^{++A} \mathcal{D}^{--} \Lambda_A
\\&	=
	2 \int d\zeta^{(-4)}\; (\mathcal{D}^+)^4 \big\{ G^{++A} \mathcal{D}^{--} \Lambda_A \big\},
	\end{split}
\end{equation}
where $(\mathcal{D}^+)^4 := \frac{1}{16} (\mathcal{D}^+)^2 (\bar{\mathcal{D}}^+)^2$. Using $(\mathcal{D}^+)^2 G^{++A} = (\bar{\mathcal{D}}^+)^2 G^{++A} = \mathcal{D}^+_\alpha \bar{\mathcal{D}}^+_{\dot{\beta}} G^{++A} = 0$ (and similarly for $\Lambda^A$), we obtain
\begin{equation}
	(\bar{\mathcal{D}}^+)^2 (\mathcal{D}^+)^2 \big\{ G^{++A} \mathcal{D}^{--} \Lambda_A \big\}
	=
	2\,\mathcal{D}^{+\alpha} G^{++A}\, \mathcal{D}^+_\alpha (\bar{\mathcal{D}}^+)^2 \mathcal{D}^{--} \Lambda_A
	+ 2\,\bar{\mathcal{D}}^+_{\dot{\alpha}} G^{++A}\, \bar{\mathcal{D}}^{+\dot{\alpha}} (\mathcal{D}^+)^2 \mathcal{D}^{--} \Lambda_A.
\end{equation}
With the commutation relations following from~\eqref{eq: 4D D algebra},
\begin{subequations}
	\begin{align}
		[\mathcal{D}^{--}, (\bar{\mathcal{D}}^+)^2]
		&= 2(\bar{\mathcal{D}}^-_{\dot{\alpha}} \bar{\mathcal{D}}^{+\dot{\alpha}})
		+ \{\bar{\mathcal{D}}^+_{\dot{\alpha}}, \bar{\mathcal{D}}^{-\dot{\alpha}}\}
		= 2(\bar{\mathcal{D}}^- \bar{\mathcal{D}}^+) - 4i(\partial_5 + i\partial_6),
		\\
		[\mathcal{D}^{--}, (\mathcal{D}^+)^2]
		&= 2(\mathcal{D}^{-\alpha} \mathcal{D}^+_\alpha)
		+ \{\mathcal{D}^{+\alpha}, \mathcal{D}^-_\alpha\}
		= 2(\mathcal{D}^- \mathcal{D}^+) + 4i(\partial_5 - i\partial_6),
	\end{align}
\end{subequations}
the integrand separates into spacetime-derivative and central-charge contributions:
\begin{equation}\label{eq: app master var}
	\begin{split}
		(\mathcal{D}^+)^4 \big\{ G^{++A} \mathcal{D}^{--} \Lambda_A \big\}
		&=
		i\,\mathcal{D}^{+\alpha} G^{++A}\, \partial_{\alpha\dot{\alpha}} \bar{\mathcal{D}}^{+\dot{\alpha}} \Lambda_A
		- i\,\bar{\mathcal{D}}^+_{\dot{\alpha}} G^{++A}\, \partial^{\alpha\dot{\alpha}} \mathcal{D}^+_\alpha \Lambda_A
		\\
		&\quad
		+ \frac{i}{2}\,\mathcal{D}^{+\alpha} G^{++A}\, \mathcal{D}^+_\alpha (\partial_5 + i\partial_6) \Lambda_A
		- \frac{i}{2}\,\bar{\mathcal{D}}^+_{\dot{\alpha}} G^{++A}\, \bar{\mathcal{D}}^{+\dot{\alpha}} (\partial_5 - i\partial_6) \Lambda_A.
	\end{split}
\end{equation}
In particular, for the leading higher-spin and central-charge compensator bilinears of arbitrary integer spin $s \ge 2$, eq.~\eqref{eq: app master var} yields (for the highest spin-$s$ sector of the massive supermultiplet):
\begin{subequations}\label{eq: app general s vars}
	\begin{align}
		(\mathcal{D}^+)^4 \big\{ G^{++\alpha(s-1)\dot{\alpha}(s-1)} \mathcal{D}^{--} \Lambda_{\alpha(s-1)\dot{\alpha}(s-1)} \big\}
		&=
		16i\,\bar{h}^{++\alpha(s-2)\dot{\alpha}(s-1)+} \partial^\beta{}_{\dot{\alpha}} \lambda^+_{\alpha(s-2)\beta\dot{\alpha}(s-2)}
		\nonumber \\
		&\quad
		- 8i\,\frac{s}{s-1}\,\bar{h}^{++\alpha(s-2)\dot{\alpha}(s-1)+} (\partial_5 + i\partial_6)\bar{\lambda}^+_{\alpha(s-2)\dot{\alpha}(s-1)}
		+ \text{c.c.},
		\\
		(\mathcal{D}^+)^4 \big\{ G^{++5\alpha(s-2)\dot{\alpha}(s-2)} \mathcal{D}^{--} \Lambda^5_{\alpha(s-2)\dot{\alpha}(s-2)} \big\}
		&=
		-4i\,\bar{h}^{++\alpha(s-2)\dot{\alpha}(s-1)+} \partial^\beta{}_{\dot{\alpha}} \lambda^+_{\alpha(s-2)\beta\dot{\alpha}(s-2)}
		\nonumber \\
		&\quad
		- 2i\,\bar{h}^{++\alpha(s-2)\dot{\alpha}(s-1)+} (\partial_5 - i\partial_6)\bar{\lambda}^+_{\alpha(s-2)\dot{\alpha}(s-1)}
		+ \text{c.c.}
	\end{align}
\end{subequations}

\subsection{Spin-$3$ constraints, variations, and non-separability at $m \neq 0$}
\label{app: gauge var s3}

For $s = 3$, differentiating~\eqref{eq: 4D s=3 Gh} (equivalently, reducing~\eqref{constr}) gives the $4D$ spinor constraints:
\begin{equation}\label{eq: 4D s=3 constraints}
	\begin{cases}
		\mathcal{D}^+_\alpha G^{++(\beta_1\beta_2)(\dot{\beta}_1\dot{\beta}_2)}
		= -4i\,\delta_\alpha^{(\beta_1} \bar{G}^{++\beta_2)(\dot{\beta}_1\dot{\beta}_2)+},
		&
		\bar{\mathcal{D}}^+_{\dot{\alpha}} G^{++(\beta_1\beta_2)(\dot{\beta}_1\dot{\beta}_2)}
		= 4i\,\delta_{\dot{\alpha}}^{(\dot{\beta}_1} G^{++(\beta_1\beta_2)\dot{\beta}_2)+},
		\\[1ex]
		\mathcal{D}^+_\alpha G^{++5\beta\dot{\beta}}
		= 2i\,\varepsilon_{\alpha\gamma} G^{++(\beta\gamma)\dot{\beta}+} + \delta_\alpha^\beta \bar{G}^{++6\dot{\beta}+},
		&
		\bar{\mathcal{D}}^+_{\dot{\alpha}} G^{++5\beta\dot{\beta}}
		= 2i\,\varepsilon_{\dot{\alpha}\dot{\gamma}} \bar{G}^{++\beta(\dot{\beta}\dot{\gamma})+} + \delta_{\dot{\alpha}}^{\dot{\beta}} G^{++6\beta+},
		\\[1ex]
		\mathcal{D}^+_\alpha G^{++6\beta\dot{\beta}}
		= -\frac{5i}{2}\,\delta_\alpha^\beta \bar{G}^{++6\dot{\beta}+} + \varepsilon_{\alpha\gamma} G^{++(\beta\gamma)\dot{\beta}+},
		&
		\bar{\mathcal{D}}^+_{\dot{\alpha}} G^{++6\beta\dot{\beta}}
		= \frac{5i}{2}\,\delta_{\dot{\alpha}}^{\dot{\beta}} G^{++6\beta+} - \varepsilon_{\dot{\alpha}\dot{\gamma}} \bar{G}^{++\beta(\dot{\beta}\dot{\gamma})+},
		\\[1ex]
		\mathcal{D}^+_\alpha G^{++56} = 2i\,\varepsilon_{\alpha\beta} G^{++6\beta+},
		&
		\bar{\mathcal{D}}^+_{\dot{\alpha}} G^{++56} = 2i\,\varepsilon_{\dot{\alpha}\dot{\beta}} \bar{G}^{++6\dot{\beta}+},
		\\[1ex]
		\mathcal{D}^+_\alpha G^{++66} = 2\,\varepsilon_{\alpha\beta} G^{++6\beta+},
		&
		\bar{\mathcal{D}}^+_{\dot{\alpha}} G^{++66} = -2\,\varepsilon_{\dot{\alpha}\dot{\beta}} \bar{G}^{++6\dot{\beta}+},
	\end{cases}
\end{equation}
together with the analyticity of all spinor superfields. Substituting~\eqref{eq: 4D s=3 constraints} into the master variation formula of Appendix~\ref{app: gauge var} yields the five bosonic variations (retaining $\partial_5$ and $\partial_6$):
\begin{subequations}\label{eq: app spin3 vars}
	\begin{equation}
		\begin{split}
			(\mathcal{D}^+)^4 \big\{ G^{++(\alpha_1\alpha_2)(\dot{\alpha}_1\dot{\alpha}_2)} \mathcal{D}^{--} \Lambda_{(\alpha_1\alpha_2)(\dot{\alpha}_1\dot{\alpha}_2)} \big\}
			&= 16i\,\bar{h}^{++\alpha(\dot{\alpha}\dot{\beta})+} \partial^\beta{}_{\dot{\alpha}} \lambda^+_{(\alpha\beta)\dot{\beta}}
			\\
			&\quad - 12i\,\bar{h}^{++\alpha(\dot{\alpha}\dot{\beta})+} (\partial_5 + i\partial_6)\bar{\lambda}^+_{\alpha(\dot{\alpha}\dot{\beta})} + \text{c.c.},
		\end{split}
	\end{equation}
	\begin{equation}
		\begin{split}
			(\mathcal{D}^+)^4 \big\{ G^{++5\alpha\dot{\alpha}} \mathcal{D}^{--} \Lambda^5_{\alpha\dot{\alpha}} \big\}
			&= -4i\,\bar{h}^{++\alpha(\dot{\alpha}\dot{\beta})+} \partial^\beta{}_{\dot{\alpha}} \lambda^+_{(\alpha\beta)\dot{\beta}}
			+ i\,\bar{h}^{++6\dot{\alpha}+} \partial^\alpha{}_{\dot{\alpha}} \lambda^{6+}_\alpha
			\\
			&\quad - 2\Big( \bar{h}^{++\alpha(\dot{\alpha}\dot{\beta})+} \partial_{\alpha\dot{\alpha}} \bar{\lambda}^{6+}_{\dot{\beta}}
			+ \bar{h}^{++6\dot{\beta}+} \partial^{\alpha\dot{\alpha}} \bar{\lambda}^+_{\alpha(\dot{\alpha}\dot{\beta})} \Big)
			\\
			&\quad - 2i\,\bar{h}^{++\alpha(\dot{\alpha}\dot{\beta})+} (\partial_5 - i\partial_6)\bar{\lambda}^+_{\alpha(\dot{\alpha}\dot{\beta})}
			+ i\,\bar{h}^{++6\dot{\alpha}+} (\partial_5 + i\partial_6)\bar{\lambda}^{6+}_{\dot{\alpha}} + \text{c.c.},
		\end{split}
	\end{equation}
	\begin{equation}
		\begin{split}
			(\mathcal{D}^+)^4 \big\{ G^{++6\alpha\dot{\alpha}} \mathcal{D}^{--} \Lambda^6_{\alpha\dot{\alpha}} \big\}
			&= -i\,\bar{h}^{++\alpha(\dot{\alpha}\dot{\beta})+} \partial^\beta{}_{\dot{\alpha}} \lambda^+_{(\alpha\beta)\dot{\beta}}
			+ \frac{25i}{4}\,\bar{h}^{++6\dot{\alpha}+} \partial^\alpha{}_{\dot{\alpha}} \lambda^{6+}_\alpha
			\\
			&\quad - \frac{5}{2}\Big( \bar{h}^{++\alpha(\dot{\alpha}\dot{\beta})+} \partial_{\alpha\dot{\alpha}} \bar{\lambda}^{6+}_{\dot{\beta}}
			+ \bar{h}^{++6\dot{\beta}+} \partial^{\alpha\dot{\alpha}} \bar{\lambda}^+_{\alpha(\dot{\alpha}\dot{\beta})} \Big)
			\\
			&\quad + \frac{i}{2}\,\bar{h}^{++\alpha(\dot{\alpha}\dot{\beta})+} (\partial_5 - i\partial_6)\bar{\lambda}^+_{\alpha(\dot{\alpha}\dot{\beta})}
			- \frac{25i}{4}\,\bar{h}^{++6\dot{\alpha}+} (\partial_5 + i\partial_6)\bar{\lambda}^{6+}_{\dot{\alpha}} + \text{c.c.},
		\end{split}
	\end{equation}
	\begin{equation}
		\begin{split}
			(\mathcal{D}^+)^4 \big\{ G^{++56} \mathcal{D}^{--} \Lambda^{56} \big\}
			&= -4i\,\bar{h}^{++6\dot{\alpha}+} \partial^\alpha{}_{\dot{\alpha}} \lambda^{6+}_\alpha
			- 2i\,\bar{h}^{++6\dot{\alpha}+} (\partial_5 - i\partial_6)\bar{\lambda}^{6+}_{\dot{\alpha}} + \text{c.c.},
		\end{split}
	\end{equation}
	\begin{equation}
		\begin{split}
			(\mathcal{D}^+)^4 \big\{ G^{++66} \mathcal{D}^{--} \Lambda^{66} \big\}
			&= -4i\,\bar{h}^{++6\dot{\alpha}+} \partial^\alpha{}_{\dot{\alpha}} \lambda^{6+}_\alpha
			+ 2i\,\bar{h}^{++6\dot{\alpha}+} (\partial_5 - i\partial_6)\bar{\lambda}^{6+}_{\dot{\alpha}} + \text{c.c.}
		\end{split}
	\end{equation}
\end{subequations}
At $\partial_5 = 0$, every structure cancels in the $5D$ spin-$3$ combination $\frac{1}{4}A_1 + \frac{5}{4}A_2 - A_3 - \frac{5}{2}A_4 + \frac{5}{4}A_5$ (denoting the five right-hand sides by $A_1, \dots, A_5$).

For the massive five-parameter ansatz $S_{\text{ansatz}}^{(m)}$ with coefficients $(c_1/4, c_2, c_3,c_4, c_5)$ as in~\eqref{eq: S4D spin3 massive} (and $\partial_6\tilde{\Lambda}_A = +im\tilde{\Lambda}_A$, $\partial_6\Lambda_A = -im\Lambda_A$ at $\partial_5 = 0$), the $\partial_{\alpha\dot{\alpha}}$-terms impose the three massless constraints
\begin{equation}\label{eq: app s3 c-conds-d}
	-4c_1 + 4c_2 + c_3 = 0,
	\qquad
	2c_2 + \frac{5}{2}c_3 = 0,
	\qquad
	-c_2 - \frac{25}{4}c_3 + 4c_4 + 4c_5 = 0,
\end{equation}
while the surviving $\partial_6$-variation reads
\begin{equation}\label{eq: app s3 c-var-d6}
	\begin{split}
		\delta_{\partial_6} S_{\text{ansatz}}^{(m)}
		&= 2im\left(3c_1 - 2c_2 + \frac{1}{2}c_3\right)
		\int d\zeta^{(-4)}
		\left(
		\bar{\mathcall{h}}_{(+)}^{++\alpha(\dot{\alpha}\dot{\beta})+} \bar{\callambda}_{(-)\alpha(\dot{\alpha}\dot{\beta})}^+
		- \bar{\mathcall{h}}_{(-)}^{++\alpha(\dot{\alpha}\dot{\beta})+} \bar{\callambda}_{(+)\alpha(\dot{\alpha}\dot{\beta})}^+
		\right)
		\\
		&\quad + 2im\left(-c_2 + \frac{25}{4}c_3 - 2c_4 + 2c_5\right)
		\int d\zeta^{(-4)}
		\left(
		\bar{\mathcall{h}}_{(+)}^{++6\dot{\alpha}+} \bar{\callambda}_{(-)\dot{\alpha}}^{6+}
		- \bar{\mathcall{h}}_{(-)}^{++6\dot{\alpha}+} \bar{\callambda}_{(+)\dot{\alpha}}^{6+}
		\right) + \text{c.c.},
	\end{split}
\end{equation}
adding two conditions:
\begin{equation}\label{eq: app s3 c-conds-d6}
	3c_1 - 2c_2 + \frac{1}{2}c_3 = 0,
	\qquad
	-c_2 + \frac{25}{4}c_3 - 2c_4 + 2c_5 = 0.
\end{equation}
Together, \eqref{eq: app s3 c-conds-d} and~\eqref{eq: app s3 c-conds-d6} uniquely fix 
$$(c_1, c_2, c_3, c_4, c_5) = c_1(1, \frac{5}{4}, -1, -\frac{5}{2}, \frac{5}{4}),
$$ recovering~\eqref{eq: S4D spin3 massive}. In particular, the two $\mathbf{3}\text{--}\mathbf{3}$ equations already lock $c_1 : c_2 : c_3 = 1 : \frac{5}{4} : -1$, and in the split $S_{4D}^{(m)} = I_{3\oplus 2}^{(m)} + \frac{5}{4} I_1^{(m)}$ the $\partial_6$-variations $-10im$ and $+8im$ cancel only in the combination $-10im + \frac{5}{4}(8im) = 0$.

\section{Reduction of $5D$ tensors to $4D$}\label{app: reduction}

The reduction of the general-spin action requires a systematic decomposition of five-dimensional symmetric traceless tensors into irreducible four-dimensional components. Under the restriction $SO(1,4)\to SO(1,3)$, a rank-$r$ symmetric traceless tensor decomposes into a collection of four-dimensional symmetric traceless tensors of ranks $r,r-1,\ldots,0$. The five-dimensional tracelessness condition relates the corresponding components and determines their relative contributions. In this appendix, we derive the generating-polynomial decomposition and the associated contraction formula used in Section~\ref{sec: gen case} to obtain the reduced quadratic action for arbitrary spin.

\subsection{Generating polynomial}\label{app: gen pol}

We introduce an auxiliary $5D$ vector $\xi_{\hat{a}} = (\xi_a, \zeta)$ (so that $\xi^{\hat{a}} = (\xi^a, -\zeta)$ in the mostly-minus conventions of Appendix~\ref{app: A not}, with $\eta_{ab} = \mathrm{diag}(+,-,-,-)$ and $\eta_{66} = -1$) and define the generating polynomial for a rank-$r$ symmetric traceless $5D$ tensor $T^{\hat{a}_1\dots\hat{a}_r}$:
\begin{equation}\label{eq: in gen pol}
	T^{(r)}(\xi, \zeta)
	:= T^{\hat{a}_1\dots\hat{a}_r}\,\xi_{\hat{a}_1}\cdots\xi_{\hat{a}_r}
	= \sum_{q=0}^{r} \binom{r}{q}\,\zeta^q\,T_{(q)}(\xi),
\end{equation}
where $T_{(q)}$ is the symmetric rank-$(r-q)$ four-dimensional tensor obtained by setting $q$ indices equal to~$6$,
\begin{equation}
	T_{(q)}(\xi) := T^{a_1\dots a_{r-q}\,6(q)}\,\xi_{a_1}\cdots\xi_{a_{r-q}}.
\end{equation}
Writing $\partial_{\xi^a} := \frac{\partial}{\partial\xi^a} = \eta_{ab}\frac{\partial}{\partial\xi_b}$ (so that $\partial_{\xi^a}\xi_b = \eta_{ab}$), $\Box_\xi := \eta^{ab}\partial_{\xi^a}\partial_{\xi^b} = \eta_{ab}\frac{\partial}{\partial\xi_a}\frac{\partial}{\partial\xi_b}$, and $\xi^2 := \eta^{ab}\xi_a\xi_b$, the $5D$ tracelessness condition $\eta_{\hat{a}_1\hat{a}_2} T^{\hat{a}_1\hat{a}_2\dots\hat{a}_r} = 0$ takes the form
\begin{equation}\label{eq: traceless 5D}
	\big(\Box_\xi - \partial_\zeta^2\big)\,T^{(r)}(\xi, \zeta) = 0.
\end{equation}

\smallskip

We next decompose each symmetric $4D$ tensor of rank $k$ into $4D$-traceless parts:
\begin{equation}
	S^{(k)}(\xi) = S^{a_1\dots a_k}\,\xi_{a_1}\cdots\xi_{a_k}
	= \sum_{p=0}^{\lfloor k/2 \rfloor} \alpha_{k,p}\,(\xi^2)^p\,\check{S}_{(2p)}(\xi),
\end{equation}
where $\check{S}_{(2p)}(\xi)$ corresponds to the symmetric $4D$-traceless tensor $\check{S}^{\langle a_1\dots a_{k-2p}\rangle}$ defined by
\begin{equation}
	\big[(\Box_\xi)^p S^{(k)}(\xi)\big]_{\text{traceless}}
	:= \frac{k!}{(k-2p)!}\,\check{S}_{(2p)}(\xi).
\end{equation}
For any homogeneous harmonic polynomial $f_n(\xi)$ of degree $n$ ($\Box_\xi f_n = 0$), a direct differentiation in $d=4$ yields $\Box_\xi\big[(\xi^2)^m f_n\big] = 4m(n + m + 1)(\xi^2)^{m-1} f_n$, and iterating $p$ times gives
\begin{equation}\label{eq: app box p}
	(\Box_\xi)^p\big[(\xi^2)^p f_n(\xi)\big]
	= \left(\prod_{m=1}^{p} 4m(n + m + 1)\right) f_n(\xi)
	= 4^p\,p!\,\frac{(n + p + 1)!}{(n + 1)!}\,f_n(\xi).
\end{equation}
When $(\Box_\xi)^p$ acts on $S^{(k)}(\xi)$ and the $4D$-traceless part is extracted, terms with $p' < p$ vanish by harmonicity ($\Box_\xi\check{S}_{(2p')} = 0$) and terms with $p' > p$ retain positive powers of $\xi^2$ and are pure trace. Applying~\eqref{eq: app box p} to the $p' = p$ term (with $n = k - 2p$),
\begin{equation}
	(\Box_\xi)^p\big[\alpha_{k,p}\,(\xi^2)^p\,\check{S}_{(2p)}(\xi)\big]
	= \alpha_{k,p}\,4^p\,p!\,\frac{(k - p + 1)!}{(k - 2p + 1)!}\,\check{S}_{(2p)}(\xi),
\end{equation}
so we determine the coefficients $\alpha_{k,p}$:
\begin{equation}\label{eq: app alpha kp}
	\boxed{
		\alpha_{k,p} = \frac{1}{4^p}\,\frac{k-2p+1}{k-p+1}\binom{k}{p}.
	}
\end{equation}

Applying this decomposition to each $T_{(q)}(\xi)$ in~\eqref{eq: in gen pol} yields the expansion
\begin{equation}\label{eq: app T exp}
	T^{(r)}(\xi, \zeta)
	= \sum_{q=0}^{r} \binom{r}{q}
	\sum_{p=0}^{\lfloor (r-q)/2 \rfloor}
	\alpha_{r-q,p}\,\zeta^q\,(\xi^2)^p\,\check{T}_{(q,2p)}(\xi),
\end{equation}
where $\check{T}_{(q,2p)}(\xi)$ encodes the symmetric $4D$-traceless part of the $p$-th $4D$ trace of $T^{a(r-q)\,6(q)}$ (of rank $r - q - 2p$). Imposing the $5D$ tracelessness condition~\eqref{eq: traceless 5D} and equating the coefficients of $\zeta^q(\xi^2)^{p-1}$ relates all components with the same value of $q + 2p$:
\begin{equation}
	\alpha_{r-q,p}\,\binom{r}{q}\,4p(r-q-p+1)\,\check{T}_{(q,2p)}
	= \alpha_{r-q-2,p-1}\,\binom{r}{q+2}\,(q+2)(q+1)\,\check{T}_{(q+2,2p-2)}.
\end{equation}
Substituting~\eqref{eq: app alpha kp}, both numerical prefactors cancel each other, leaving the simple recursion
\begin{equation}\label{eq: app T red}
	\boxed{
		\check{T}_{(q,2p)} = \check{T}_{(q+2,2p-2)}.
	}
\end{equation}
We choose as independent components the $r+1$ symmetric $4D$-traceless tensors
\begin{equation}
	\check{T}_{(0,0)},\quad \check{T}_{(1,0)},\quad \check{T}_{(2,0)},\quad \dots,\quad \check{T}_{(r,0)},
\end{equation}
corresponding in components to $\check{T}^{a(r)},\, \check{T}^{a(r-1)6},\, \check{T}^{a(r-2)66},\, \dots,\, \check{T}^{6(r)}$ (with all $6$-indices upstairs).

\medskip

The above set of independent components is complete.
This can be explicitly verified by comparing the dimensions
of the corresponding tensor representations.
A symmetric traceless rank-$r$ tensor in five dimensions
has
\begin{equation*}
	\dim \mathrm{STT}_r(5)
	=
	\binom{r+4}{4}-\binom{r+2}{4}
	=
	\frac{(r+1)(r+2)(2r+3)}{6}
\end{equation*}
independent components. On the other hand, a symmetric
traceless rank-$n$ tensor in four dimensions transforms
in the $(n/2,n/2)$ representation of $SL(2,\mathbb{C})$
and has dimension $(n+1)^2$. Therefore, the total number
of components in the proposed decomposition is
\begin{equation*}
	\sum_{q=0}^{r}
	\dim \mathrm{STT}_{r-q}(4)
	=
	\sum_{q=0}^{r}(r-q+1)^2
	=
	\frac{(r+1)(r+2)(2r+3)}{6},
\end{equation*}
which precisely reproduces the dimension of the original
five-dimensional irreducible tensor representation.

\medskip

Iterating~\eqref{eq: app T red} gives $\check{T}_{(q',2p)} = \check{T}_{(q'+2p,0)}$. Substituting this into~\eqref{eq: app T exp} and setting $q := q' + 2p$ (the original bounds $q' \ge 0$, $p \ge 0$, and $q' + 2p \le r$ translate directly into $0 \le q \le r$ and $0 \le p \le \lfloor q/2 \rfloor$), we obtain the generating polynomial purely in terms of the independent $4D$-traceless tensors:
\begin{equation}\label{eq: app T indep}
	\boxed{
		T^{(r)}(\xi, \zeta)
		= \sum_{q=0}^{r} P_q^r(\zeta, \xi^2)\,\check{T}_{(q,0)}(\xi),
	}
\end{equation}
where the homogeneous degree-$q$ polynomials $P_q^r(\zeta, \xi^2)$ are defined by
\begin{equation}\label{eq: app Pqr}
	\begin{split}
		P_q^r(\zeta, \xi^2)
		&:= \sum_{p=0}^{\lfloor q/2 \rfloor} \binom{r}{q-2p}\,\alpha_{r-q+2p,\,p} \,\zeta^{q-2p}(\xi^2)^p
		\\
		&= \frac{r-q+1}{r+1}
		\sum_{p=0}^{\lfloor q/2 \rfloor}
		\binom{r+1}{q-p}\binom{q-p}{p}\,\zeta^{q-2p}\!\left(\frac{\xi^2}{4}\right)^p.
	\end{split}
\end{equation}

Each term $P_q^r(\zeta,\xi^2)\,\check{T}_{(q,0)}(\xi)$ in the expansion~\eqref{eq: app T indep} is individually $5D$-traceless,\footnote{Equivalently, one can express the solution of the $5D$ harmonicity condition  $P_q^r$ in closed form via symmetric Gegenbauer polynomials. We will not present the corresponding formulas here. }
$$(\Box_\xi - \partial_\zeta^2)\big[P_q^r(\zeta,\xi^2)\,\check{T}_{(q,0)}(\xi)\big] = 0.
$$
 For instance, at $r = 2$ eq.~\eqref{eq: app T indep} gives
\begin{equation}
	T^{(2)}(\xi, \zeta)
	= \check{T}_{(0,0)}(\xi) + 2\zeta\,\check{T}_{(1,0)}(\xi)
	+ \left(\zeta^2 + \frac{1}{4}\xi^2\right)\check{T}_{(2,0)},
\end{equation}
matching~\eqref{eq: spin3 vec trace} and the bosonic part of~\eqref{eq: H3 4D spinor} (since $\Box_4 = 2\partial^{\alpha\dot{\alpha}}\partial_{\alpha\dot{\alpha}}$). 
For $r=3$, the decomposition takes the form
\begin{equation}
	\begin{split}
		T^{(3)}(\xi,\zeta)
		={}&\check{T}_{(0,0)}(\xi)
		+3\zeta\,\check{T}_{(1,0)}(\xi)
	+\left(3\zeta^2+\frac{1}{2}\xi^2\right)
		\check{T}_{(2,0)}(\xi)
	+\left(\zeta^3+\frac{3}{4}\zeta\xi^2\right)
		\check{T}_{(3,0)}(\xi).
	\end{split}
\end{equation}
In the general case, the first terms in the expansion are given by
\begin{equation}
	T^{(r)} (\xi, \zeta) =  \check{T}_{(0,0)} (\xi)
	+
	r\zeta \, \check{T}_{(1,0)} (\xi)
	+
	\left[  \binom{r}{2}\zeta^2 + \frac{r-1}{4}\,\xi^2 \right]  \check{T}_{(2,0)} (\xi)
	+
	\dots
\end{equation}

\subsection{Tensor contraction}\label{app: ten contr}

The full $5D$ contraction of two symmetric traceless rank-$r$ tensors is expressed through their generating polynomials~\eqref{eq: in gen pol} as
\begin{equation}
	S^{\hat{a}_1\dots\hat{a}_r} T_{\hat{a}_1\dots\hat{a}_r}
	= \frac{1}{r!}\,S^{(r)}\!\left(\frac{\partial}{\partial\xi^{\hat{a}}}\right) T^{(r)}(\xi_{\hat{a}})
	= \frac{1}{r!}\,S^{(r)}(\partial_\xi, -\partial_\zeta)\,T^{(r)}(\xi, \zeta).
\end{equation}
Substituting the expansion~\eqref{eq: app T indep} into $S$ (with $\xi^2 \to \Box_\xi$ under $\xi_a \to \partial_{\xi^a}$) gives
\begin{equation}
	S^{\hat{a}_1\dots\hat{a}_r} T_{\hat{a}_1\dots\hat{a}_r}
	= \frac{1}{r!} \sum_{q=0}^{r} \check{S}_{(q,0)}(\partial_\xi)\,P_q^r(-\partial_\zeta, \Box_\xi)\,T^{(r)}(\xi, \zeta).
\end{equation}
Because $T^{(r)}$ is $5D$-traceless, eq.~\eqref{eq: traceless 5D} lets us replace $\Box_\xi$ directly by $\partial_\zeta^2$ inside $P_q^r(-\partial_\zeta, \Box_\xi)$. Every monomial $\zeta^{q-2p}(\xi^2)^p$ in expansion~\eqref{eq: app Pqr} then collapses to $(-\partial_\zeta)^{q-2p}(\partial_\zeta^2)^p = (-1)^q\partial_\zeta^q$, so
\begin{equation}
	P_q^r(-\partial_\zeta, \Box_\xi)\,T^{(r)}(\xi, \zeta)
	= (-1)^q\,P_q^r(1,1)\,\partial_\zeta^q\,T^{(r)}(\xi, \zeta).
\end{equation}
Acting on $T^{(r)}(\xi, \zeta) = \sum_{q'=0}^{r}\binom{r}{q'}\zeta^{q'} T_{(q')}(\xi)$, terms with $q' < q$ are killed by $\partial_\zeta^q$, while terms with $q' > q$ have degree $r - q' < r - q$ in $\xi$ and are killed by $\check{S}_{(q,0)}(\partial_\xi)$. In the surviving $q' = q$ term, all $4D$-trace pieces $(\xi^2)^p$ inside $T_{(q)}(\xi)$ drop out by the $4D$-tracelessness of $\check{S}_{(q,0)}$. Using $\binom{r}{q}q! = \frac{r!}{(r-q)!}$ and $\check{S}_{(q,0)}(\partial_\xi)\check{T}_{(q,0)}(\xi) = (r-q)!\,\check{S}_{(q,0)}^{a_1\dots a_{r-q}}(\check{T}_{(q,0)})_{a_1\dots a_{r-q}}$, we obtain
\begin{equation}\label{eq: app contraction}
	S^{\hat{a}_1\dots\hat{a}_r} T_{\hat{a}_1\dots\hat{a}_r}
	= \sum_{q=0}^{r} (-1)^q\,C_q^r\,\check{S}_{(q,0)}^{a_1\dots a_{r-q}}\,(\check{T}_{(q,0)})_{a_1\dots a_{r-q}},
	\qquad
	\boxed{ C_q^r = P_q^r(1,1) ,}
\end{equation}
where only the $4D$ indices are lowered while the $q$ indices equal to $6$ remain upstairs.

\medskip

To evaluate $C_q^r = P_q^r(1,1)$ in closed form, we apply the binomial theorem twice to the generating polynomial $\big(1 + \zeta x + \frac{\xi^2}{4}x^2\big)^{r+1}$:
\begin{equation}
	\begin{split}
		\left(1 + \zeta x + \frac{\xi^2}{4}x^2\right)^{r+1}
		&= \sum_{m=0}^{r+1} \binom{r+1}{m} x^m\!\left(\zeta + \frac{\xi^2}{4}x\right)^m
		\\
		&= \sum_{m=0}^{r+1}\sum_{p=0}^{m} \binom{r+1}{m}\binom{m}{p}\,\zeta^{m-p}\!\left(\frac{\xi^2}{4}\right)^p x^{m+p}.
	\end{split}
\end{equation}
For $0 \le q \le r$, extracting the coefficient $[x^q]$ of $x^q$ fixes $m = q - p$, while the conditions $p \ge 0$ and $p \le m$ restrict the sum to $0 \le p \le \lfloor q/2 \rfloor$ (with $m \le q \le r < r+1$ satisfied automatically). Comparing with~\eqref{eq: app Pqr} yields
\begin{equation}
	P_q^r(\zeta, \xi^2)
	= \frac{r-q+1}{r+1}\,[x^q]\!\left(1 + \zeta x + \frac{\xi^2}{4}x^2\right)^{r+1}.
\end{equation}
Setting $\zeta = \xi^2 = 1$, the quadratic becomes a complete square, $1 + x + \frac{x^2}{4} = \big(1 + \frac{x}{2}\big)^2$, which gives the closed-form expression valid for all $q = 0, 1, \dots, r$:
\begin{equation}\label{eq: app Cqr}
	\boxed{
		\begin{split}
			C_q^r
			= P_q^r(1,1)
			&= \frac{r-q+1}{r+1}\,[x^q]\!\left(1 + \frac{x}{2}\right)^{2r+2}
			\\
			&= \frac{1}{2^q}\,\frac{r-q+1}{r+1}\binom{2r+2}{q}
			= \frac{1}{2^q}\left[\binom{2r+1}{q} - \binom{2r+1}{q-1}\right].
		\end{split}
	}
\end{equation}

\subsection{Alternative derivation via $5D$ null vectors and Chebyshev polynomials}
\label{app: Cqr chebyshev}

As a quick independent check of~\eqref{eq: app Cqr}, we evaluate the contraction identity~\eqref{eq: app contraction} on two symmetric traceless $5D$ test tensors built from $5D$ null vectors:
\begin{equation*}
	S^{\hat{a}_1\dots\hat{a}_r} = L^{\hat{a}_1}\cdots L^{\hat{a}_r},
	\qquad
	T^{\hat{a}_1\dots\hat{a}_r} = K^{\hat{a}_1}\cdots K^{\hat{a}_r}.
\end{equation*}
Here $L^{\hat{a}} = (\ell^a, 1)$ and $K^{\hat{a}} = (k^a, 1)$ are constructed from $4D$ unit vectors $\ell^a, k^a$ satisfying $\ell^2 = k^2 = 1$ (since $\eta_{66} = -1$, we have $L^{\hat{a}}L_{\hat{a}} = K^{\hat{a}}K_{\hat{a}} = 0$, so $S$ and $T$ are automatically $5D$-traceless), and $v \cdot w := v^a w_a$ denotes the $4D$ contraction.

\begin{enumerate}
	\item \textbf{Left-hand side:} The $5D$ contraction gives $S^{\hat{a}_1\dots\hat{a}_r} T_{\hat{a}_1\dots\hat{a}_r} = (L^{\hat{a}} K_{\hat{a}})^r = (t - 1)^r$, where $t := \ell \cdot k$.
	\item \textbf{Right-hand side:} Contracting $T^{\hat{a}(r)}$ with the auxiliary vector $\xi_{\hat{a}} = (\xi_a, \zeta)$ in~\eqref{eq: in gen pol} yields $T_{(q)}(\xi) = (k \cdot \xi)^n$ for the sector with $q$ indices equal to $6$ and $n := r - q$ four-dimensional indices (and similarly $S_{(q)}(\xi) = (\ell \cdot \xi)^n$). Its $4D$-traceless part $\check{T}_{(q,0)}(\xi)$ is a homogeneous harmonic polynomial of degree $n$ in $\xi$, obtained by adding trace corrections proportional to powers of $\xi^2$ to $(k \cdot \xi)^n$. Factoring out $(\xi^2)^{n/2}$ leaves a function of the dimensionless projection $k \cdot \xi / \sqrt{\xi^2}$ (analogous to $\cos\theta$ for a unit vector $k$). In $d = 4$, the unique harmonic polynomial of degree $n$ with unit leading term $(k \cdot \xi)^n$ (for $k^2 = 1$) is given by the \textit{Chebyshev polynomial} of the second kind\footnote{Chebyshev polynomials of the second kind are a special case of Gegenbauer polynomials, $U_n(x) = C_n^{(1)}(x)$ (corresponding to $\lambda = \frac{d}{2} - 1 = 1$ in $d=4$); in arbitrary dimension $d$, the same construction generalizes directly with~$C_n^{(d/2-1)}$.} (see, e.g., \cite{Vilenkin:1968}):
	\begin{equation}
		\check{T}_{(q,0)}(\xi) = \frac{(\xi^2)^{n/2}}{2^n}\,U_n\!\left(\frac{k \cdot \xi}{\sqrt{\xi^2}}\right),
		\qquad
		U_n\!\left(\frac{z + z^{-1}}{2}\right) = \frac{z^{n+1} - z^{-(n+1)}}{z - z^{-1}}.
	\end{equation}
	Because $U_n$ has the parity of $n$, all square roots cancel and $\check{T}_{(q,0)}(\xi)$ is polynomial in $k\cdot\xi$ and $\xi^2$. Since $\Box_\xi \check{T}_{(q,0)} = 0$, all trace terms inside $\check{S}_{(q,0)}(\partial_\xi)$ drop out upon contraction, leaving
	\begin{equation*}
		\check{S}_{(q,0)}^{a(n)}\,(\check{T}_{(q,0)})_{a(n)}
		= \frac{1}{n!}\,\check{S}_{(q,0)}(\partial_\xi)\,\check{T}_{(q,0)}(\xi)
		= \frac{1}{n!}\,(\ell \cdot \partial_\xi)^n \check{T}_{(q,0)}(\xi)
		= \check{T}_{(q,0)}(\ell)
		= 2^{-n}\,U_n(t),
	\end{equation*}
	where we used $\ell^2 = 1$ in the last step.
\end{enumerate}

Equating both sides yields the polynomial identity
\begin{equation*}
	(t - 1)^r = \sum_{q=0}^{r} (-1)^q\,\frac{C_q^r}{2^{r-q}}\,U_{r-q}(t),
\end{equation*}
which holds for all $t$ (for real future-directed timelike unit vectors $\ell, k$, the variable $t = \ell \cdot k$ spans $[1, \infty)$). Substituting $t = \frac{1}{2}(z + z^{-1})$ (with $z > 0$ for $t \ge 1$), so that $t - 1 = \frac{(z-1)^2}{2z}$, and multiplying both sides by $z - z^{-1} = z^{-1}(z+1)(z-1)$, we obtain
\begin{equation*}
	\frac{1}{2^r}\,z^{-r-1}(z+1)(z-1)^{2r+1}
	= \sum_{q=0}^{r} (-1)^q\,\frac{C_q^r}{2^{r-q}}\,\big(z^{r-q+1} - z^{-(r-q+1)}\big).
\end{equation*}
Since $r - q + 1 \ge 1$ for all $0 \le q \le r$, the positive and negative powers of $z$ on the right-hand side do not overlap (and both sides are odd under $z \leftrightarrow z^{-1}$). Expanding
\begin{equation*}
	(z+1)(z-1)^{2r+1}
	= \sum_{j=0}^{2r+1} (-1)^j \binom{2r+1}{j}\big(z^{2r+2-j} + z^{2r+1-j}\big)
\end{equation*}
and matching the coefficient of $z^{r-q+1}$ (corresponding to $z^{2r+2-q}$ in the expansion above) immediately gives
\begin{equation*}
	C_q^r
	= \frac{1}{2^q}\left[\binom{2r+1}{q} - \binom{2r+1}{q-1}\right]
	= \frac{1}{2^q}\,\frac{r-q+1}{r+1}\binom{2r+2}{q},
\end{equation*}
reproducing~\eqref{eq: app Cqr} (with $\binom{2r+1}{-1} = 0$).

\section{Massive $4D, \mathcal{N}=2$ BPS representations of arbitrary spin}
\label{app:bps-reps}

In this appendix we review the Wigner--Clifford construction of massive unitary irreducible representations of the $4D, \mathcal{N}=2$ super-Poincar\'e algebra with a central charge for an arbitrary maximal spin $s$ (see, e.g., \cite{Ferrara:1980ra, Strathdee:1986jr, Andrianopoli:2002rm}). We focus on short (BPS) multiplets, determine their exact $SU(2)_{\text{spin}} \times SU(2)_R$ field content and degrees of freedom, and compare them with generic long massive multiplets as well as with their $5D \to 4D$ Kaluza--Klein origin.

\subsection{Rest-frame superalgebra and the BPS bound}

The $4D, \mathcal{N}=2$ Poincar\'e superalgebra with a complex central charge $Z$ is given by
\begin{equation}\label{eq:N2-algebra}
	\begin{split}
		&\{ Q^i_\alpha,\, \bar{Q}_{\dot{\alpha} j} \} = 2\,\delta^i_j \sigma^a_{\alpha\dot{\alpha}} P_a, 
		\\
		&\{ Q^i_\alpha,\, Q^j_\beta \} = 2\,\epsilon^{ij} \varepsilon_{\alpha\beta} Z, 
		\\
		&\{ \bar{Q}_{\dot{\alpha} i},\, \bar{Q}_{\dot{\beta} j} \} = -2\,\epsilon_{ij} \varepsilon_{\dot{\alpha}\dot{\beta}} \bar{Z},
	\end{split}
\end{equation}
where $i,j = 1,2$ are $SU(2)_R$ indices, $\alpha,\dot{\alpha} = 1,2$ are $SL(2,\mathbb{C})$ Weyl spinor indices, and $\bar{Q}_{\dot{\alpha} i} = (Q^i_\alpha)^\dagger$. Here $\epsilon_{12} = -\epsilon^{12} = 1$ and $\varepsilon_{12} = -\varepsilon^{12} = 1$ are the invariant symplectic tensors of $SU(2)_R$ and $SL(2,\mathbb{C})$, respectively, obeying $\epsilon_{ik}\epsilon^{kj} = \delta_i^j$ and $\varepsilon_{\alpha\gamma}\varepsilon^{\gamma\beta} = \delta_\alpha^\beta$.

For a massive representation of mass $M > 0$, we pass to the rest frame $P_a = (M, 0, 0, 0)$. The little group preserving $P_{\alpha\dot{\alpha}} = P_a \sigma^a_{\alpha\dot{\alpha}} = M \delta_{\alpha\dot{\alpha}}$ is the group of spatial rotations $SU(2)_{\text{spin}}$, consisting of unitary matrices $U \in SL(2,\mathbb{C})$ that satisfy
\begin{equation}
	U_\alpha^{\ \beta} (U^*)_{\dot{\alpha}}^{\ \dot{\beta}} \delta_{\beta\dot{\beta}} = \delta_{\alpha\dot{\alpha}} \quad \Longleftrightarrow \quad (U^*)_{\dot{\alpha}}^{\ \dot{\beta}} = \delta^{\dot{\beta}\beta} (U^{-1})_\beta^{\ \alpha} \delta_{\alpha\dot{\alpha}},
\end{equation}
where $\delta_{\alpha\dot{\beta}} \delta^{\dot{\gamma}\alpha} = \delta_{\dot{\beta}}^{\ \dot{\gamma}}$ and $\delta_{\alpha\dot{\beta}} \delta^{\dot{\beta}\gamma} = \delta_\alpha^{\ \gamma}$ (in matrix notation, $U^* = (U^{-1})^T$). 
The tensor $\delta_{\alpha\dot{\alpha}}$ and its inverse $\delta^{\alpha\dot{\alpha}}$ are not invariant under the full Lorentz
group, but become invariant under the rest-frame
little group $SU(2)_{\text{spin}}$.
 Contracting $\bar{Q}_{\dot{\alpha} j}$ with $\delta^{\alpha\dot{\alpha}}$, we map the conjugate representation~$\bar{\mathbf{2}}$ to the contragredient  representation~$\mathbf{2}^*$:
\begin{equation}
	\bar{Q}^\alpha_j := \delta^{\alpha\dot{\alpha}} \bar{Q}_{\dot{\alpha} j}, \qquad (\bar{Q}')^\alpha_j = \delta^{\alpha\dot{\alpha}} (U^*)_{\dot{\alpha}}^{\ \dot{\beta}} \bar{Q}_{\dot{\beta} j} = (U^{-1})_\beta^{\ \alpha} \bar{Q}^\beta_j.
\end{equation}
Lowering the contragredient index with $\varepsilon_{\alpha\beta}$ yields an object $\varepsilon_{\alpha\beta}\bar{Q}^\beta_j$ that transforms in the same representation $\mathbf{2}$ as $Q^i_\alpha$. This is a manifestation of the pseudoreality of the
fundamental representation of $SU(2)_{\text{spin}}$.

We now write the central charge in polar form,
$Z=|Z|e^{i\varphi}$, and use $\epsilon^{ij}$ to raise
the $SU(2)_R$ index. This allows us to introduce
the following $SU(2)_{\text{spin}}\times SU(2)_R$
covariant combinations:
\begin{equation}
	\mathcal{A}^i_\alpha = \frac{1}{\sqrt{2}} \left( Q^i_\alpha + e^{i\varphi} \epsilon^{ij} \varepsilon_{\alpha\beta} \bar{Q}^\beta_j \right), \qquad
	\mathcal{B}^i_\alpha = \frac{1}{\sqrt{2}} \left( Q^i_\alpha - e^{i\varphi} \epsilon^{ij} \varepsilon_{\alpha\beta} \bar{Q}^\beta_j \right).
	\label{eq:AB-cov}
\end{equation}

Combining the 4D conjugation relation $\bar{Q}_{\dot{\alpha} i} = (Q^i_\alpha)^\dagger$ with the rest-frame definition $\bar{Q}^\alpha_i := \delta^{\alpha\dot{\alpha}} \bar{Q}_{\dot{\alpha} i}$ (and using the reality of $\delta^{\alpha\dot{\alpha}}$), we see that Hermitian conjugation maps the rest-frame supercharges into each other with inverted index heights,
\begin{equation}
	(Q^i_\alpha)^\dagger = \bar{Q}^\alpha_i, \qquad (\bar{Q}^\beta_j)^\dagger = Q^j_\beta,
\end{equation}
reflecting the fact that for unitary $SU(2)_R \times SU(2)_{\text{spin}}$ transformations the complex-conjugate representations coincide with the contragredient ones. Taking the Hermitian conjugate of \eqref{eq:AB-cov} yields the symplectic Majorana reality conditions:
\begin{equation}
	\begin{split}
		(\mathcal{A}^i_\alpha)^\dagger &= \frac{1}{\sqrt{2}} \left( \bar{Q}^\alpha_i + e^{-i\varphi} \epsilon_{ij} \varepsilon^{\alpha\beta} Q^j_\beta \right) = e^{-i\varphi} \epsilon_{ij} \varepsilon^{\alpha\beta} \mathcal{A}^j_\beta, \\
		(\mathcal{B}^i_\alpha)^\dagger &= \frac{1}{\sqrt{2}} \left( \bar{Q}^\alpha_i - e^{-i\varphi} \epsilon_{ij} \varepsilon^{\alpha\beta} Q^j_\beta \right) = -e^{-i\varphi} \epsilon_{ij} \varepsilon^{\alpha\beta} \mathcal{B}^j_\beta.
	\end{split}
	\label{eq:AB-reality}
\end{equation}

In terms of these combinations, the rest-frame
superalgebra \eqref{eq:N2-algebra}  takes the diagonal form
\begin{equation}\label{eq:AB-anticomm}
	\begin{split}
	&\{ \mathcal{A}^i_\alpha,\, (\mathcal{A}^j_\beta)^\dagger \} = 2(M + |Z|)\,\delta^i_j \delta_\alpha^\beta, 
	\\
	&\{ \mathcal{B}^i_\alpha,\, (\mathcal{B}^j_\beta)^\dagger \} = 2(M - |Z|)\,\delta^i_j \delta_\alpha^\beta,
	\end{split}
\end{equation}
with all mixed anticommutators vanishing, $\{ \mathcal{A}^i_\alpha, (\mathcal{B}^j_\beta)^\dagger \} = \{ \mathcal{A}^i_\alpha, \mathcal{B}^j_\beta \} = 0$.

Positivity of the norm in a unitary Hilbert space immediately implies the \textit{unitarity BPS bound}:
\begin{equation}
	M \;\ge\; |Z|.
	\label{eq:bps-bound}
\end{equation}
Two distinct classes of massive representations arise:
\begin{itemize}
	\item \textbf{Long (non-BPS) multiplets ($M > |Z|$):} Both sets of operators $\mathcal{A}^i_\alpha$ and $\mathcal{B}^i_\alpha$ act non-trivially, forming $4$ pairs of fermionic creation/annihilation operators with automorphism group $USp(4) \simeq SO(5)$.
	\item \textbf{Short (BPS) multiplets ($M = |Z|$):} The second relation in \eqref{eq:AB-anticomm} yields $\{ \mathcal{B}^i_\alpha, (\mathcal{B}^j_\beta)^\dagger \} = 0$. In a positive-definite Hilbert space this enforces the operator identity
	\begin{equation}
		\mathcal{B}^i_\alpha = 0 \quad \Longleftrightarrow \quad Q^i_\alpha = e^{i\varphi} \epsilon^{ij} \varepsilon_{\alpha\beta} \bar{Q}^\beta_j,
	\end{equation}
	so half of the supercharges decouple, leaving only $2$ pairs of active fermionic oscillators with automorphism group $USp(2) \simeq SU(2)_R$.
\end{itemize}

\subsection{Construction of arbitrary-spin BPS multiplets}

Let us saturate the BPS bound, $M = |Z| > 0$. Setting $\mathcal{B}^i_\alpha = 0$, the remaining non-trivial supercharges are encoded in $\mathcal{A}^i_\alpha$. Defining the normalized fermionic annihilation and creation operators
\begin{equation}
	\begin{split}
	&a_\alpha 
	:= 
	\frac{1}{2\sqrt{M}}\, \mathcal{A}^1_\alpha, 
	\\
	&a_\alpha^\dagger = \frac{1}{2\sqrt{M}}\, (\mathcal{A}^1_\alpha)^\dagger = \frac{e^{-i\varphi}}{2\sqrt{M}}\, \varepsilon^{\alpha\beta} \mathcal{A}^2_\beta,
	\end{split}
\end{equation}
we obtain a canonical two-oscillator Clifford algebra transforming as a spin-$\tfrac{1}{2}$ doublet under $SU(2)_{\text{spin}}$:
\begin{equation}
	\{ a_\alpha,\, a_\beta^\dagger \} = \delta_{\alpha\beta}, \qquad
	\{ a_\alpha,\, a_\beta \} = \{ a_\alpha^\dagger,\, a_\beta^\dagger \} = 0.
	\label{eq:clifford-bps}
\end{equation}
On the Clifford Fock space, the $SU(2)_R$ automorphism generators are realized as
\begin{equation}
	T_+ = \frac{1}{2}\varepsilon^{\alpha\beta} a_\alpha a_\beta = a_1 a_2, \qquad
	T_- = -\frac{1}{2}\varepsilon^{\alpha\beta} a_\alpha^\dagger a_\beta^\dagger = a_2^\dagger a_1^\dagger, \qquad
	T_3 = \frac{1}{2}\left(1 - a_\alpha^\dagger a_\alpha\right),
	\label{eq:su2R-gen}
\end{equation}
satisfying $[T_3, T_\pm] = \pm T_\pm$, $[T_+, T_-] = 2T_3$, and $[T_3, a_\alpha] = +\tfrac{1}{2}a_\alpha$, $[T_3, a_\alpha^\dagger] = -\tfrac{1}{2}a_\alpha^\dagger$.

\medskip

To construct an irreducible representation of arbitrary spin, we start from a Clifford vacuum $|\Omega; J_0, m_J\rangle$ transforming in the spin-$J_0$ representation of $SU(2)_{\text{spin}}$ and annihilated by $a_\alpha$:
\begin{equation}
	a_\alpha \, |\Omega; J_0, m_J\rangle = 0, \qquad \alpha = 1,2,
	\qquad
	(J_0 \in \tfrac{1}{2}\mathbb{Z}_{\ge 0},
	 m_J = -J_0, \dots, J_0).
\end{equation}
Acting with the creation operators $a_\alpha^\dagger$ generates $2^2 = 4$ Clifford levels, which decompose under $SU(2)_{\text{spin}} \times SU(2)_R$ as follows:
\begin{alignat}{3}
	k = 0:\quad & |\Omega; J_0\rangle && \quad\longrightarrow\quad (J_0), && \qquad T_3 = +\tfrac{1}{2}, \nonumber \\
	k = 1:\quad & a_\alpha^\dagger |\Omega; J_0\rangle && \quad\longrightarrow\quad (\tfrac{1}{2}) \otimes (J_0), && \qquad T_3 = 0, \\
	k = 2:\quad & a_2^\dagger a_1^\dagger |\Omega; J_0\rangle && \quad\longrightarrow\quad (J_0), && \qquad T_3 = -\tfrac{1}{2}. \nonumber
\end{alignat}
Here $(J)$ denotes a massive spin-$J$ representation of $SU(2)_{\text{spin}}$ with $2J+1$ states. Since $a_\alpha^\dagger a_\beta^\dagger$ is antisymmetric in the spinor indices, it is a spin-$0$ singlet, and by \eqref{eq:su2R-gen} the $k=0$ and $k=2$ states form an $SU(2)_R$ doublet $\mathbf{2}$, while the $k=1$ states are $SU(2)_R$ singlets $\mathbf{1}$.

\medskip

Evaluating the tensor product $(\tfrac{1}{2}) \otimes (J_0)$ distinguishes two cases:
\begin{enumerate}
	\item \textbf{Scalar Clifford vacuum ($J_0 = 0$, maximal spin $s = \tfrac{1}{2}$):}
	\begin{equation}
		\mathcal{R}_{\text{BPS}}( J_0 = 0) = \big[ (\tfrac{1}{2})_{\mathbf{1}},\, (0)_{\mathbf{2}} \big] \equiv \big[ (\tfrac{1}{2}),\, 2(0) \big],
	\end{equation}
	comprising $2_B + 2_F$ states.
	
	\item \textbf{Arbitrary non-zero Clifford vacuum ($J_0 \ge \tfrac{1}{2}$, maximal spin $s = J_0 + \tfrac{1}{2} \ge 1$):} Since $(\tfrac{1}{2}) \otimes (J_0) = (J_0 + \tfrac{1}{2}) \oplus (J_0 - \tfrac{1}{2})$, we obtain
	\begin{equation}
		\mathcal{R}_{\text{BPS}}(J_0 = s - \tfrac{1}{2}) = \big[ (s)_{\mathbf{1}},\, (s - \tfrac{1}{2})_{\mathbf{2}},\, (s - 1)_{\mathbf{1}} \big] \equiv \big[ (s),\, 2(s - \tfrac{1}{2}),\, (s - 1) \big],
		\label{eq:bps-single}
	\end{equation}
	where the subscripts $\mathbf{1}, \mathbf{2}$ indicate the $SU(2)_R$ irreps. Counting the states gives 
	$$4s_B + 4s_F = 4(2J_0 + 1).$$ 
\end{enumerate}

\paragraph{CPT doubling.}
Under CPT conjugation, the central charge changes sign, $Z \to -\bar{Z}$\footnote{This transformation is most transparently seen from the $6D$ picture of Section~\ref{sec: HSS}, where $Z = -(P_5 - i P_6) = \partial_6 + i\partial_5$. Under $4D$ CPT conjugation, the four-dimensional spacetime coordinates are inverted ($x^a \to -x^a$) while the extra coordinates $x^5, x^6$ remain intact. Because of the antiunitarity of the T transformation, the internal momentum operators $P_{5,6} = -i\partial_{5,6}$ flip sign, which immediately yields $ Z \to -\bar{Z}$.}. Because a BPS multiplet carries a non-vanishing central charge $Z \neq 0$, the single representation $\mathcal{R}_{\text{BPS}}(J_0)$ is complex and not CPT self-conjugate. In any CPT-invariant field theory, one must therefore take the direct sum with the conjugate multiplet of central charge $-\bar{Z}$\footnote{Physically, the central charge commutes with all supercharges and Poincar\'e generators, thus generating a global internal $U(1)$ symmetry. Since the two CPT-conjugate sectors $\mathcal{R}_{\text{BPS}}(M, Z; J_0)$ and $\mathcal{R}_{\text{BPS}}(M, -\bar{Z}; J_0)$ carry opposite non-zero eigenvalues $\pm |Z|$ under $Z$ (corresponding to particle and antiparticle states), they must be described by complex fields, which doubles the number of real degrees of freedom.}:
\begin{equation}
	\mathcal{R}^{\text{CPT}}_{\text{BPS}}( |Z|;\, s) = \mathcal{R}_{\text{BPS}}(Z;\, s - \tfrac{1}{2}) \oplus \mathcal{R}_{\text{BPS}}(-\bar{Z};\, s - \tfrac{1}{2}).
\end{equation}
This doubles the spectrum and yields the physical on-shell content of a CPT-invariant massive $4D, \mathcal{N}=2$ BPS multiplet of maximal spin $s$:
\begin{equation}
	\begin{aligned}
		s = \tfrac{1}{2}\;\qquad\qquad (J_0 = 0): \qquad & 2 \times \big[ (\tfrac{1}{2})_{\mathbf{1}},\, (0)_{\mathbf{2}} \big], && 4_B + 4_F \text{ real d.o.f.}, \\
		s \ge 1\;\qquad\; (J_0 = s - \tfrac{1}{2}): \qquad & 2 \times \big[ (s)_{\mathbf{1}},\, (s - \tfrac{1}{2})_{\mathbf{2}},\, (s - 1)_{\mathbf{1}} \big], && (8s)_B + (8s)_F \text{ real d.o.f.}
	\end{aligned}
	\label{eq:bps-cpt}
\end{equation}
Equivalently, for $s \ge 1$ the multiplet consists of one complex massive spin-$s$ field, one complex massive spin-$(s-1)$ field (both $SU(2)_R$ singlets), and an $SU(2)_R$ doublet of massive spin-$(s-\tfrac{1}{2})$ fields (or, for integer $s$, one massive Dirac spin-$(s-\tfrac{1}{2})$ doublet).

\subsection{Comparison with long multiplets, $\mathcal{N}=1$ decomposition, and KK origin}

For comparison, let us derive the arbitrary-spin content of a \textit{long} ($M > |Z|$) massive $4D, \mathcal{N}=2$ multiplet. When the BPS bound is strictly unsaturated ($M > |Z|$), both sets of rest-frame supercharges $\mathcal{A}^i_\alpha$ and $\mathcal{B}^i_\alpha$ in \eqref{eq:AB-cov} are non-vanishing. Introducing two canonical pairs of fermionic annihilation and creation operators,
\begin{equation}
	\begin{aligned}
		a_\alpha &:= \frac{1}{\sqrt{2(M + |Z|)}}\, \mathcal{A}^1_\alpha, \qquad &
		a_\alpha^\dagger &= \frac{1}{\sqrt{2(M + |Z|)}}\, (\mathcal{A}^1_\alpha)^\dagger = +\frac{e^{-i\varphi}}{\sqrt{2(M + |Z|)}}\, \varepsilon^{\alpha\beta} \mathcal{A}^2_\beta, \\
		b_\alpha &:= \frac{1}{\sqrt{2(M - |Z|)}}\, \mathcal{B}^1_\alpha, \qquad &
		b_\alpha^\dagger &= \frac{1}{\sqrt{2(M - |Z|)}}\, (\mathcal{B}^1_\alpha)^\dagger = -\frac{e^{-i\varphi}}{\sqrt{2(M - |Z|)}}\, \varepsilon^{\alpha\beta} \mathcal{B}^2_\beta,
	\end{aligned}
\end{equation}
we obtain a four-oscillator Clifford algebra transforming as two spin-$\tfrac{1}{2}$ doublets under $SU(2)_{\text{spin}}$:
\begin{equation}	\label{eq:clifford-long}
	\{ a_\alpha,\, a_\beta^\dagger \} = \delta_{\alpha\beta}, \qquad
	\{ b_\alpha,\, b_\beta^\dagger \} = \delta_{\alpha\beta},
\end{equation}
with all remaining anticommutators vanishing. The bilinears in $(a_\alpha, a_\alpha^\dagger, b_\alpha, b_\alpha^\dagger)$ that commute with $SU(2)_{\text{spin}}$ generate the ten-dimensional automorphism group $USp(4) \simeq SO(5)$.

Starting from a scalar Clifford vacuum $|\Omega; 0\rangle$ annihilated by $a_\alpha$ and $b_\alpha$, successive action of the four creation operators generates $2^4 = 16$ states distributed across five Clifford levels:
\begin{align}
	k = 0:\quad & |\Omega; 0\rangle && \longrightarrow \quad (0), \nonumber \\
	k = 1:\quad & a_\alpha^\dagger |\Omega; 0\rangle,\;\; b_\alpha^\dagger |\Omega; 0\rangle && \longrightarrow \quad 2(\tfrac{1}{2}), \nonumber \\
	k = 2:\quad & a_{(\alpha}^\dagger b_{\beta)}^\dagger |\Omega; 0\rangle,\;\;
	a_2^\dagger a_1^\dagger |\Omega; 0\rangle,\;\; b_2^\dagger b_1^\dagger |\Omega; 0\rangle,\;\; \varepsilon^{\alpha\beta} a_\alpha^\dagger b_\beta^\dagger |\Omega; 0\rangle && \longrightarrow \quad (1) \oplus 3(0), \label{eq:long-levels} \\
	k = 3:\quad & a_\alpha^\dagger b_2^\dagger b_1^\dagger |\Omega; 0\rangle,\;\; b_\alpha^\dagger a_2^\dagger a_1^\dagger |\Omega; 0\rangle && \longrightarrow \quad 2(\tfrac{1}{2}), \nonumber \\
	k = 4:\quad & a_2^\dagger a_1^\dagger b_2^\dagger b_1^\dagger |\Omega; 0\rangle && \longrightarrow \quad (0). \nonumber
\end{align}
Under $SU(2)_{\text{spin}} \times USp(4)$, the spin-$1$ triplet $a_{(\alpha}^\dagger b_{\beta)}^\dagger |\Omega; 0\rangle$ at $k=2$ is a $USp(4)$ singlet $\mathbf{1}$, the four spin-$\tfrac{1}{2}$ doublets from $k=1$ and $k=3$ combine into the fundamental representation $\mathbf{4}$, and the five spin-$0$ states from $k=0,2,4$ combine into the vector representation $\mathbf{5}$ of $USp(4) \simeq SO(5)$:
\begin{equation}
	\mathcal{R}_{\text{long}}( J_0 = 0) = \big[ (1)_{\mathbf{1}},\, (\tfrac{1}{2})_{\mathbf{4}},\, (0)_{\mathbf{5}} \big] \equiv \big[ (1),\, 4(\tfrac{1}{2}),\, 5(0) \big],
	\label{eq:long-scalar-vac}
\end{equation}
comprising $8_B + 8_F$ real degrees of freedom.

\medskip

To obtain a long multiplet of arbitrary maximal spin $s = J_0 + 1$, we replace the scalar vacuum by a spin-$J_0$ Clifford vacuum $|\Omega; J_0, m_J\rangle$ ($J_0 \in \tfrac{1}{2}\mathbb{Z}_{\ge 0}$) and take the $SU(2)_{\text{spin}}$ tensor product $(J_0) \otimes \big[ (1) \oplus 4(\tfrac{1}{2}) \oplus 5(0) \big]$. Evaluating the Clebsch--Gordan decompositions yields three cases:
\begin{enumerate}
	\item \textbf{$J_0 = 0$ ($s = 1$):} Directly from \eqref{eq:long-scalar-vac},
	\begin{equation}
		\mathcal{R}_{\text{long}}( J_0 = 0) = \big[ (1),\, 4(\tfrac{1}{2}),\, 5(0) \big], \qquad 8_B + 8_F \text{ real d.o.f.}
	\end{equation}
	
	\item \textbf{$J_0 = \tfrac{1}{2}$ ($s = \tfrac{3}{2}$):} Using $(\tfrac{1}{2}) \otimes (1) = (\tfrac{3}{2}) \oplus (\tfrac{1}{2})$ and $(\tfrac{1}{2}) \otimes (\tfrac{1}{2}) = (1) \oplus (0)$, we find
	\begin{equation}
		\mathcal{R}_{\text{long}}(J_0 = \tfrac{1}{2}) = \big[ (\tfrac{3}{2}),\, 4(1),\, 6(\tfrac{1}{2}),\, 4(0) \big], \qquad 16_B + 16_F \text{ real d.o.f.}
	\end{equation}
	
	\item \textbf{$J_0 \ge 1$ ($s = J_0 + 1 \ge 2$):} Using $(J_0) \otimes (1) = (J_0 + 1) \oplus (J_0) \oplus (J_0 - 1)$ and $(J_0) \otimes (\tfrac{1}{2}) = (J_0 + \tfrac{1}{2}) \oplus (J_0 - \tfrac{1}{2})$, we obtain the general arbitrary-spin long multiplet:
	\begin{equation}
		\mathcal{R}_{\text{long}}( J_0 = s - 1) = \big[ (s),\, 4(s - \tfrac{1}{2}),\, 6(s - 1),\, 4(s - \tfrac{3}{2}),\, (s - 2) \big],
		\label{eq:long-general}
	\end{equation}
	carrying $8(2s - 1)_B + 8(2s - 1)_F$ real degrees of freedom in total.
\end{enumerate}
For the reader's convenience, we reproduce in Table~\ref{tab:bps-vs-long-1} the summary of the low-spin cases and the general-$s$ comparison between BPS and long multiplets (cf.~Table~\ref{tab:bps-vs-long} in Section~\ref{sec: intro}).
\begin{table}[h]
	\centering
	\footnotesize	\hspace*{-0.6cm}
	\setlength{\tabcolsep}{4pt}
	\renewcommand{\arraystretch}{1.3}
	\begin{tabular}{c|c|c|c|c}
		\hline
		$s$ & \textbf{BPS multiplet} ($M=|Z|$) & d.o.f. & \textbf{Long multiplet} ($M>0, |Z|=0$) & d.o.f. \\
		\hline
		$\tfrac{1}{2}$ & $2 \times \big[(\tfrac{1}{2}), 2(0)\big]$ & $4_B + 4_F$ & --- & --- \\
		$1$ & $2 \times \big[(1), 2(\tfrac{1}{2}), (0)\big]$ & $8_B + 8_F$ & $\big[(1), 4(\tfrac{1}{2}), 5(0)\big]$ & $8_B + 8_F$ \\
		$\tfrac{3}{2}$ & $2 \times \big[(\tfrac{3}{2}), 2(1), (\tfrac{1}{2})\big]$ & $12_B + 12_F$ & $\big[(\tfrac{3}{2}), 4(1), 6(\tfrac{1}{2}), 4(0)\big]$ & $16_B + 16_F$ \\
		$2$ & $2 \times \big[(2), 2(\tfrac{3}{2}), (1)\big]$ & $16_B + 16_F$ & $\big[(2), 4(\tfrac{3}{2}), 6(1), 4(\tfrac{1}{2}), (0)\big]$ & $24_B + 24_F$ \\
		\hline
		$s \ge 2$ & $2 \times \big[(s), 2(s-\tfrac{1}{2}), (s-1)\big]$ & $(8s)_B + (8s)_F$ & $\big[(s), 4(s-\tfrac{1}{2}), 6(s-1), 4(s-\tfrac{3}{2}), (s-2)\big]$ & $8(2s-1)_B + 8(2s-1)_F$ \\
		\hline
	\end{tabular}
	\caption{Spin content and real on-shell degrees of freedom of CPT-invariant massive $4D, \mathcal{N}=2$ short (BPS) and long multiplets of maximal spin $s$.}
	\label{tab:bps-vs-long-1}
\end{table}

Note that for $s = 1$ the BPS and long vector multiplets happen to have the same total number of real degrees of freedom ($8_B + 8_F$), though their bosonic spin contents differ (a complex vector and a complex scalar vs.\ a real vector and five real scalars). For every $s > 1$, the BPS multiplet is strictly shorter than the long multiplet, with $(8s) < 8(2s-1)$.

\medskip

Finally, two structural properties of \eqref{eq:bps-cpt} are directly relevant to the dimensional reduction and $\mathcal{N}=1$ higher-spin constructions discussed in the main text:
\begin{itemize}
	\item \textbf{Decomposition into $4D, \mathcal{N}=1$ massive multiplets:} Because the Clifford algebra \eqref{eq:clifford-bps} of a single $4D, \mathcal{N}=2$ BPS multiplet coincides with that of a massive $4D, \mathcal{N}=1$ multiplet of superspin $Y = J_0 = s - \tfrac{1}{2}$, each CPT-invariant $4D, \mathcal{N}=2$ BPS multiplet of maximal spin $s$ decomposes under $4D, \mathcal{N}=1$ supersymmetry into a pair (a complex copy) of generic massive $4D, \mathcal{N}=1$ multiplets of superspin $Y = s - \tfrac{1}{2}$.
	\item \textbf{Kaluza--Klein origin from $5D, \mathcal{N}=1$:} In five dimensions, the massless little group is $SO(3) \simeq SU(2)$, which is isomorphic to the $4D$ massive little group. A massless $5D, \mathcal{N}=1$ higher-spin multiplet of maximal spin $s \ge 1$ has the $SU(2)$ spectrum $[(s), 2(s-\tfrac{1}{2}), (s-1)]$ with $(4s)_B + (4s)_F$ real degrees of freedom (e.g., $4_B+4_F$ for $5D$ Maxwell and $8_B+8_F$ for $5D$ supergravity). Upon compactification on $S^1$, each pair of non-zero Fourier modes $(n, -n)$ acquires mass $M_n = |Z_n| = n/r$ with opposite central charges $\pm Z_n$, thereby automatically realizing the CPT doubling in \eqref{eq:bps-cpt} and yielding the full spectrum $2 \times [(s), 2(s-\tfrac{1}{2}), (s-1)]$ with $(8s)_B + (8s)_F$ real degrees of freedom.
\end{itemize}


\begin{thebibliography}{99}

		
		\bibitem{Gross:1988ue}
		D.~J.~Gross,
		{\it High-Energy Symmetries of String Theory},
		\href{https://doi.org/10.1103/PhysRevLett.60.1229}{Phys. Rev. Lett. \textbf{60} (1988), 1229-1232}.
		
		\bibitem{Sagnotti:2011qp}
		A.~Sagnotti,
		{\it Notes on Strings and Higher Spins},
		\href{https://doi.org/10.1088/1751-8113/46/21/214006}{J. Phys. A \textbf{46} (2013), 214006}
		[\href{https://arxiv.org/abs/1112.4285}{arXiv:1112.4285 [hep-th]}].
		
		\bibitem{Vasiliev:1999ba}
		M.~A.~Vasiliev,
		{\it Higher spin gauge theories: Star-product and AdS space},
		in {\it The Many Faces of the Superworld}, ed. M.~A.~Shifman, World Scientific (2000), 533-610
		[\href{https://arxiv.org/abs/hep-th/9910096}{arXiv:hep-th/9910096 [hep-th]}].
		
		\bibitem{Bekaert:2004qos}
		X.~Bekaert, S.~Cnockaert, C.~Iazeolla and M.~A.~Vasiliev,
		{\it Nonlinear higher spin theories in various dimensions},
		[\href{https://arxiv.org/abs/hep-th/0503128}{arXiv:hep-th/0503128 [hep-th]}].
		
		\bibitem{Bianchi:2003wx}
		M.~Bianchi, J.~F.~Morales and H.~Samtleben,
		{\it On stringy $AdS_5 \times S^5$ and higher spin holography},
		\href{https://doi.org/10.1088/1126-6708/2003/07/062}{JHEP \textbf{07} (2003), 062}
		[\href{https://arxiv.org/abs/hep-th/0305052}{arXiv:hep-th/0305052 [hep-th]}].
		
		\bibitem{Girardello:2002}
		L. Girardello, M. Porrati and A. Zaffaroni,
		{\it 3-D interacting CFTs and generalized Higgs phenomenon
			in higher spin theories on AdS},
		\href{https://doi.org/10.1016/S0370-2693(03)00492-1}{Phys. Lett. B \textbf{561} (2003), 289--293}
		[\href{https://arxiv.org/abs/hep-th/0212181}
		{arXiv:hep-th/0212181 [hep-th]}].
		
		\bibitem{Bianchi:2005}
		M. Bianchi, P. J. Heslop and F. Riccioni,
		{\it More on ``La Grande Bouffe'': towards higher spin
			symmetry breaking in AdS},
		\href{https://doi.org/10.1088/1126-6708/2005/08/088}{JHEP \textbf{08} (2005), 088}
		[\href{https://arxiv.org/abs/hep-th/0504156}
		{arXiv:hep-th/0504156 [hep-th]}].
		
		\bibitem{Heslop:2005ff}
		P.~J.~Heslop and F.~Riccioni,
		{\it On the fermionic Grande Bouffe: More on higher spin symmetry breaking in AdS/CFT},
		\href{https://doi.org/10.1088/1126-6708/2005/10/060}{JHEP \textbf{10} (2005), 060}
		[\href{https://arxiv.org/abs/hep-th/0508086}{arXiv:hep-th/0508086 [hep-th]}].
		
		\bibitem{Zinoviev:2002xn}
		Yu.~M.~Zinoviev,
		{\it Massive spin-2 supermultiplets},
		[\href{https://arxiv.org/abs/hep-th/0206209}{arXiv:hep-th/0206209 [hep-th]}].
		
		\bibitem{Zinoviev:2007ig}
		Yu.~M.~Zinoviev,
		{\it Massive $N=1$ supermultiplets with arbitrary superspins},
		\href{https://doi.org/10.1016/j.nuclphysb.2007.06.008}{Nucl. Phys. B \textbf{785} (2007), 98-114}
		[\href{https://arxiv.org/abs/0704.1535}{arXiv:0704.1535 [hep-th]}].
		
	
		\bibitem{Singh:1974qz}
		L.~P.~S.~Singh and C.~R.~Hagen,
		{\it Lagrangian formulation for arbitrary spin. I. The boson case},
		\href{https://doi.org/10.1103/PhysRevD.9.898}{Phys. Rev. D \textbf{9} (1974), 898-909}.
		
		\bibitem{Singh:1974rc}
		L.~P.~S.~Singh and C.~R.~Hagen,
		{\it Lagrangian formulation for arbitrary spin. II. The fermion case},
		\href{https://doi.org/10.1103/PhysRevD.9.910}{Phys. Rev. D \textbf{9} (1974), 910-920}.
		
		\bibitem{Zinovev:1983kh}
		Yu.~M.~Zinoviev,
		{\it Gauge invariant description of massive high spin particles},
		[\href{https://inis.iaea.org/records/rtaxf-84j34/files/15042340.pdf}{Preprint IFVE-83-91}], Institute for High Energy Physics, Serpukhov, 1983.
		
		\bibitem{Klishevich:1997pd}
		S.~M.~Klishevich and Yu.~M.~Zinoviev,
		{\it On electromagnetic interaction of massive spin-2 particle},
		Phys. Atom. Nucl. \textbf{61} (1998), 1527-1537
		[\href{https://arxiv.org/abs/hep-th/9708150}{arXiv:hep-th/9708150 [hep-th]}].
		
		\bibitem{Zinoviev:2001dt}
		Yu.~M.~Zinoviev,
		{\it On massive high spin particles in (A)dS},
		[\href{https://arxiv.org/abs/hep-th/0108192}{arXiv:hep-th/0108192 [hep-th]}].
		
		\bibitem{Zinoviev:2007ige}
		Yu.~M.~Zinoviev,
		{\it Massive supermultiplets with spin 3/2},
		\href{https://doi.org/10.1088/1126-6708/2007/05/092}{JHEP \textbf{05} (2007), 092}
		[\href{https://arxiv.org/abs/hep-th/0703118}{arXiv:hep-th/0703118 [hep-th]}].
		
		\bibitem{Metsaev:2003cu}
		R.~R.~Metsaev,
		{\it Massive totally symmetric fields in AdS(d)},
		\href{https://doi.org/10.1016/j.physletb.2004.03.057}{Phys. Lett. B \textbf{590} (2004), 95-104}
		[\href{https://arxiv.org/abs/hep-th/0312297}{arXiv:hep-th/0312297 [hep-th]}].
		
		\bibitem{Metsaev:2006zy}
		R.~R.~Metsaev,
		{\it Gauge invariant formulation of massive totally symmetric fermionic fields in (A)dS space},
		\href{https://doi.org/10.1016/j.physletb.2006.11.002}{Phys. Lett. B \textbf{643} (2006), 205-212}
		[\href{https://arxiv.org/abs/hep-th/0609029}{arXiv:hep-th/0609029 [hep-th]}].
		
		\bibitem{Zinoviev:2008ze}
		Yu.~M.~Zinoviev,
		{\it Frame-like gauge invariant formulation for massive high spin particles},
		\href{https://doi.org/10.1016/j.nuclphysb.2008.09.020}{Nucl. Phys. B \textbf{808} (2009), 185-204}
		[\href{https://arxiv.org/abs/0808.1778}{arXiv:0808.1778 [hep-th]}].
		
		\bibitem{Ponomarev:2010st}
		D.~S.~Ponomarev and M.~A.~Vasiliev,
		{\it Frame-Like Action and Unfolded Formulation for Massive Higher-Spin Fields},
		\href{https://doi.org/10.1016/j.nuclphysb.2010.06.007}{Nucl. Phys. B \textbf{839} (2010), 466-498}
		[\href{https://arxiv.org/abs/1001.0062}{arXiv:1001.0062 [hep-th]}].
		
		\bibitem{Buchbinder:2019dof}
		I.~L.~Buchbinder, M.~V.~Khabarov, T.~V.~Snegirev and Yu.~M.~Zinoviev,
		{\it Lagrangian formulation of the massive higher spin $N=1$ supermultiplets in $AdS_4$ space},
		\href{https://doi.org/10.1016/j.nuclphysb.2019.03.011}{Nucl. Phys. B \textbf{942} (2019), 1-29}
		[\href{https://arxiv.org/abs/1901.09637}{arXiv:1901.09637 [hep-th]}].
		
		\bibitem{Khabarov:2019djm}
		M.~V.~Khabarov and Yu.~M.~Zinoviev,
		{\it Massive higher spin fields in the frame-like multispinor formalism},
		\href{https://doi.org/10.1016/j.nuclphysb.2019.114773}{Nucl. Phys. B \textbf{948} (2019), 114773}
		[\href{https://arxiv.org/abs/1906.03438}{arXiv:1906.03438 [hep-th]}].
		
		\bibitem{Zinoviev:2026osh}
		Yu.~M.~Zinoviev,
		{\it On the frame-like multispinor formalism for massive higher spins in d=4},
		\href{https://doi.org/10.1016/j.nuclphysb.2026.117737}{Nucl. Phys. B \textbf{1034} (2027), 117737}
		[\href{https://arxiv.org/abs/2604.18114}{arXiv:2604.18114 [hep-th]}].
		
		\bibitem{Pashnev:1997rm}
		A.~Pashnev and M.~Tsulaia,
		{\it Dimensional reduction and BRST approach to the description of a Regge trajectory},
		\href{https://doi.org/10.1142/S0217732397000881}{Mod. Phys. Lett. A \textbf{12} (1997), 861-870}
		[\href{https://arxiv.org/abs/hep-th/9703010}{arXiv:hep-th/9703010 [hep-th]}].
		
		\bibitem{Buchbinder:2005ua}
		I.~L.~Buchbinder and V.~A.~Krykhtin,
		{\it Gauge invariant Lagrangian construction for massive bosonic higher spin fields in D dimensions},
		\href{https://doi.org/10.1016/j.nuclphysb.2005.07.035}{Nucl. Phys. B \textbf{727} (2005), 537-563}
		[\href{https://arxiv.org/abs/hep-th/0505092}{arXiv:hep-th/0505092 [hep-th]}].
		
		\bibitem{Buchbinder:2025bzm}
		I.~L.~Buchbinder, S.~A.~Fedoruk and V.~A.~Krykhtin,
		{\it On BRST Lagrangian formulation for massive higher-spin fields in $4D$ Minkowski space},
		\href{https://doi.org/10.54546/NaturalSciRev.100301}{Natural Sci. Rev. \textbf{2} (2025) no.3, 100301}
		[\href{https://arxiv.org/abs/2503.14290}{arXiv:2503.14290 [hep-th]}].
		
		\bibitem{Aragone:1987dtt}
		C.~Aragone, S.~Deser and Z.~Yang,
		{\it Massive Higher Spin From Dimensional Reduction of Gauge Fields},
		\href{https://doi.org/10.1016/S0003-4916(87)80005-2}{Annals Phys. \textbf{179} (1987), 76}.
		
		\bibitem{Pashnev:1989gm}
		A.~I.~Pashnev,
		{\it Composite systems and field theory for a free Regge trajectory},
		\href{https://doi.org/10.1007/BF01017664}{Theor. Math. Phys. \textbf{78} (1989), 272-277}.
		
		\bibitem{Fegebank:2024yft}
		A.~J.~Fegebank and S.~M.~Kuzenko,
		{\it Equivalence of gauge-invariant models for massive integer-spin fields},
		\href{https://doi.org/10.1103/PhysRevD.110.105014}{Phys. Rev. D \textbf{110} (2024) no.10, 105014}
		[\href{https://arxiv.org/abs/2406.02573}{arXiv:2406.02573 [hep-th]}].
		
		\bibitem{Zinoviev:2025tpx}
		Yu.~M.~Zinoviev,
		{\it On massive higher spins and gravity. Part I. Spin 5/2},
		\href{https://doi.org/10.1007/JHEP10(2025)132}{JHEP \textbf{10} (2025), 132}
		[\href{https://arxiv.org/abs/2507.05744}{arXiv:2507.05744 [hep-th]}].
		
		\bibitem{Zinoviev:2025yqa}
		Yu.~M.~Zinoviev,
		{\it On massive higher spins and gravity. Part II. Spin 3},
		\href{https://doi.org/10.1007/JHEP10(2025)231}{JHEP \textbf{10} (2025), 231}
		[\href{https://arxiv.org/abs/2508.06166}{arXiv:2508.06166 [hep-th]}].
		
		\bibitem{Zinoviev:2025jff}
		Yu.~M.~Zinoviev,
		{\it On massive higher spins and gravity. Part III. Spin 7/2},
		\href{https://doi.org/10.1007/JHEP01(2026)085}{JHEP \textbf{01} (2026), 085}
		[\href{https://arxiv.org/abs/2509.18884}{arXiv:2509.18884 [hep-th]}].
		
		\bibitem{Zinoviev:2026azg}
		Yu.~M.~Zinoviev,
		{\it On massive higher spins and gravity. Part IV. Arbitrary spin},
		\href{https://doi.org/10.1007/JHEP06(2026)088}{JHEP \textbf{06} (2026), 088}
		[\href{https://arxiv.org/abs/2602.13661}{arXiv:2602.13661 [hep-th]}].
		
		\bibitem{Zinoviev:2026ahi}
		Yu. M.~Zinoviev,
		{\it Massive spin-2 supermultiplet and supergravity},
		\href{https://doi.org/10.1007/JHEP12(2026)157}{JHEP \textbf{12} (2026), 157}
		[\href{https://arxiv.org/abs/2608.19896}{arXiv:2608.19896 [hep-th]}].
		
		\bibitem{Buchbinder:2002gh}
		I.~L.~Buchbinder, S.~J.~Gates, Jr., W.~D.~Linch, III and J.~Phillips,
		{\it New $4D, \mathcal{N}=1$ superfield theory: Model of free massive superspin-$3/2$ multiplet},
		\href{https://doi.org/10.1016/S0370-2693(02)01772-0}{Phys. Lett. B \textbf{535} (2002), 280-288}
		[\href{https://arxiv.org/abs/hep-th/0201096}{arXiv:hep-th/0201096 [hep-th]}].
		
		\bibitem{Buchbinder:2002tt}
		I.~L.~Buchbinder, S.~J.~Gates, Jr., W.~D.~Linch, III and J.~Phillips,
		{\it Dynamical superfield theory of free massive superspin-1 multiplet},
		\href{https://doi.org/10.1016/S0370-2693(02)02860-5}{Phys. Lett. B \textbf{549} (2002), 229-236}
		[\href{https://arxiv.org/abs/hep-th/0207243}{arXiv:hep-th/0207243 [hep-th]}].
		
		\bibitem{Buchbinder:2005je}
		I.~L.~Buchbinder, S.~James Gates, Jr., S.~M.~Kuzenko and J.~Phillips,
		{\it Massive $4D, \mathcal{N}=1$ superspin 1 \& 3/2 multiplets and dualities},
		\href{https://doi.org/10.1088/1126-6708/2005/02/056}{JHEP \textbf{02} (2005), 056}
		[\href{https://arxiv.org/abs/hep-th/0501199}{arXiv:hep-th/0501199 [hep-th]}].
		
		\bibitem{Gates:2006cq}
		S.~J.~Gates, Jr., S.~M.~Kuzenko and G.~Tartaglino-Mazzucchelli,
		{\it New massive supergravity multiplets},
		\href{https://doi.org/10.1088/1126-6708/2007/02/052}{JHEP \textbf{02} (2007), 052}
		[\href{https://arxiv.org/abs/hep-th/0610333}{arXiv:hep-th/0610333 [hep-th]}].
		
		\bibitem{Gates:2013tka}
		S.~J.~Gates, Jr. and K.~Koutrolikos,
		{\it A dynamical theory for linearized massive superspin 3/2},
		\href{https://doi.org/10.1007/JHEP03(2014)030}{JHEP \textbf{03} (2014), 030}
		[\href{https://arxiv.org/abs/1310.7387}{arXiv:1310.7387 [hep-th]}].
		
		\bibitem{Koutrolikos:2020tel}
		K.~Koutrolikos,
		{\it Superspace formulation of massive half-integer superspin},
		\href{https://doi.org/10.1007/JHEP03(2021)254}{JHEP \textbf{03} (2021), 254}
		[\href{https://arxiv.org/abs/2012.12225}{arXiv:2012.12225 [hep-th]}].
		
		\bibitem{Gates:2005su}
		S.~J.~Gates, Jr. and S.~M.~Kuzenko,
		{\it 4D, N = 1 higher spin gauge superfields and quantized twistors},
		\href{https://doi.org/10.1088/1126-6708/2005/10/008}{JHEP \textbf{10} (2005), 008}
		[\href{https://arxiv.org/abs/hep-th/0506255}{arXiv:hep-th/0506255 [hep-th]}].
		
		\bibitem{Buchbinder:2026oou}
		E.~I.~Buchbinder, A.~J.~Fegebank and S.~M.~Kuzenko,
		{\it Gauge-invariant off-shell formulations for 3D massive higher-spin supermultiplets},
		\href{https://doi.org/10.1007/JHEP10(2026)198}{JHEP \textbf{10} (2026), 198}
		[\href{https://arxiv.org/abs/2604.19155}{arXiv:2604.19155 [hep-th]}].
		
		\bibitem{Kuzenko:1993jp}
		S.~M.~Kuzenko, A.~G.~Sibiryakov and V.~V.~Postnikov,
		{\it Massless gauge superfields of higher half integer superspins},
		\href{http://jetpletters.ru/ps/1182/article_17829.shtml}{JETP Lett. \textbf{57} (1993), 534-538}.
		
		\bibitem{Kuzenko:1993jq}
		S.~M.~Kuzenko and A.~G.~Sibiryakov,
		{\it Massless gauge superfields of higher integer superspins},
		\href{http://jetpletters.ru/ps/1182/article_17830.shtml}{JETP Lett. \textbf{57} (1993), 539-542}.
		
		\bibitem{Sohnius:1978fw}
		M.~F.~Sohnius,
		{\it Supersymmetry and Central Charges},
		\href{https://doi.org/10.1016/0550-3213(78)90159-1}{Nucl. Phys. B \textbf{138} (1978), 109-121}.
		
		\bibitem{Fayet:1978ig}
		P.~Fayet,
		{\it Spontaneous Generation of Massive Multiplets and Central Charges in Extended Supersymmetric Theories},
		\href{https://doi.org/10.1016/0550-3213(79)90162-7}{Nucl. Phys. B \textbf{149} (1979), 137}.
		
		\bibitem{Ferrara:1980ra}
		S.~Ferrara, C.~A.~Savoy and B.~Zumino,
		{\it General Massive Multiplets in Extended Supersymmetry},
		\href{https://doi.org/10.1016/0370-2693(81)90144-1}{Phys. Lett. B \textbf{100} (1981), 393-398}.
		
		\bibitem{Strathdee:1986jr}
		J.~A.~Strathdee,
		{\it Extended Poincar\'e supersymmetry},
		\href{https://doi.org/10.1142/S0217751X87000120}{Int. J. Mod. Phys. A \textbf{2} (1987), 273}.
		
		\bibitem{Andrianopoli:2002rm}
		L.~Andrianopoli, R.~D'Auria, S.~Ferrara and M.~A.~Lledo,
		{\it Super Higgs effect in extended supergravity},
		\href{https://doi.org/10.1016/S0550-3213(02)00563-1}{Nucl. Phys. B \textbf{640} (2002), 46-62}
		[\href{https://arxiv.org/abs/hep-th/0202116}{arXiv:hep-th/0202116 [hep-th]}].
		
		
		\bibitem{Galperin:1984mln}
		A.~Galperin, E.~Ivanov, V.~Ogievetsky and E.~Sokatchev,
		{\it Harmonic superspace: key to $\mathcal{N}=2$ supersymmetry theories},
		\href{http://jetpletters.ru/ps/1255/article_18978.shtml}{JETP Lett. \textbf{40} (1984), 912-916}.
		
		\bibitem{Galperin:1984av}
		A.~Galperin, E.~Ivanov, S.~Kalitzin, V.~Ogievetsky and E.~Sokatchev,
		{\it Unconstrained $\mathcal{N}=2$ Matter, Yang-Mills and Supergravity Theories in Harmonic Superspace},
		\href{https://doi.org/10.1088/0264-9381/1/5/004}{Class. Quant. Grav. \textbf{1} (1984), 469-498}.
		
		\bibitem{18} A.~S.~Galperin, E.~A.~Ivanov, V.~I.~Ogievetsky, E.~S.~Sokatchev,
		{\it Harmonic superspace}, Cambridge Monographs on Mathematical
		Physics, Cambridge University Press, 2001, 306 p.
		
		\bibitem{Zupnik:1987vm}
		B.~M.~Zupnik,
		{\it The Action of the Supersymmetric $\mathcal{N}=2$ Gauge Theory in Harmonic Superspace},
		\href{https://doi.org/10.1016/0370-2693(87)90433-3}{Phys. Lett. B \textbf{183} (1987), 175-176}.
		
		\bibitem{Galperin:1987em}
		A.~S.~Galperin, N.~A.~Ky and E.~Sokatchev,
		\textit{$\mathcal{N}=2$ Supergravity in Superspace: Solution to the Constraints},
		\href{https://doi.org/10.1088/0264-9381/4/5/022}{Class. Quant. Grav. \textbf{4} (1987), 1235}.
		
		\bibitem{Galperin:1987ek}
		A.~S.~Galperin, E.~A.~Ivanov, V.~I.~Ogievetsky and E.~Sokatchev,
		\textit{$\mathcal{N}=2$ Supergravity in Superspace: Different Versions and Matter Couplings},
		\href{https://doi.org/10.1088/0264-9381/4/5/023}{Class. Quant. Grav. \textbf{4} (1987), 1255}.
		
		\bibitem{Zupnik:1998td}
		B.~M.~Zupnik,
		{\it Background harmonic superfields in $\mathcal{N}=2$ supergravity},
		\href{https://doi.org/10.1007/BF02557138}{Theor. Math. Phys. \textbf{116} (1998), 964-977}
		[\href{https://arxiv.org/abs/hep-th/9803202}{arXiv:hep-th/9803202 [hep-th]}].
		
		\bibitem{Ivanov:2022vwc}
		E.~Ivanov,
		{\it $\mathcal{N}\,{=}\,2$ Supergravities in Harmonic Superspace}, 
		\href{https://doi.org/10.1007/978-981-19-3079-9\_43-1}{Handbook of Quantum Gravity, 2023}
		[\href{https://arxiv.org/abs/2212.07925}{arXiv:2212.07925 [hep-th]}].
		
		\bibitem{Ivanov:2024gjo}
		E.~Ivanov and N.~Zaigraev,
		{\it Off-shell invariants of linearized $4D,\mathcal{N}=2$ supergravity in the harmonic approach},
		\href{https://doi.org/10.1103/PhysRevD.110.066020}{Phys. Rev. D \textbf{110} (2024) no.6, 066020}
		[\href{https://arxiv.org/abs/2407.08524}{arXiv:2407.08524 [hep-th]}].
		
		\bibitem{Buchbinder:2021ite}
		I.~Buchbinder, E.~Ivanov, and N.~Zaigraev,
		{\it Unconstrained off-shell superfield formulation of $4D,  \mathcal{N}=2$ supersymmetric higher spins},
		\href{https://doi.org/10.1007/JHEP12(2021)016}{JHEP \textbf{12} (2021), 016}
		[\href{https://arxiv.org/abs/2109.07639}{arXiv:2109.07639 [hep-th]}].
		
		\bibitem{Ivanov:2024bsb}
		E.~Ivanov and N.~Zaigraev,
		{\it $\mathcal{N}=2$ superconformal gravitino in harmonic superspace},
		\href{https://doi.org/10.1016/j.physletb.2025.139333}{Phys. Lett. B \textbf{862} (2025), 139333}
		[\href{https://arxiv.org/abs/2412.14822}{arXiv:2412.14822 [hep-th]}].
		
		\bibitem{Ivanov:2025gvs}
		E.~Ivanov and N.~Zaigraev,
		{\it Linearized $ \mathcal{N} = 2$ conformal supergravity in the harmonic approach},
		\href{https://doi.org/10.1007/JHEP09(2026)270}{JHEP \textbf{09} (2026), 270}
		[\href{https://arxiv.org/abs/2511.16325}{arXiv:2511.16325 [hep-th]}].
		
		\bibitem{Ivanov:2026jdx}
		E.~Ivanov and N.~Zaigraev,
		{\it $\mathcal{N}=2$ conformal higher-spin actions in harmonic superspace},
		[\href{https://arxiv.org/abs/2610.40274}{arXiv:2610.40274 [hep-th]}].
		
		\bibitem{Buchbinder:2022kzl}
		I.~Buchbinder, E.~Ivanov, and N.~Zaigraev,
		{\it Off-shell cubic hypermultiplet couplings to $\mathcal{N}=2$ higher spin gauge superfields},
		\href{https://doi.org/10.1007/JHEP05(2022)104}{JHEP \textbf{05} (2022), 104}
		[\href{https://arxiv.org/abs/2202.08196}{arXiv:2202.08196 [hep-th]}].
		
		\bibitem{Buchbinder:2022vra}
		I.~Buchbinder, E.~Ivanov, and N.~Zaigraev,
		{\it $\mathcal{N}=2$ higher spins: superfield equations of motion, the hypermultiplet supercurrents, and the component structure},
		\href{https://doi.org/10.1007/JHEP03(2023)036}{JHEP \textbf{03} (2023), 036}
		[\href{https://arxiv.org/abs/2212.14114}{arXiv:2212.14114 [hep-th]}].
		
		\bibitem{Buchbinder:2024pjm}
		I.~Buchbinder, E.~Ivanov, and N.~Zaigraev,
		{\it $\mathcal{N}=2$ superconformal higher-spin multiplets and their hypermultiplet couplings},
		\href{https://doi.org/10.1007/JHEP08(2024)120}{JHEP \textbf{08} (2024), 120}
		[\href{https://arxiv.org/abs/2404.19016}{arXiv:2404.19016 [hep-th]}].
		
		\bibitem{Zaigraev:2024ryg}
		N.~Zaigraev,
		{\it $\mathcal{N}=2$ higher-spin supercurrents},
		\href{https://doi.org/10.1016/j.physletb.2024.139056}{Phys. Lett. B \textbf{858} (2024), 139056}
		[\href{https://arxiv.org/abs/2408.00668}{arXiv:2408.00668 [hep-th]}].
		
		\bibitem{Zaigraev:2026jvu}
		N.~Zaigraev,
		{\it Structure of $\mathcal{N} = 2$ superfield higher-spin abelian cubic interactions},
		\href{https://doi.org/10.1007/JHEP09(2026)181}{JHEP \textbf{09} (2026), 181}
		[\href{https://arxiv.org/abs/2605.27206}{arXiv:2605.27206 [hep-th]}].
		
		\bibitem{Zaigraev:2026xzr}
		N.~Zaigraev,
		{\it Novel $\mathcal{N}=2$ higher-spin supercurrents},
		\href{https://doi.org/10.1007/JHEP09(2026)074}{JHEP \textbf{09} (2026), 074}
		[\href{https://arxiv.org/abs/2606.05370}{arXiv:2606.05370 [hep-th]}].
		
		\bibitem{Ohta:1985ba}
		N.~Ohta, H.~Sugata and H.~Yamaguchi,
		{\it $N=2$ Harmonic Superspace With Central Charges and Its Application to Selfinteracting Massive Hypermultiplets},
		\href{https://doi.org/10.1016/0003-4916(86)90018-7}{Annals Phys. \textbf{172} (1986), 26}.
		
		\bibitem{Maslikov:1991yk}
		A.~A.~Maslikov and G.~G.~Volkov,
		{\it $\mathcal{N}=2$ SUSY analytic vector superfields in terms of component fields},
		\href{https://doi.org/10.1016/0370-2693(92)91141-U}{Phys. Lett. B \textbf{281} (1992), 279-283}.
		
		\bibitem{Maslikov:1992rn}
		A.~A.~Maslikov and G.~G.~Volkov,
		{\it The Component structure of the $\mathcal{N}=2$ superYang-Mills theory in the harmonic superspace},
		Phys. Atom. Nucl. \textbf{57} (1994), 331-339
		[\href{https://inis.iaea.org/records/gy4p0-scc97/files/24060079.pdf}{Preprint DFPD-92-TH-37}].
		
		\bibitem{Zaigraev:2026ndg}
		N.~Zaigraev,
		{\it Harmonic superspace and Kaluza-Klein reduction},
		[\href{https://arxiv.org/abs/2611.15782}{arXiv:2611.15782 [hep-th]}].
		
		\bibitem{Buchbinder:2025yef}
		E.~I.~Buchbinder, S.~M.~Kuzenko and I.~B.~Samsonov,
		{\it Massless higher-spin supermultiplets in $5D$ harmonic superspace},
		\href{https://doi.org/10.1007/JHEP02(2026)122}{JHEP \textbf{02} (2026), 122}
		[\href{https://arxiv.org/abs/2509.06604}{arXiv:2509.06604 [hep-th]}].
		
		\bibitem{Howe:1985ar}
		P.~S.~Howe, K.~S.~Stelle and P.~C.~West,
		{\it $\mathcal{N}=1$, $D = 6$ harmonic superspace},
		\href{https://doi.org/10.1088/0264-9381/2/6/008}{Class. Quant. Grav. \textbf{2} (1985), 815}.
		
		\bibitem{Zupnik:1986da}
		B.~M.~Zupnik,
		{\it Six-dimensional Supergauge Theories in the Harmonic Superspace},
		\href{https://inspirehep.net/literature/239740}{Sov. J. Nucl. Phys. \textbf{44} (1986), 512}.
		
		\bibitem{Zupnik:1999iy}
		B.~Zupnik,
		{\it Harmonic superpotentials and symmetries in gauge theories with eight supercharges},
		\href{https://doi.org/10.1016/S0550-3213(99)00267-9}{Nucl. Phys. B \textbf{554} (1999), 365-390}
		[erratum: \href{https://doi.org/10.1016/S0550-3213(02)00840-4}{Nucl. Phys. B \textbf{644} (2002), 405-406}]
		[\href{https://arxiv.org/abs/hep-th/9902038}{arXiv:hep-th/9902038 [hep-th]}].
		
		\bibitem{Kuzenko:2005sz}
		S.~M.~Kuzenko and W.~D.~Linch, III,
		{\it On five-dimensional superspaces},
		\href{https://doi.org/10.1088/1126-6708/2006/02/038}{JHEP \textbf{02} (2006), 038}
		[\href{https://arxiv.org/abs/hep-th/0507176}{arXiv:hep-th/0507176 [hep-th]}].
		
		\bibitem{Kuzenko:2006mv}
		S.~M.~Kuzenko,
		{\it On compactified harmonic/projective superspace, 5D superconformal theories, and all that},
		\href{https://doi.org/10.1016/j.nuclphysb.2006.03.019}{Nucl. Phys. B \textbf{745} (2006), 176-207}
		[\href{https://arxiv.org/abs/hep-th/0601177}{arXiv:hep-th/0601177 [hep-th]}].
		
		\bibitem{Buchbinder:2014sna}
		I.~L.~Buchbinder and N.~G.~Pletnev,
		{\it Construction of 6D supersymmetric field models in $\mathcal{N}=(1,0)$ harmonic superspace},
		\href{https://doi.org/10.1016/j.nuclphysb.2015.01.002}{Nucl. Phys. B \textbf{892} (2015), 21-48}
		[\href{https://arxiv.org/abs/1411.1848}{arXiv:1411.1848 [hep-th]}].
		
		\bibitem{Krivoshchekov:1984jga}
		V.~K.~Krivoshchekov and P.~B.~Medvedev,
		{\it Dimensional reduction as a source of stable mass in an expanded Yang-Mills theory},
		\href{http://jetpletters.ru/ps/1256/article_18992.shtml}{JETP Lett. \textbf{40} (1984), 962-964}.
		
		\bibitem{Buchbinder:2025ceg}
		I.~Buchbinder, E.~Ivanov and N.~Zaigraev,
		{\it Towards $\mathcal{N}=2$ higher-spin supergravity},
		In: Barvinsky, A., Kamenshchik, A. (eds) \href{https://doi.org/10.1007/978-3-032-15703-4_11}{Open Issues in Gravitation and Cosmology. Fundamental Theories of Physics, vol 225. Springer, Cham. }
		[\href{https://arxiv.org/abs/2503.02438}{arXiv:2503.02438 [hep-th]}].
		
		\bibitem{Galperin:1985bj}
		A.~Galperin, E.~A.~Ivanov, V.~Ogievetsky and E.~Sokatchev,
		{\it Harmonic Supergraphs. Green Functions},
		\href{https://doi.org/10.1088/0264-9381/2/5/004}{Class. Quant. Grav. \textbf{2} (1985), 601}.
		
		\bibitem{Galperin:1985de}
		A.~Galperin, E.~Ivanov, V.~Ogievetsky and E.~Sokatchev,
		{\it Hyperkahler Metrics and Harmonic Superspace},
		\href{https://doi.org/10.1007/BF01211764}{Commun. Math. Phys. \textbf{103} (1986), 515}.
		
		\bibitem{Eremeev:2026yqj}
		E.~Eremeev and E.~Ivanov,
		{\it Casimir operators of $4D,  \mathcal{N}= 2$ supersymmetry in the harmonic approach},
		\href{https://doi.org/10.1007/JHEP12(2026)168}{JHEP \textbf{12} (2026), 168}
		[\href{https://arxiv.org/abs/2608.27412}{arXiv:2608.27412 [hep-th]}].
		
		\bibitem{Vilenkin:1968}
		N.~Ya.~Vilenkin,
		{\it Special Functions and the Theory of Group Representations},
		Translations of Mathematical Monographs, Vol.~22,
		American Mathematical Society, Providence, RI, 1968.
		

	



\end{thebibliography}
\end{document}